\documentclass[aps,prl,reprint,onecolumn,11pt,letterpaper,amsfonts,nofootinbib,longbibliography,superscriptaddress]{revtex4-2}

\usepackage[margin=1in]{geometry}
\usepackage[usenames]{color} %
\usepackage{amssymb} %
\usepackage{amsmath} %
\usepackage{amsthm} %
\usepackage[utf8]{inputenc} %
\usepackage{verbatim}
\usepackage{tikz-cd}
\usepackage{mathtools}
\usepackage{bm}
\usepackage{slashed}

\usepackage[hidelinks]{hyperref}
\usepackage{extarrows}

\newsavebox{\cssdiagrambox}
\newcommand{\cssfitdiagram}[1]{%
    \sbox{\cssdiagrambox}{$#1$}%
    \ifdim\wd\cssdiagrambox>\linewidth
        \resizebox{\linewidth}{!}{\usebox{\cssdiagrambox}}%
    \else
        \usebox{\cssdiagrambox}%
    \fi
}

\definecolor{codegray}{rgb}{0.5,0.5,0.5}
\definecolor{codepurple}{rgb}{0.58,0,0.82}
\definecolor{backcolour}{rgb}{0.95,0.95,0.92}

\newcommand{\C}{\mathbb C}
\newcommand{\Q}{\mathbb Q}

\newcommand{\Z}{\mathbb Z}
\newcommand{\F}{\mathbb F}

\newcommand{\Aloc}{{\cal A}_{{\rm loc}}}
\newcommand{\sP}{\mathsf{P}}
\newcommand{\sPX}{\mathsf{P}_X}
\newcommand{\sPZ}{\mathsf{P}_Z}
\newcommand{\sS}{\mathsf{S}}
\newcommand{\RQZ}{R_{\mathbb{Q}/\mathbb{Z}}}

\newcommand{\ket}[1]{\lvert #1\rangle}

\newcommand{\T}{\mathcal T}

\newcommand{\Hom}{\operatorname{Hom}}
\newcommand{\Ext}{\textup{Ext}}

\newcommand{\RHom}{\operatorname{RHom}}

\newcommand{\im}{\operatorname{im}}
\newcommand{\coker}{\operatorname{coker}}
\newcommand{\cone}{\operatorname{cone}}
\newcommand{\cyl}{\operatorname{cyl}}
\newcommand{\id}{\operatorname{id}}
\newcommand{\can}{\operatorname{can}}
\newcommand{\diag}{\operatorname{diag}}

\newcommand{\Supp}{\operatorname{Supp}}

\newcommand{\Ann}{\operatorname{Ann}}

\makeatletter
\newsavebox{\@brx}
\newcommand{\llangle}[1][]{\savebox{\@brx}{\(\m@th{#1\langle}\)}%
\mathopen{\copy\@brx\kern-0.5\wd\@brx\usebox{\@brx}}}
\newcommand{\rrangle}[1][]{\savebox{\@brx}{\(\m@th{#1\rangle}\)}%
\mathclose{\copy\@brx\kern-0.5\wd\@brx\usebox{\@brx}}}
\makeatother

\newtheorem{theorem}{Theorem}[section]
\newtheorem{proposition}[theorem]{Proposition}
\newtheorem{lemma}[theorem]{Lemma}
\newtheorem{corollary}[theorem]{Corollary}

\theoremstyle{definition}
\newtheorem{defn}[theorem]{Definition}
\newtheorem{remark}[theorem]{Remark}
\newtheorem{example}[theorem]{Example}

\newif\ifgalleyshowagent
\galleyshowagenttrue

\begin{document}
\setcounter{secnumdepth}{2}
\renewcommand{\thesection}{\arabic{section}}

\title {Complete characterization of translation-invariant CSS codes by their fusion theories}

\author{Evan Wickenden}
\affiliation{Department of Physics, University of Colorado, Boulder, CO 80309, USA}
\affiliation{Center for Theory of Quantum Matter, University of Colorado, Boulder, CO 80309, USA}
\author{Noah Welikson}
\affiliation{Department of Physics, University of Colorado, Boulder, CO 80309, USA}
\affiliation{Center for Theory of Quantum Matter, University of Colorado, Boulder, CO 80309, USA}
\author{Wilbur Shirley}
\affiliation{Leinweber Institute for Theoretical Physics, University of Chicago, Chicago, IL 60637, USA}
\author{Agn\`es Beaudry}
\affiliation{Department of Mathematics, University of Colorado, Boulder, CO 80309, USA}
\author{Michael Hermele}
\affiliation{Department of Physics, University of Colorado, Boulder, CO 80309, USA}
\affiliation{Center for Theory of Quantum Matter, University of Colorado, Boulder, CO 80309, USA}

\begin{abstract}
We give a complete characterization of translation-invariant CSS codes -- in arbitrary spatial dimension and on arbitrary qudits -- in terms of a derived algebraic object, called a fusion theory, that encodes the universal fusion and mobility properties of the excitations of Pauli $X$ stabilizers.  This characterization holds up to an appropriate notion of equivalence for CSS codes that we introduce, where the equivalence moves consist of finite-depth Clifford circuits that preserve the Pauli $X$- and $Z$-type subgroups of the Pauli group, stacking with CSS code product-state ancillas, and qudit-dimension padding.  The latter operation, which is generally non-Clifford, realizes the same code on larger qudits by imposing on-site stabilizer constraints that select the original local Hilbert spaces.  This result reduces the classification of CSS codes to a simpler problem of classifying certain algebraic objects.  In particular, equivalent $X$-sector fusion theories imply stable physical circuit equivalence.  Moreover, every prescribed derived isomorphism between $X$-sector fusion complexes is realized by a sequence of CSS equivalence moves.  This realization is constructive, and produces a Clifford circuit, when the derived isomorphism is represented by an explicit homotopy equivalence.  We illustrate our general results with two applications, namely the decomposition, after suitable coarse-graining, of fully mobile Lagrangian CSS codes of arbitrary qudit dimension into stacks of higher-form toric codes, and proofs that the four-planar X-cube and four-color cube models are foliated renormalization-group fixed points, together with circuit decompositions of the four-color cube model into stacks of simpler models.  Finally, we elaborate on the perspective of CSS codes as untwisted generalized gauge theories, making this precise within the framework of braided fusion complexes.
\end{abstract}
\maketitle

\makeatletter
\let\l@subsubsection\@gobbletwo
\makeatother
\tableofcontents

\section{Introduction}

Translation-invariant Pauli stabilizer codes provide a broad class of examples of gapped quantum matter, including topological and fracton phases \cite{Kitaev_2003,Chamon_2005,Haah_2011}.  At the same time, they are an important class of quantum error-correcting codes \cite{Gottesman_1997}.  Viewed at the intersection of these perspectives, the codes illustrate how entangled many-body quantum states can function as resources for quantum information processing and storage \cite{Dennis_2002}.  Pauli stabilizer codes are also highly tractable: their local operators, stabilizers and excitations admit precise algebraic descriptions \cite{Haah_2013,Ruba_2024}.  This structure allows questions of equivalence and classification to be posed precisely and, in some cases, answered, even when analogous questions for general quantum systems are difficult to formulate rigorously.  However, the landscape of Pauli codes is vast, and our general understanding of it is limited.

 Calderbank-Shor-Steane (CSS) codes \cite{Calderbank_Shor_1996,Steane_1996} are a simpler yet still rich class of Pauli codes.  These admit a choice of stabilizer generators that are products either of Pauli $X$ operators or Pauli $Z$ operators.  Examples include $\Z_n$ toric codes in arbitrary spatial dimension $d$, and the X-cube and cubic code fracton models in $d=3$.   Yet even within this class, the range of possibilities is broad, and a classification is known only in special cases.
  
In this paper, we rigorously reduce the classification of translation-invariant CSS codes to a simpler algebraic problem, using ideas from the algebraic theory of gapped abelian phases recently introduced by some of the authors together with Bowen Yang \cite{Shirley_2026_BFC}.  Our results apply to general CSS codes, without any restrictions on spatial dimensionality or on types of qudits. We show that CSS codes are completely characterized, up to a notion of equivalence that we introduce, by algebraic structures called fusion theories, which encode the universal fusion and mobility properties of their Pauli $X$-sector excitations.  More strongly, every derived isomorphism between the codes' $X$-sector fusion complexes can be realized by a sequence of CSS-equivalence moves. For homotopy equivalences, we also give an explicit construction of stabilized finite-depth Clifford circuits.  We illustrate the utility of these results by employing them to generalize recent results on the decomposition of fully mobile CSS codes into toric codes \cite{Li_Williamson_2026,He_2026_Decoupling}, and to resolve some open questions \cite{Wickenden_2025_PRB} in the entanglement renormalization and foliated-phase-equivalence of particular fracton CSS Pauli codes.

One motivation for this work is to clarify the physical meaning of the algebraic equivalences used to describe excitations in Ref.~\cite{Shirley_2026_BFC}, whose Conjecture~1.1 concerns physical realizability and phase invariance of braided fusion theories. Our characterization shows that equivalent $X$-sector fusion theories imply stable physical circuit equivalence of CSS codes, and hence the same gapped phase for Lagrangian codes. We discuss how this result bears on the conjecture, and why it is important to keep track of the distinguished sectors, in Section~\ref{sec:discussion}.

A useful heuristic perspective on our results comes from viewing CSS codes as untwisted generalized gauge theories. (We further develop this perspective within the framework of Ref.~\cite{Shirley_2026_BFC} in Section~\ref{sec:fusion-theories-hyperbolics}.) In familiar lattice constructions, gauging an abelian symmetry of a trivial paramagnet -- a system with a symmetry-preserving product-state ground state -- and then eliminating the matter degrees of freedom produces a CSS code \cite{Vijay_2016,Williamson_2016}.  Conversely, ungauging constructions relate CSS codes to symmetric paramagnets \cite{Kubica_2018}.  The relevant symmetries can be ordinary zero-form symmetries, higher-form symmetries \cite{Gaiotto_2015}, or subsystem symmetries, including fractal symmetries.  Earlier work developed the notion of ``gauge-like symmetries,'' including symmetries supported on lower-dimensional subsystems, and explored their consequences for dimensional reduction and topological order \cite{Batista_2005,Nussinov_2009}.  For subsystem symmetries, constraints on the motion of symmetry charges under symmetry-preserving operations provide a way to understand restricted mobility after gauging \cite{Shirley_2019_gauging}.  These constructions suggest that the universal structure of the ungauged symmetry is central to understanding the resulting code.

This symmetry-based perspective has been available for some time, so the reader may wonder why our characterization theorem was not obtained long ago.  The challenge is to turn this perspective into precise algebraic data and establish that those data completely characterize CSS codes up to a physically natural equivalence.  Our result accomplishes this using the $X$-sector fusion theory, which, from the gauging perspective, can be interpreted as a theory of symmetry charges and their fusion and mobility.  For an ordinary finite abelian symmetry $G$, charge fusion is encoded by $\operatorname{Rep}(G)$.  The fusion theory plays an analogous role for the more general symmetries suggested by CSS codes.  We thus find ourselves in the curious position of having something analogous to $\operatorname{Rep}(G)$ without yet having specified what should take the place of $G$ itself.  Developing a corresponding description of the underlying symmetry, and making its relation to the fusion theory precise, is an interesting direction for future work.

Mathematically, a fusion theory is defined as the quasi-isomorphism type $[F]$ of a certain chain complex $F$, called a fusion complex, that can be associated to a Pauli code \cite{Shirley_2026_BFC}.  The homology of $F$ is concentrated in degrees $i = 0, -1, \dots, -d$.  Given a CSS code, 
$F \simeq F_X \oplus F_Z$, where $[F_X]$ and $[F_Z]$ are respectively the $X$- and $Z$-sector fusion theories, which describe excitations of Pauli $X$ and $Z$ stabilizers, created by $Z$ and $X$ Pauli operators, respectively.
  The $Z$-sector fusion theory is the dual of $[F_X]$ and thus does not carry independent information.  A fusion theory is \emph{proper} if its dual has homology concentrated in nonpositive degrees, and it is \emph{complete} if both the complex and its dual have only negative-degree homology.  The $0$th homology $H_0(F)$ measures degeneracy of code states on the infinite lattice $\Lambda = \Z^d$, while elements of $Q_i := H_{-(i+1)}(F)$, with $i=0,\dots,d-1$,  are interpreted as distinct types of dimension-$i$ excitations \cite{Ruba_2024,Shirley_2026_BFC}.  These are pointlike excitations when $i = 0$ and spatially extended excitations, such as the flux lines of the 3D toric code, when $i > 0$.  The homologies $Q_i$ are modules over the Laurent polynomial ring $R = \Z[\T]$, where $\T = \Z^d$ is the group of lattice translation symmetries, and the module structure encodes the action of translation on excitation types.

In general, a fusion theory contains more information than its homology modules. For example, the lineon and flux-loop sector of the fractonic hybrid X-cube model \cite{Tantivasadakarn_2021} has the same homology modules as the corresponding sector of the X-cube stacked with the 3D toric code, but their fusion theories differ \cite[Example~2.8]{Shirley_2026_BFC}. In the hybrid model, two identical flux loops fuse into a configuration of lineons. The fusion theory captures this relation between extended and pointlike excitations, which the homology modules alone do not retain.

Of particular interest are Lagrangian codes, which are precisely those with a unique code state on the infinite lattice $\Lambda = \Z^d$.
They accordingly correspond to gapped states of quantum matter without fine-tuning or spontaneous symmetry breaking with a local order parameter.  Lagrangian codes equivalently satisfy the local topological order property~\cite{Haah_2013}, and are thus often referred to as topological stabilizer codes in the literature~\cite{Bombin_2014_Structure,Haah_2021}. They have a code space consisting of locally indistinguishable states on large but finite periodic systems.  General CSS codes have proper $X$- and $Z$-sector fusion theories, while the fusion theories are complete in the Lagrangian case.

We define two CSS codes to be CSS-equivalent when they are related by Clifford circuit operations that preserve the $X$ and $Z$ Pauli subgroups, stacking with product-state CSS ancillas, and on-site padding operations that enlarge a $\Z_n$ qudit to a $\Z_m$ qudit when $m$ is divisible by $n$.  These moves retain the original translation action, with each circuit layer preserving translation symmetry; enlarging the unit cell is not part of the equivalence relation.  The need for padding is illustrated by Hao Song's physically trivial $\Z_4$ cluster chain \cite[Appendix F, Example 3]{Song_2026_Rigidity}: even after adding product-state ancillas, it cannot be disentangled by translation-preserving Clifford circuits, whereas allowing padding removes this obstruction (Example~\ref{ex:css-cluster-motivation}).

Our main result (Theorem~\ref{thm:css-classification}) establishes a bijection between CSS codes, taken up to CSS equivalence, and proper fusion theories.  In the Lagrangian case, this restricts to a bijection with the set of complete fusion theories. The classification of CSS codes is thus reduced to a simpler, yet still challenging, problem of classifying fusion theories.  We thus expect our result to enable the classification of physically interesting subsets of CSS codes, beyond results that are currently available. 

Every sequence of CSS-equivalence moves induces a derived isomorphism between the codes' $X$-sector fusion complexes. Conversely, every derived isomorphism between these complexes can be realized by such a sequence (Theorem~\ref{thm:prescribed-css-isomorphisms}). In particular, every derived automorphism of a code's $X$-sector fusion complex is realizable by a CSS self-equivalence. Realizing some derived isomorphisms requires qudit-dimension padding, which need not be Clifford.

The result of Theorem~\ref{thm:css-classification} has a more concrete specialization for Lagrangian CSS codes with only pointlike excitations in the $X$-sector, \emph{i.e.} when $Q^X_i = H_{-(i+1)}(F_X) = 0$ for $i > 0$.  In that case, the data of the fusion theory $[F_X]$ reduces to the isomorphism class of the module $Q^X_0$, whose elements are the distinct types (superselection sectors) of $X$-sector pointlike excitations.  Theorem~\ref{thm:css-classification} together with results of \cite{Shirley_2026_BFC} gives a bijection between CSS-equivalence classes of these codes and isomorphism classes of finitely generated $\Z$-torsion modules over $R$, of Krull dimension at most $d-2$ (including the zero module). The $Z$-sector can have extended excitations, but if we assume it also has only pointlike excitations, then instead we have a bijection between CSS-equivalence classes and isomorphism classes of \emph{totally pointlike} $R$-modules $Q^X_0$, which are precisely the finitely generated $\Z$-torsion $R$-modules that are either zero or pure $(d-2)$-dimensional Cohen--Macaulay.

En route to the proof of Theorem~\ref{thm:css-classification}, we provide a construction that turns homotopy equivalence of fusion complexes into finite-depth Clifford circuits, after adding product-state ancillas (Theorem~\ref{thm:circuit-equiv}). Each circuit layer preserves translation symmetry and the $X$ and $Z$ Pauli subgroups. This provides a useful tool for obtaining circuit equivalences that can be difficult to find directly.

We illustrate the utility of our characterization theorem with two different concrete applications.  First, recent work showed that fully mobile Lagrangian CSS codes on prime-dimensional qudits decompose, after suitable coarse-graining, into a stack of higher-form toric codes \cite{Li_Williamson_2026,He_2026_Decoupling}; we show the same conclusion holds on arbitrary qudits (Theorem~\ref{thm:fully-mobile-css}). Second, in Section~\ref{sec:foliated-css} we establish foliated renormalization and decomposition results for the four-color cube (FCC) model \cite{Ma_2017}, together with circuit equivalence between two realizations of the four-planar X-cube model, resolving circuit-level questions raised in Ref.~\cite{Wickenden_2025_PRB}.

We now review several relevant prior works. Strong classification results are already available in two spatial dimensions. Early results established the role of toric-code stacks and topological-charge data in the classification of two-dimensional topological stabilizer codes~\cite{Bombin_DuclosCianci_Poulin_2012,Bombin_2014_Structure}. Haah proved that translation-invariant Lagrangian Pauli codes on prime-dimensional qudits are equivalent to stacks of toric codes and trivial factors under finite-depth local Clifford circuits, allowing an enlarged unit cell, and without assuming CSS structure \cite{Haah_2021}. For two-dimensional qubit CSS codes, Wang \emph{et al.} give an explicit decoupling construction on the maximal anyon-preserving superlattice, with no further loss of translation symmetry~\cite{Wang_2026_Decoupling}. Composite-dimensional qudits support richer possibilities: Ellison \emph{et al.} constructed Pauli codes for every abelian topological order admitting a gapped boundary, including double semion order \cite{Ellison_2022_Twisted}. Ruba and Yang proved a matching necessity result for two-dimensional translation-invariant Lagrangian Pauli codes: their anyon data form a finite abelian group with a nondegenerate quadratic form admitting a Lagrangian subgroup \cite{Ruba_Yang_2025_BulkBoundary}. Together, these latter results characterize the realizable anyon theories, but do not establish a general circuit classification at composite qudit dimension.

In spatial dimension two and higher, Yang and Yu classify mobile Lagrangian Pauli stabilizer codes on prime-dimensional qudits using algebraic $\mathrm{L}$-theory, with equivalence defined by gapped interfaces and coarse-graining~\cite{Yang_Yu_2026}. This addresses a different equivalence relation from the fixed-translation CSS circuit equivalence studied here.

In arbitrary spatial dimension, recent work of Hao Song identifies a derived excitation invariant that determines a Lagrangian CSS code up to translation-preserving CSS Clifford circuits and product-state stabilization, subject to an algebraic hypothesis that is automatic for prime-dimensional qudits \cite{Song_2026_Rigidity}.
For Lagrangian CSS codes on $\Z_n$ qudits, our sector code fusion complexes recover Song's
invariant~\cite[Definition~8]{Song_2026_Rigidity}.
He also establishes realization results for particular classes of invariants, but does not give a general characterization of which invariants can occur. Our result gives a complete characterization: the realizable $X$-sector fusion theories are precisely the proper fusion theories, and precisely the complete fusion theories for Lagrangian codes. We construct a realization of every such theory and prove that these theories completely determine CSS codes of arbitrary qudit dimensions up to CSS-equivalence. Our notion of CSS-equivalence additionally allows the on-site qudit-dimension padding operations described above, which need not be Clifford.

Transferring algebraic equivalences to circuits is an established strategy in the literature. Li and Williamson show that a class of translation-invariant qubit CSS codes in arbitrary spatial dimension reduces to toric-code stacks under local Clifford circuits, coarse-graining, and product-state stabilization \cite{Li_Williamson_2026}. Their construction compares resolutions by adding elementary contractible complexes so that the resulting complexes are chain-isomorphic. Song likewise uses algebraic comparisons of stabilizer descriptions to construct translation-preserving, CSS-preserving Clifford circuits after adding product-state ancillas \cite{Song_2026_Rigidity}.

He \emph{et al.} give a necessary-and-sufficient criterion for a translation-invariant Lagrangian CSS code on prime-dimensional qudits to decouple into a stack of higher-form toric codes on a prescribed translation lattice: its derived excitation profile must be isomorphic to that of the stack \cite[Theorem~1]{He_2026_Decoupling}. Their proof uses homotopy equivalences and stabilization to construct explicit finite-depth Clifford circuits whose layers preserve translations and Pauli types.  Our Theorem~\ref{thm:circuit-equiv} formulates a general homotopy-to-circuit criterion: for any two proper $\Z_n$-tame fusion complexes, homotopy equivalence is equivalent to layerwise translation- and type-preserving Clifford-circuit equivalence of their CSS realizations after stabilization by contractible CSS product-state ancillas. This criterion applies to arbitrary pairs of such complexes, including those realizing non-Lagrangian codes, and allows composite $n$.

The remainder of the paper is organized as follows.
In Section~\ref{sec:physical-css-codes} we give a formal definition of
translation-invariant Pauli and CSS codes on infinite spatial lattices, with qudits based on an arbitrary finite abelian group $G$. We review the passage to projective Pauli and CSS codes following
Ref.~\cite{Ruba_2024}, and identify a group-cohomological obstruction to a translation-invariant
operator lift. This obstruction vanishes after sufficient coarse-graining, so a
translation-invariant lift exists on the coarse lattice. For CSS codes, the
canonical phase-free lift already preserves the original translations. We moreover prove that any two translation-invariant
operator lifts of the same projective Pauli code are related by a depth-one circuit of on-site Pauli
gates that preserves translations after finite coarse-graining.
Section~\ref{sec:pauli-to-fusion} constructs the code fusion complex and its CSS sectors
using derived duality.
The uniformly quasi-free representatives of Section~\ref{subsec:quasi-free} retain the
original Pauli module in degree zero. Appendix~\ref{appendix:derived-methods} compares these representatives
with the derived construction and describes the splitting into sector complexes.

Section~\ref{sec:physical-css-equivalences} defines CSS equivalence and proves that it
preserves the $X$-sector fusion theory. The equivalence moves are translation-invariant
Clifford circuits that preserve Pauli types layer by layer, stacking with CSS product-state
ancillas, and qudit-dimension padding. An acyclic code with an obstruction to Clifford
disentangling \cite[Appendix F, Example 3]{Song_2026_Rigidity} motivates the generally non-Clifford padding move. We show that padding has
a depth-one circuit implementation with ancillas, so CSS equivalence implies stable
circuit equivalence by a circuit preserving the two stabilizer algebras separately.
Section~\ref{sec:criterion} shows that every proper fusion
theory is realized by the $X$-sector of a CSS code, and proves that codes with equivalent $X$-sector fusion theories are
CSS-equivalent. The proof constructs stabilized, translation-invariant Clifford
circuits from homotopy equivalences of proper $\mathbb Z_n$-tame fusion complexes, and
shows that degreewise-split acyclic extensions yield CSS equivalences.
In particular, every acyclic CSS code is CSS-equivalent to a CSS product-state ancilla.
Combining these results proves the existence of CSS equivalences realizing prescribed derived isomorphisms.
For codes with pointlike $X$-sector fusion complexes, the characterization reduces to
the isomorphism class of the module of $X$-sector pointlike excitation types.

Section~\ref{sec:fully-mobile} applies this result to CSS codes with a fully mobile $X$-sector.
Section~\ref{sec:foliated-css} gives a sufficient condition, in terms of the plane-charge modules,
for a planon-modular Lagrangian CSS code to be a foliated RG fixed point, and applies it to the
FCC model. It also establishes stable circuit equivalence between two realizations of the four-planar X-cube model.
Appendix~\ref{appendix:four-planar-fcc} supplies the algebraic comparisons for the four-planar X-cubes and the FCC decompositions.
Section~\ref{sec:fusion-theories-hyperbolics} returns to the gauge theory perspective discussed above.
We introduce hyperbolic and untwisted braided fusion complexes (BFCs), and show that,
with the excitation sectors retained and under the stated hypotheses, these give equivalent
descriptions of the fusion and braiding of CSS codes. The hyperbolic construction makes
precise, within the BFC framework \cite{Shirley_2026_BFC}, the operation of gauging a symmetry of a trivial paramagnet.
Appendix~\ref{appendix:css-fusion-complexes} constructs the Pauli braiding, while
Appendix~\ref{app:tame-bfc-comparison} compares tame BFC representatives and proves the equivalence between untwisted and hyperbolic descriptions.
We conclude in Section~\ref{sec:discussion} with a discussion of the results and open questions.


\section{Translation-invariant CSS codes}
\label{sec:physical-css-codes}

We begin in Section~\ref{subsec:PauliCSS} by reviewing formal definitions of Pauli and CSS codes.  We emphasize the role played by choosing a Pauli structure given a lattice spin model; without this structure, there is not a natural choice of Pauli operators.  Then in Section~\ref{sec:physical-pauli-modules}, we show that CSS codes as defined are in bijective correspondence with projective CSS codes, following the algebraic definition of Ruba and Yang \cite{Ruba_2024}, which we review in our context.  In Section~\ref{subsec:lifting}, we show that every projective Pauli code admits an operator lift after coarse-graining, and that any two translation-invariant lifts of the same projective code are related by a depth-one circuit of on-site Pauli gates after a possible finite enlargement of the unit cell.  Finally, we characterize the obstruction to a lift preserving the original translation symmetry by a group-cohomology class, which vanishes after finite coarse-graining.

\subsection{Pauli and CSS codes}
\label{subsec:PauliCSS}

Throughout we work in a fixed spatial dimension $d \geq 1$. We let $\Lambda = \Z^d$ be the $d$-dimensional hypercubic lattice, which is acted on in the obvious way by the group of lattice translation symmetries $\T = \Z^d$. We write the group operation on $\T$ using multiplicative notation, and the action of $\T$ on $\Lambda$ is denoted by $v \mapsto t(v)$ for $v \in \Lambda$ and $t \in \T$.

To define Pauli codes and, more specifically, CSS Pauli codes, it will be conceptually useful to separate kinematic from dynamical information.  In this context, kinematic information means the choice of degrees of freedom and a Pauli group structure on those degrees of freedom.  Dynamical information means a choice of the stabilizer group (or a Hamiltonian) on the given degrees of freedom.

\begin{defn}
A \textbf{spin-lattice} is a choice of a finite-dimensional Hilbert space ${\cal H}_0$, which is placed on every site of the lattice $\Lambda$.  We refer to ${\cal H}_0$ as the \textbf{single-site Hilbert space}.
\end{defn}

The only data needed to specify a spin-lattice is the single-site Hilbert space.  A spin-lattice comes with an associated algebra of local operators $\Aloc$, whose elements are finite complex linear combinations of finitely supported operators. This is a unital $*$-algebra. Each translation $t\in\T$ acts by a $*$-algebra automorphism $\tau_t:\Aloc\to\Aloc$, which moves each single-site operator at $v \in\Lambda$ to the identical operator at $t(v)$. This action extends multiplicatively and complex linearly to all local operators, with $\tau_t\tau_u=\tau_{tu}$.

In order to define Pauli codes, we first need to introduce Pauli structures on spin-lattices:
\begin{defn}
Consider a spin-lattice and a finite abelian group $G$ satisfying $|G| = \dim {\cal H}_0$.  A $G$-\textbf{Pauli structure} is a choice of orthonormal basis $\{ |g\rangle \vert g \in G \} \subset {\cal H}_0$, considered modulo multiplication of all basis vectors by a common phase.  The same basis is chosen at every lattice site. A spin-lattice with a Pauli structure is called a \textbf{Pauli-lattice}.
\end{defn}

The dimension of the single-site Hilbert space does not uniquely determine the isomorphism class of $G$. For example, if $\dim {\cal H}_0 = 4$, we can have either $G = \Z_2 \oplus \Z_2$ or $G = \Z_4$. Focusing on a particular lattice site, for $h\in G$ and
$\chi\in\widehat G := \Hom_{\Z}(G,\mathrm{U}(1))$, we define single-site Pauli operators
\begin{equation} \label{eq:clock-shift}
 X(h)\ket{g}=\ket{g+h},\qquad
 Z(\chi)\ket{g}=\chi(g)\ket{g},\qquad
 Z(\chi)X(h)=\chi(h)X(h)Z(\chi).
\end{equation}

For $v\in\Lambda$, let $X_v(h)$ and $Z_v(\chi)$ denote the operators that act as $X(h)$ and $Z(\chi)$, respectively, at the site $v$ and as the identity elsewhere. Note that $\tau_s(X_v(h)) = X_{s(v)}(h)$ and $\tau_s(Z_v(\chi)) = Z_{s(v)}(\chi)$ for all $s\in \T$.  When $G = \Z_n$, let $\chi_1(a)=e^{2\pi i a/n}$ and write $X_v=X_v(1\bmod n)$ and $Z_v=Z_v(\chi_1)$.

The $X$ Pauli operators are often referred to as shifts, while the $Z$ Paulis are called clock operators. Every local operator can be written as a finite complex linear combination of products of single-site \textbf{Pauli operators}.  That is, the single-site Paulis generate $\Aloc$ as an algebra.

\begin{defn}
The \textbf{Pauli group} $\sP$ is the group of finite-support products of single-site Pauli operators and scalar phases in $\mathrm{U}(1)$.  The \textbf{X-type Pauli group} $\sPX \subset \sP$ consists of all finite-support products of $X(h)$ single-site Paulis and scalar $\mathrm{U}(1)$ phases.  Similarly, the \textbf{Z-type Pauli group} $\sPZ \subset \sP$ consists of all finite-support products of $Z(\chi)$ single-site Paulis and scalar $\mathrm{U}(1)$ phases.  
\end{defn}

\begin{defn} \label{def:Pauli-code}
A translation-invariant $G$-\textbf{Pauli code} $C$ is a $G$-Pauli-lattice together with a subgroup $\sS \subset \sP$ called the \textbf{stabilizer group}, which is abelian, invariant under translations, and satisfies $\sS \cap \mathrm{U}(1) = \{ \id \}$. The code is \textbf{CSS} if $\sS = \sS_X \sS_Z$, where elements of the subgroups $\sS_X \subset \sS$ and $\sS_Z \subset \sS$ are products of $X$-type and $Z$-type single-site Paulis, respectively, with no additional phase factors. We sometimes write $\sS(C)$, $\sP(C)$, and so on, to emphasize the dependence of these objects on the code $C$. We often omit $G$ and write simply ``Pauli code,'' either when $G$ is understood from context or when it does not need to be named explicitly. Similarly, we often refer to CSS Pauli codes simply as CSS codes. A Pauli code is \textbf{Lagrangian} if, for any $A \in \sP$, $[A, \sS] = 0$ implies $A \in \mathrm{U}(1) \sS$. That is, if a Pauli commutes with all stabilizers, then it is itself a stabilizer up to a scalar phase. We refer to a Pauli code as an \textbf{operator Pauli code} when we want to emphasize the distinction with projective Pauli codes as defined below.
\end{defn}

Pauli codes specify certain states of a quantum system; this is what gives the subgroup $\sS$ its physical meaning. A \textbf{code state} is a state $\omega$ on $\Aloc$ for which $\omega(s) = 1$ for all $s \in \sS$.  In language that may be more familiar to many readers, all stabilizers have expectation value equal to one.  When the code is Lagrangian, there is a unique code state on the infinite lattice, and it is a pure state \cite{Schlingemann_2008,Ruba_2024,Ruba_Yang_2025_BulkBoundary,Cheng_2026_GroundStates}. This fact should not be confused with the well-known ground-state degeneracy of many Lagrangian Pauli codes on finite periodic lattices.

In Proposition~\ref{prop:finite-stabilizer-generation} below, it is shown that a finite number of stabilizers $s_1, \dots, s_k \in \sS$, together with their translates, generate $\sS$ as an abelian group.  The unique code state of a Lagrangian Pauli code is the unique ground state in which all stabilizers have eigenvalue $+1$ for the Hamiltonian
\begin{equation}
H = - \sum_{t \in \T} \sum_{i = 1}^k \big( \tau_t(s_i)  + \text{H.c.} \big) .
\end{equation}
(The Hamiltonian $H$ depends on the choice of generators, but the unique code state does not.)
With this construction in mind, we will refer to the unique code state as the ground state of a Pauli code, and sometimes we will use Hamiltonians to present examples of Pauli codes.  However, in this paper, Pauli codes as formally defined do not come with a choice of Hamiltonian.

We normally hold the translation symmetry $\T$ fixed. However, it is sometimes useful to pass to a finite-index subgroup $\T'\subset\T$. This is called \textbf{coarse-graining}~\cite{Haah_2013}, and it enlarges the crystalline unit cell while retaining every degree of freedom. This restriction of symmetry does not itself deform the lattice. Grouping the degrees of freedom in each enlarged cell gives a cell lattice with translation group $\T'$, which must still be identified with the standard lattice $\Lambda = \Z^d$ used in our formal definitions. The following operation combines coarse-graining with a lattice deformation; the latter is not part of coarse-graining itself.

\begin{defn}
\label{def:lattice-restructuring}
For a positive integer $N$, \textbf{lattice restructuring by $N$} consists of coarse-graining to $\T_N=\{t^N:t\in\T\}\subset\T$, grouping the sites $Nv+r$ with $r\in\{0,\ldots,N-1\}^d$ into the cell at $Nv$, and uniformly rescaling that cell lattice by $Nv\mapsto v$. The resulting code is again defined on $\Lambda=\Z^d$ with translation group $\T=\Z^d$. Its single-site Hilbert space is $\mathcal H_0^{\otimes N^d}$, with the product $G^{N^d}$-Pauli structure and the stabilizer group inherited from the original code. We denote the restructuring by $N$ of a code $C$ by $i^*_N C$.
\end{defn}

We give an algebraic description of uniform restructuring at the end of Section~\ref{sec:physical-pauli-modules}; that discussion also explains the notation $i^*_N C$.

Uniform restructuring as in Definition~\ref{def:lattice-restructuring} is the only kind of restructuring used in this paper. It preserves the CSS and Lagrangian properties and discards no degrees of freedom. More general lattice restructuring can be used to define a notion of lattice-restructured phase equivalence \cite{Hermele_UQM_talk,Hermele_UQM_AM_talk,Hermele_restructured_inprep}, but we do not make use of these ideas in this paper. While it is helpful to keep in mind that one may wish to view Pauli codes related by lattice restructuring as equivalent, in this paper we do not incorporate restructuring (uniform or otherwise) or coarse-graining in any of the equivalence relations we define on Pauli codes.

\begin{remark} \label{rmk:CSS-lifts}
Definition~\ref{def:Pauli-code} requires the $X$- and $Z$-sector stabilizers of a CSS code to have no additional phase factors. This excludes some Pauli codes that might be considered CSS under other reasonable definitions. For example, with one qubit per lattice site and the standard Pauli structure, the stabilizers $Z_v$ define a CSS code, represented by $H=-\sum_{v\in\Lambda}Z_v$, whereas the stabilizers $-Z_v$, represented by $H=+\sum_{v\in\Lambda}Z_v$, do not. Our convention selects a canonical physical representative of each projective CSS code once the microscopic Pauli structure is fixed; projective codes and their lifts to operator codes are introduced in Section~\ref{sec:physical-pauli-modules}.

For our purposes, nothing is lost by making this restriction. The reason is that, upon coarse-graining, any translation-invariant lift of a projective CSS code is related to the canonical phase-free lift by a depth-one circuit of on-site Pauli gates that is translation-invariant with respect to the enlarged unit cell. Proposition~\ref{prop:pauli-lifts-coarsening} proves this for any two lifts of the same projective Pauli code. Proposition~\ref{prop:operator-lift-after-coarsening} shows that every projective Pauli code admits such a lift after a finite coarse-graining. The distinctions between lifts can nevertheless be of interest when the original translation symmetry is retained, corresponding in some cases to distinct translation-symmetry-enriched topological or fracton orders \cite{Wen_2003,Essin_2013,Pretko_2020_Odd}. We do not keep track of these distinctions here.
\end{remark}

\subsection{Projective Pauli codes}
\label{sec:physical-pauli-modules}

Going back to work of Haah \cite{Haah_2013}, it has been appreciated that translation-invariant Pauli codes can be studied in a module-theoretic fashion, working over the group ring $R = \Z[\T]$. This perspective is elegantly and efficiently expressed in the definition of projective Pauli code given by Ruba and Yang \cite{Ruba_2024}. Here we formulate this definition directly in terms of the finite abelian group $G$, then show how an operator Pauli code determines a projective Pauli code. On a fixed $G$-Pauli-lattice, this construction gives a bijection between projective CSS codes and operator CSS codes as defined above in Section~\ref{subsec:PauliCSS}. We can accordingly pass between these two notions as needed.

It is convenient to think of $R$ as the ring of $d$-variable Laurent polynomials with integer coefficients,
\begin{equation}
R = \Z[\T] \cong \Z[t_1^{\pm1},\ldots,t_d^{\pm1}],
\end{equation}
where $t_i$ translates the lattice by one site in the $i$th coordinate direction. The involution $r\mapsto\overline r$ sends each translation $t$ to $t^{-1}$ and fixes integer coefficients. We also use the coefficient module
\begin{equation}
\RQZ = (\mathbb Q/\Z)\otimes_{\Z}R,
\end{equation}
whose elements are finite Laurent polynomials with coefficients in $\mathbb Q/\Z$. The involution also acts on this module by inverting translations and fixing coefficients.

Let $G$ be a finite abelian group. We use the additive realization of its character group,
\begin{equation}
\widehat G=\Hom_{\Z}(G,\mathbb Q/\Z).
\end{equation}
This is canonically identified with the $\mathrm{U}(1)$-valued character group used above by sending $\chi \in \widehat{G}$ to the character $g\mapsto e^{2\pi i\chi(g)}$. In this notation, $Z(\chi)\ket{g}=e^{2\pi i\chi(g)}\ket{g}$.

\begin{defn}
The $G$-\textbf{Pauli module} is the $R$-module
\begin{equation}
P=(G\oplus\widehat G)\otimes_{\Z}R
  =P_X\oplus P_Z,\qquad
P_X=G\otimes_{\Z}R,\qquad
P_Z=\widehat G\otimes_{\Z}R,
\end{equation}
equipped with its displayed sector decomposition and the standard form
\begin{equation}
\Omega:P\times P\longrightarrow \RQZ,
\qquad
\Omega\big((g,\chi)\otimes r,(h,\psi)\otimes s\big)
=\big(\chi(h)-\psi(g)\big)\overline r\,s,
\end{equation}
extended additively in both arguments.
\end{defn}

As detailed below, elements of $P$ correspond physically to products of Paulis modulo the overall $\mathrm{U}(1)$ phase, while $\Omega$ expresses the commutator of Pauli operators.

The form $\Omega$ is $R$-sesquilinear and antisymmetric:
\begin{equation}
\Omega(rA,sB)=\overline r\,s\,\Omega(A,B),\qquad
\Omega(B,A)=-\overline{\Omega(A,B)}
\end{equation}
for $A,B\in P$ and $r,s\in R$. Thus our sesquilinearity convention is antilinear in the first argument and linear in the second. Its constant coefficient, denoted $\omega(A,B)$, is an  alternating, antisymmetric, translation-invariant $\Z$-bilinear form:
\begin{equation}
\omega(A,A)=0,\qquad
\omega(A,B)=-\omega(B,A),\qquad
\omega(tA,tB)=\omega(A,B).
\end{equation}
The polynomial-valued form is recovered by
\begin{equation} \label{eq:Omega-omega}
\Omega(A,B)=\sum_{t\in\T}\omega(tA,B)t,
\end{equation}
where only finitely many terms are nonzero. Although $\omega$ is alternating, $\Omega(A,A)$ need not vanish as a Laurent polynomial.

\begin{defn}
A \textbf{symplectic isomorphism} of Pauli modules $(P,\Omega)$ and $(P',\Omega')$ is an $R$-module isomorphism $u:P\to P'$ satisfying
\begin{equation}
\Omega'(u(A),u(B))=\Omega(A,B)
\end{equation}
for all $A,B\in P$. It is \textbf{type-preserving} if
\begin{equation}
u(P_X)=P'_X,\qquad u(P_Z)=P'_Z.
\end{equation}
\end{defn}

For the following definitions and correspondence we explicitly allow codes that are not Lagrangian.

\begin{defn}
A $G$-\textbf{projective Pauli code} is the Pauli module $P=(G\oplus\widehat G)\otimes_{\Z}R$ with its standard form $\Omega$, together with an \textbf{isotropic} $R$-submodule $L\subset P$, which means
\begin{equation}
\Omega(A,B)=0\qquad\text{for all }A,B\in L.
\end{equation}
We call $L$ the \textbf{stabilizer submodule}. Its orthogonal complement is
\begin{equation}
L^\perp=\{A\in P:\Omega(A,B)=0\text{ for every }B\in L\},
\end{equation}
and isotropy is equivalent to the condition $L \subset L^\perp$.
The code is \textbf{Lagrangian} if $L=L^\perp$. It is a \textbf{projective CSS code} if
\begin{equation}
L=L_X\oplus L_Z,\qquad L_X=L\cap P_X,\qquad L_Z=L\cap P_Z.
\end{equation}

A symplectic isomorphism $u:P\to P'$ \textbf{relates} two projective Pauli codes with stabilizer submodules $L\subset P$ and $L'\subset P'$ if $u(L)=L'$.
\end{defn} 

If $u$ is a type-preserving symplectic isomorphism relating two projective CSS codes, then $u(L_\nu)=L'_\nu$ for $\nu=X,Z$.

Now we describe the projectivization of an operator Pauli code and the bijective correspondence between operator and projective CSS codes. Fix a $G$-Pauli-lattice. Every Pauli operator $A \in \sP$ has a unique expression
\begin{equation}
A=u \Big[ \prod_{t \in\T} X_{t(0)}(g_t) \Big]
\Big[ \prod_{t \in\T} Z_{t(0)}(\chi_t) \Big],
\qquad u\in\mathrm{U}(1),
\end{equation}
with only finitely many nonzero $g_t\in G$ and $\chi_t\in\widehat G$. Here $0\in\Lambda$ is the origin. Define
\begin{equation}
\pi:\sP\longrightarrow P,\qquad
\pi(A)=\sum_{t\in\T}(g_t,\chi_t)\otimes t.
\end{equation}
The map $\pi$ is a surjective group homomorphism with kernel $\mathrm{U}(1)$, and $\pi(\tau_t(A))=t\pi(A)$. It therefore identifies $\sP/\mathrm{U}(1)$ with the $R$-module $P$, with $\pi(\sPX)=P_X$ and $\pi(\sPZ)=P_Z$. Each element of $P_X$ has a unique representative in $\sPX$ that is a product of single-site $X(g)$ operators with no additional phase, and similarly for $P_Z$.

Equation~\eqref{eq:clock-shift} gives
\begin{equation}
AB A^{-1}B^{-1}
=e^{2\pi i\omega(\pi(A),\pi(B))}\id ,
\end{equation}
so $\omega(\pi(A),\pi(B))$ expresses the commutator phase.
This is shown by first considering a single site, where the commutator of $X(g)Z(\chi)$ and $X(h)Z(\psi)$ has phase $\chi(h)-\psi(g)$, and then observing that phases add over sites. The polynomial-valued form $\Omega(\pi(A),\pi(B))$ records the commutator of $B$ with all translates of $A$. The condition $\Omega(\pi(A),\pi(B))=0$ says that every translate of $A$ commutes with $B$, or equivalently that $A$ commutes with every translate of $B$.

\begin{defn}
The \textbf{projectivization} of an operator $G$-Pauli code $C$ is the projective Pauli code with stabilizer submodule $L=\pi(\sS(C))\subset P$.
\end{defn}

Translation invariance of $\sS(C)$ makes $L$ an $R$-submodule, and commutativity together with translation invariance makes it isotropic. The condition $\sS(C)\cap\mathrm{U}(1)=\{\id\}$ implies that $\pi$ restricts to an isomorphism of abelian groups $\sS(C)\to L$.

\begin{lemma}\label{lem:projectivization-lagrangian}
An operator Pauli code is Lagrangian if and only if its projectivization is Lagrangian.
\end{lemma}

\begin{proof}
Let $L=\pi(\sS(C))$. We have
\begin{equation}
\pi^{-1}(L^\perp)
=\{A\in\sP:As=sA\text{ for every }s\in\sS(C)\},
\qquad
\pi^{-1}(L)=\mathrm{U}(1)\sS(C).
\end{equation}
Since $\pi$ is surjective, $L^\perp=L$ if and only if the Pauli centralizer of $\sS(C)$ equals $\mathrm{U}(1)\sS(C)$. These are precisely the respective Lagrangian conditions.
\end{proof}

Now we establish the finite generation property of the stabilizer group, which we used in Section~\ref{subsec:PauliCSS} to choose a Hamiltonian for a Pauli code.
\begin{proposition} \label{prop:finite-stabilizer-generation}
For any translation-invariant operator Pauli code, not necessarily Lagrangian, there are finitely many stabilizers $s_1,\dots,s_k\in\sS$ whose translates generate $\sS$ as an abelian group.
\end{proposition}

\begin{proof}
The ring $R=\Z[\T]\cong\Z[t_1^{\pm1},\ldots,t_d^{\pm1}]$ is Noetherian. Since $G$ is finite, $P=(G\oplus\widehat G)\otimes_{\Z}R$ is a finitely generated $R$-module, so its submodule $L=\pi(\sS)$ has finitely many $R$-module generators $\ell_1,\ldots,\ell_k$. For each $\ell_i$, let $s_i$ be the unique element of $\sS$ satisfying $\pi(s_i)=\ell_i$. For any $s\in\sS$, we have
\begin{equation}
\pi(s)=\sum_{i=1}^k\sum_{t\in\T}a_{i,t}\,t\ell_i,
\qquad a_{i,t}\in\Z,
\end{equation}
with only finitely many nonzero coefficients. Translation equivariance of $\pi$ implies that $s$ and $\prod_{i,t}\tau_t(s_i)^{a_{i,t}}$ have the same projectivization. Both belong to $\sS$, and $\pi$ is injective on $\sS$ because $\sS\cap\mathrm{U}(1)=\{\id\}$. Hence
\begin{equation}
s=\prod_{i,t}\tau_t(s_i)^{a_{i,t}},
\end{equation}
as required.
\end{proof}

\begin{proposition}[Bijection between operator and projective CSS codes]
\label{prop:css-bijection}
On a fixed $G$-Pauli-lattice, with $G$ finite abelian, projectivization gives a canonical bijection between operator CSS codes and projective CSS codes. This bijection restricts to the Lagrangian codes.
\end{proposition}

\begin{proof}
Let $C$ be an operator CSS code and write $\sS=\sS_X\sS_Z$ as in Definition~\ref{def:Pauli-code}. Since $\pi(\sS_X)\subset P_X$ and $\pi(\sS_Z)\subset P_Z$, we have
\begin{equation}
L=\pi(\sS_X)\oplus\pi(\sS_Z),
\qquad
\pi(\sS_X)=L\cap P_X,\qquad
\pi(\sS_Z)=L\cap P_Z.
\end{equation}
Thus $L$ defines a projective CSS code.

Conversely, let $L=L_X\oplus L_Z\subset P$ define a projective CSS code. Assigning to each element of $P_X$ (respectively $P_Z$) its unique representative that is a product of single-site $X$ (respectively $Z$) operators with no additional phase factor defines translation-equivariant group homomorphisms
\begin{equation}
\sigma_X:P_X\longrightarrow\sPX,\qquad
\sigma_Z:P_Z\longrightarrow\sPZ.
\end{equation}
Here, we use that all operators $X_v(g)$, $g\in G, v\in \Lambda$ commute with each other and similarly for the operators $Z_v(\chi)$, $\chi \in \widehat{G}, v \in \Lambda$.
Isotropy of $L$ implies that their restrictions to $L_X$ and $L_Z$ commute. Consequently,
\begin{equation}
\sigma_L:L\longrightarrow\sP,\qquad
\sigma_L(x+z)=\sigma_X(x)\sigma_Z(z)
\end{equation}
is a translation-equivariant group homomorphism satisfying $\pi\circ\sigma_L=\id_L$. Its image $\sS_L=\sigma_L(L)$ is therefore abelian and translation-invariant. If $\sigma_L(\ell)$ is scalar, then $\ell=\pi(\sigma_L(\ell))=0$, so $\sigma_L(\ell)=\id$. Thus $\sS_L\cap\mathrm{U}(1)=\{\id\}$. Moreover, $\sS_L=\sigma_X(L_X)\sigma_Z(L_Z)$ has $X$- and $Z$-sector subgroups whose elements are products of the corresponding single-site Paulis with no additional phase factors, so it defines an operator CSS code whose projectivization is $L$.

The Lagrangian assertion follows from Lemma~\ref{lem:projectivization-lagrangian}.
\end{proof}

Algebraically, coarse-graining to $\T'\subset\T$ restricts scalars from $R$ to $\Z[\T']$~\cite[Definition~33]{Ruba_2024}. For uniform restructuring, let $N$ be a positive integer and put $\T_N=\{t^N:t\in\T\}$. The isomorphism $\T\to\T_N$, $t\mapsto t^N$, implements the re-identification after coarse-graining. The combined operation on modules is restriction of scalars along
\begin{equation}
 i_N:R\longrightarrow R,\qquad i_N(t)=t^N.
\end{equation}
For an $R$-module $M$, write $i_N^*M$ for the same abelian group with $r\in R$ acting by $i_N(r)$; use the same notation degreewise for complexes. For a code $C$, the notation $i_N^*C$ for its uniform restructuring by $N$ was introduced in Definition~\ref{def:lattice-restructuring}. Its Pauli and stabilizer modules have these restricted actions, while its commutator form is the one induced by the grouped Pauli structure. A new translation $t$ acts as the original translation $t^N$.

\subsection{Lifting projective to operator Pauli codes}
\label{subsec:lifting}

Every operator Pauli code determines a projective Pauli code---its projectivization---as discussed above. Here we discuss the reverse problem of lifting a projective code to an operator code. Ruba and Yang~\cite[Appendix~A.3]{Ruba_Yang_2025_BulkBoundary} show that any isotropic subgroup of the projective Pauli group admits a homomorphic lift to the operator Pauli group, without imposing translation equivariance. We identify a group-cohomological obstruction to a lift preserving the original translation symmetry; this obstruction vanishes for CSS codes and, in general, after a suitable coarse-graining, so every projective Pauli code admits an operator lift after coarse-graining. We then show that any two translation-invariant operator lifts of the same projective code are related by a depth-one circuit of on-site Pauli gates that preserves translations after finite coarse-graining.

Throughout this subsection we fix a $G$-Pauli-lattice and write $n=|G|$, so that $nP=0$. For $N\geq1$, let
\begin{align*}
I&=(t_1-1,\ldots,t_d-1)\subset R \\
\T_N&=\langle t_1^N,\ldots,t_d^N\rangle\subset\T \\
J_N&=(t_1^N-1,\ldots,t_d^N-1)\subset R.
\end{align*} 
For $m\geq1$ we write $R_m=(\Z/m)[\T]$, and use the same letters for the images of $I$ and $J_N$ in $R_m$.

\begin{lemma}\label{lem:lifts}
Let $L\subset P$ be an isotropic $R$-submodule.
\begin{enumerate}
\item[(a)] The group $\pi^{-1}(L)\subset\sP$ is abelian, and there is a group homomorphism $s:L\to\sP$ with $\pi s=\id_L$.
\item[(b)] Any two such homomorphisms $s,s'$ differ by a character: $s'(\ell)=e^{2\pi i\eta(\ell)}s(\ell)$ for some $\eta\in\Hom_{\Z}(L,\mathbb Q/\Z)$.
\item[(c)] Let $\T'\subset\T$ be a subgroup. If $s$ as in (a) is $\T'$-equivariant, then $s(L)$ is a $\T'$-invariant abelian subgroup of $\sP$ that projectivizes back to $L$ and whose only scalar operator is the identity. Conversely, any such subgroup $\sS$ is $s(L)$ for a unique such $s$, namely the inverse of $\pi|_{\sS}:\sS\to L$.
\end{enumerate}
\end{lemma}

\begin{proof}
For $A,B\in\pi^{-1}(L)$, the commutator $ABA^{-1}B^{-1}$ is the scalar $e^{2\pi i\omega(\pi(A),\pi(B))}$. Here $\omega(\pi(A),\pi(B))$ is the constant coefficient of $\Omega(\pi(A),\pi(B))$, which vanishes because $L$ is isotropic. So $\pi^{-1}(L)$ is abelian, and it is an extension of $L$ by $\mathrm U(1)$. Since $\mathrm U(1)$ is divisible, the identity of $\mathrm U(1)$ extends to a homomorphism $r:\pi^{-1}(L)\to\mathrm U(1)$. For $\ell\in L$, set $s(\ell)=r(A)^{-1}A$, where $A$ is any element of $\pi^{-1}(L)$ with $\pi(A)=\ell$. This does not depend on the choice of $A$, because $r(uA)=r(u)r(A)=u\,r(A)$ for $u\in\mathrm U(1)$. It is a homomorphism because $\pi^{-1}(L)$ is abelian, and $\pi s=\id_L$. This proves (a).

For (b), $s'(\ell)s(\ell)^{-1}$ lies in the kernel of $\pi$, so it is a scalar, and it depends homomorphically on $\ell$ because $\pi^{-1}(L)$ is abelian. Since $nL=0$, we have $s(\ell)^n=s(n\ell)=\id$, and similarly for $s'$. Hence the scalar is an $n$th root of unity, and $\eta$ takes values in $\mathbb Q/\Z$.

For (c), suppose $s$ is $\T'$-equivariant and let $\sS=s(L)$. It is an abelian subgroup of $\sP$ with $\pi(\sS)=L$, and it is $\T'$-invariant because $\tau_t(s(\ell))=s(t\ell)$. If $s(\ell)$ is a scalar, then $\ell=\pi(s(\ell))=0$, so $s(\ell)=\id$. Thus $\sS\cap\mathrm U(1)=\{\id\}$. Conversely, let $\sS$ be such a subgroup with $\pi(\sS)=L$. Since $\sS\cap\mathrm U(1)=\{\id\}$, the restriction $\pi|_{\sS}$ is an isomorphism onto $L$; let $s$ be its inverse. For $t\in\T'$, both $\tau_t(s(\ell))$ and $s(t\ell)$ lie in $\sS$ and project to $t\ell$, so they are equal. Uniqueness holds because $s(\ell)$ must be the unique element of $\sS$ over $\ell$.
\end{proof}

The second lemma is where coarse-graining enters. It is used twice below, once for the existence of lifts and once for comparing them.

\begin{lemma}\label{lem:coarsening}
Let $m\geq1$, let $M$ be a finitely generated $R_m$-module, and let $K\subset M$ be a submodule. There is $N\geq1$ such that $K\cap J_NM\subset IK$.
\end{lemma}

\begin{proof}
The ring $R_m$ is Noetherian, so the Artin--Rees lemma~\cite[Tag~00IN]{stacks-project} gives $k\geq1$ such that $K\cap I^kM\subset IK$. The ring $R_m/I^k$ is finite, since $R_m/I\cong\Z/m$ and each $I^j/I^{j+1}$ is a finitely generated $R_m/I$-module. The $t_i$ are units in $R_m/I^k$, so they have finite order there. Choose $N$ divisible by these orders. Then $t_i^N-1\in I^k$ for every $i$, so $J_NM\subset I^kM$ and
\begin{equation}
 K\cap J_NM\subset K\cap I^kM\subset IK.
\end{equation}
\end{proof}

\begin{proposition}[Group-cohomological obstruction to lifting]
\label{prop:translation-lift-obstruction}
Fix a projective Pauli code with stabilizer submodule $L\subset P$. Let $\widehat L=\Hom_{\Z}(L,\mathbb Q/\Z)$, with $\T$ acting by $(t\cdot\alpha)(\ell)=\alpha(t^{-1}\ell)$ for $\alpha\in\widehat L$. Let $s:L\to\sP$ be a group homomorphism satisfying $\pi s=\id_L$, as in Lemma~\ref{lem:lifts}(a), and define $\mu_t(\ell)\in\mathbb Q/\Z$ for $t\in\T$ and $\ell\in L$ by
\begin{equation}
\tau_t\big(s(t^{-1}\ell)\big)=e^{2\pi i\mu_t(\ell)}\,s(\ell).
\end{equation}
Then each $\mu_t$ belongs to $\widehat L$, and $t\mapsto\mu_t$ is a $1$-cocycle. Its class
\begin{equation}
[\mu]\in H^1(\T,\widehat L)
\end{equation}
does not depend on the choice of $s$. It vanishes if and only if $L$ is the projectivization of a translation-invariant operator Pauli code.
\end{proposition}

\begin{proof}
Since $\pi$ is translation-equivariant, the homomorphism $L\to\sP$ given by $\ell\mapsto\tau_t(s(t^{-1}\ell))$ is a right inverse to $\pi$. By Lemma~\ref{lem:lifts}(b), it differs from $s$ by a character, which is $\mu_t$. Applying $\tau_t$ to the defining relation of $\mu_u$ at $t^{-1}\ell$ gives
\begin{equation}
\mu_{tu}(\ell)=\mu_t(\ell)+\mu_u(t^{-1}\ell),
\end{equation}
that is, $\mu_{tu}=\mu_t+t\cdot\mu_u$, which is the cocycle condition.

By Lemma~\ref{lem:lifts}(b), the other homomorphisms $s'$ with $\pi s'=\id_L$ are exactly $s'(\ell)=e^{2\pi i\eta(\ell)}s(\ell)$ with $\eta\in\widehat L$. The corresponding cocycle is
\begin{equation}
\mu'_t(\ell)=\mu_t(\ell)+\eta(t^{-1}\ell)-\eta(\ell),
\end{equation}
that is, $\mu'_t=\mu_t+t\cdot\eta-\eta$. So $\mu'$ and $\mu$ differ by the coboundary of $\eta$, and every cocycle cohomologous to $\mu$ arises in this way. Hence $[\mu]$ does not depend on $s$, and $[\mu]=0$ if and only if some $s'$ has $\mu'=0$, that is, some $s'$ is translation-equivariant. By Lemma~\ref{lem:lifts}(c) with $\T'=\T$, this holds if and only if $L$ is the projectivization of a translation-invariant operator Pauli code.
\end{proof}

\begin{remark}\label{rmk:lift-obstruction-subgroups}
Proposition~\ref{prop:translation-lift-obstruction} and its proof hold with $\T$ replaced by any subgroup $\T'\subset\T$. For a fixed $s$, the cocycle for $\T'$ is the restriction of $\mu$, so the obstruction for $\T'$ is the restriction of $[\mu]$ to $H^1(\T',\widehat L)$. For a projective CSS code, the phase-free lift $\sigma_L$ from the proof of Proposition~\ref{prop:css-bijection} is translation-equivariant, so $[\mu]=0$.
\end{remark}

\begin{proposition}
\label{prop:operator-lift-after-coarsening}
\label{cor:obstruction-vanishes-coarsening}
Every projective Pauli code with stabilizer submodule $L\subset P$ admits an operator Pauli representative after a suitable coarse-graining. More precisely, for some $N\geq1$ there is a $\T_N$-equivariant group homomorphism $s:L\to\sP$ satisfying $\pi s=\id_L$. Equivalently, the restriction of $[\mu]$ to $H^1(\T_N,\widehat L)$ vanishes. Restructuring by $N$ therefore gives an operator Pauli code lifting the restructured projective code.
\end{proposition}

\begin{proof}
The equivalence of the two statements is Remark~\ref{rmk:lift-obstruction-subgroups} with $\T'=\T_N$. Let $m=2n$, and write $\mu_j\subset\mathrm U(1)$ for the group of $j$th roots of unity. Every $A\in\pi^{-1}(L)$ can be written uniquely as $A=c\,\sigma_X(x)\sigma_Z(z)$ with $c\in\mathrm U(1)$, $x\in P_X$, $z\in P_Z$ and $x+z=\pi(A)$, where $\sigma_X$ and $\sigma_Z$ are the phase-free representatives from the proof of Proposition~\ref{prop:css-bijection}. Let $E\subset\pi^{-1}(L)$ consist of those $A$ with $c\in\mu_m$. The shift--clock commutation phases lie in $\mu_n\subset\mu_m$, so $E$ is a group. It is abelian by Lemma~\ref{lem:lifts}(a), and translation-invariant because $\sigma_X$ and $\sigma_Z$ are translation-equivariant. Every element of $E$ has order dividing $m$. Indeed, let $\zeta\in\mu_n$ be the phase with $\sigma_Z(z)\sigma_X(x)=\zeta\,\sigma_X(x)\sigma_Z(z)$. Since $\sigma_X$ and $\sigma_Z$ are homomorphisms and $nP=0$,
\[
(c\,\sigma_X(x)\sigma_Z(z))^{2n}=c^{2n}\zeta^{n(2n-1)}\sigma_X(2nx)\sigma_Z(2nz)=\id.
\]
Writing $E$ additively, we have an exact sequence
\[
0\to\mu_m\to E\xrightarrow{\pi}L\to0
\]
of $R_m$-modules. Since $P$ is finitely generated over the Noetherian ring $R_n$, so is $L$, and lifts of its generators together with a generator of $\mu_m$ generate $E$. Translations fix scalars, so $I\mu_m=0$, and Lemma~\ref{lem:coarsening} with $K=\mu_m$ and $M=E$ gives $N$ with $\mu_m\cap J_NE=0$. So $\mu_m$ embeds in $E/J_NE$.

Since $\mathrm U(1)$ is divisible, the inclusion $\mu_m\subset\mathrm U(1)$ extends to a homomorphism $E/J_NE\to\mathrm U(1)$. Its pullback $r:E\to\mathrm U(1)$ is the identity on scalars and is $\T_N$-invariant. For $\ell\in L$, set $s(\ell)=r(e)^{-1}e$ for any $e\in E$ with $\pi(e)=\ell$. As in the proof of Lemma~\ref{lem:lifts}(a), this is a well-defined homomorphism with $\pi s=\id_L$, and it is $\T_N$-equivariant because $r$ is $\T_N$-invariant. By Lemma~\ref{lem:lifts}(c), $s(L)$ is a $\T_N$-invariant stabilizer group; restructuring by $N$ yields the required operator Pauli code.
\end{proof}

\begin{proposition}
\label{prop:pauli-lifts-coarsening}
Any two translation-invariant operator Pauli codes with the same projective stabilizer submodule $L\subset P$ are related by a depth-one circuit of on-site Pauli gates that is invariant under the subgroup $\T_N$ for some $N\geq1$.
\end{proposition}

\begin{proof}
Let $\sS_0,\sS_1\subset\sP$ be the stabilizer groups of the two codes. By Lemma~\ref{lem:lifts}(c) with $\T'=\T$, we have $\sS_a=s_a(L)$ for translation-equivariant homomorphisms $s_a$ with $\pi s_a=\id_L$, and by Lemma~\ref{lem:lifts}(b),
\begin{equation}\label{eq:lift-phase}
 s_1(\ell)=e^{2\pi i\chi(\ell)}s_0(\ell)
\end{equation}
for some $\chi\in\widehat L$. Since $s_0$ and $s_1$ are translation-equivariant, $\chi(t\ell)=\chi(\ell)$ for all $t\in\T$.

We construct the circuit we will use to prove the claim. Fix $N\geq1$, and for $A,B\in P$ set
\begin{equation}\label{eq:omega-N}
 \omega_N(A,B)=\sum_{t\in\T_N}\omega(tA,B),
\end{equation}
which is a finite sum. Let $p\in P$ be supported in the cell $\{0,\ldots,N-1\}^d\subset\Lambda$, and let $\rho\in\sP$ be the product of single-site Pauli operators, with no phase factor, such that $\pi(\rho)=p$. The translates $\tau_t(\rho)$ for $t\in\T_N$ have disjoint supports. Let $U=\prod_{t\in\T_N}\tau_t(\rho)$. This product has infinite support, but conjugation by $U$ is well defined on local operators and is a $\T_N$-invariant depth-one circuit of on-site Pauli gates. A Pauli operator $A$ meets only finitely many of these translates, and the commutator formula of Section~\ref{sec:physical-pauli-modules} gives
\begin{equation}
 UAU^{-1}=e^{2\pi i\,\omega_N(p,\pi(A))}A.
\end{equation}
If
\begin{equation}\label{eq:lift-condition}
 \omega_N(p,\ell)=\chi(\ell)\qquad\text{for all }\ell\in L,
\end{equation}
then by \eqref{eq:lift-phase}, $U$ conjugates $s_0(\ell)$ to $s_1(\ell)$ for every $\ell\in L$, and hence $\sS_0$ onto $\sS_1$. So, it remains to show that we can choose $N$ and $p$ satisfying \eqref{eq:lift-condition}.

Reindexing the sum in \eqref{eq:omega-N} shows that $\omega_N(A,B)$ does not change when $A$ or $B$ is changed by an element of $J_NP$. So $\omega_N$ is a pairing on the finite group $P/J_NP$. Every class in $P/J_NP$ has a unique representative supported in the cell. For two such representatives $p$ and $q$, only the term $t=1$ can contribute to $\omega_N(p,q)$ in Eq.~\eqref{eq:omega-N}, so $\omega_N(p,q)$ is the sum over the sites of the cell of the on-site pairing $((g,\chi),(h,\psi))\mapsto\chi(h)-\psi(g)$ on $G\oplus\widehat G$. This on-site pairing is perfect, so $\omega_N$ is perfect on $P/J_NP$. Hence every homomorphism $P/J_NP\to\mathbb Q/\Z$ is of the form $\omega_N(p,-)$ for some $p$ supported in the cell.

Consequently, \eqref{eq:lift-condition} has a solution as soon as $\chi$ vanishes on $L\cap J_NP$. Indeed, $\chi$ then defines a homomorphism on the image of $L$ in $P/J_NP$. Since $\mathbb Q/\Z$ is divisible, it extends to a homomorphism $P/J_NP\to\mathbb Q/\Z$, which is $\omega_N(p,-)$ for some $p$.

Finally, $P$ is a finitely generated $R_n$-module, and Lemma~\ref{lem:coarsening} with $K=L$ and $M=P$ gives $N$ with $L\cap J_NP\subset IL$. Since $\chi$ is translation-invariant, it vanishes on $IL$, and hence on $L\cap J_NP$.
\end{proof}


\section{From Pauli codes to fusion theories}
\label{sec:pauli-to-fusion}

This section constructs the fusion theory of a projective Pauli code and, for a CSS code, its $X$-sector fusion theory. Section~\ref{sec:fh-fusion-duality} recalls the fusion-complex framework and duality conventions of Ref.~\cite{Shirley_2026_BFC} and enlarges its class of tame representatives to include uniformly quasi-free complexes. Section~\ref{subsec:pcf-direct} constructs the code fusion complex, giving a well-defined function from codes to fusion theories. Section~\ref{subsec:quasi-free} constructs UQF code fusion complexes: mathematically convenient representatives that retain the microscopic interpretation of Pauli operators, stabilizers, and excitations at the chain level. Appendix~\ref{appendix:css-fusion-complexes} compares these constructions with the $\Z_n$ Pauli fusion complexes of Ref.~\cite[Sec.~III~B]{Shirley_2026_BFC} and extends that construction to codes with general finite abelian on-site groups.

\subsection{Fusion complexes and duality}
\label{sec:fh-fusion-duality}

We review the fusion complexes and duality of Ref.~\cite{Shirley_2026_BFC}, extending its definition of tame complex to include uniformly quasi-free complexes as discussed below.  Apart from that extension, Ref.~\cite{Shirley_2026_BFC} should be consulted for additional details, including some background material on the derived category. We write $R_n=R/nR$. Chain complexes are homologically graded, with differential $d_i:F_i\to F_{i-1}$;
the shift satisfies $(F[s])_i=F_{i-s}$ and
$d^{F[s]}=(-1)^s d^F$. 

\begin{defn}
\label{def:fh-fusion-complex}
A \textbf{fusion complex} is a chain complex of $R$-modules $F$ whose homology is
finitely generated over $R$, is $\Z$-torsion, and vanishes outside degrees
$[-d,0]$. Its \textbf{fusion theory} is its quasi-isomorphism class, or
equivalently its isomorphism class in the derived category $\mathrm D(R)$.
Its fusion modules are $Q_i(F)=H_{-(i+1)}(F)$ for $0\leq i<d$. The \textbf{fusion order} of a fusion theory is the smallest positive integer annihilating the homology of $F$.
A fusion complex is \textbf{pointlike} when its homology is concentrated
in degree $-1$.
\end{defn}

While the terms of a fusion complex need not themselves be finitely generated, every fusion complex is perfect over $R$: it is quasi-isomorphic to a bounded complex of finitely generated free $R$-modules. We now specify the concrete representatives used in this paper.

For $n\geq2$, an $R_n$-module $M$ is \textbf{quasi-free} if $M\cong M_0\otimes_{\Z_n}R_n$ for some $\Z_n$-module $M_0$, following Ref.~\cite[Definition~16]{Ruba_2024}. We note that $M_0$ is not required to be finitely generated. The Pauli module of a $G$-projective Pauli code is finitely generated and quasi-free over $R_n$ whenever $n$ annihilates $G$.

\begin{defn}
\label{def:fh-termwise-quasi-free}
An $R$-complex $F$ is \textbf{uniformly quasi-free} (UQF) if there exists a single integer $N\geq2$ such that $NF_i=0$ for every $i$, and each $F_i$, regarded as an $R_N$-module, is finitely generated and quasi-free.
\end{defn}

Equivalently, by the structure theorem for finite abelian groups, each term admits an $R$-module isomorphism $F_i\cong\bigoplus_{j=1}^{r_i}R_{m_{ij}}$, where $r_i$ is finite, $m_{ij}\geq2$, and every $m_{ij}$ divides the same integer $N$. The empty direct sum is allowed and corresponds to the zero module.

\begin{defn}
\label{def:fh-tame}
A complex is \textbf{$\Z$-tame} if it is bounded and its terms are finitely generated free $R$-modules. For $n\geq2$, it is \textbf{$\Z_n$-tame} if its terms are finitely generated free $R_n$-modules, with no boundedness assumption. In this paper a complex is \textbf{tame} if it is $\Z$-tame or uniformly quasi-free. A \textbf{tame fusion complex} is a fusion complex satisfying this condition.
\end{defn}

This extends the convention of Ref.~\cite{Shirley_2026_BFC}, where tame means $\Z$-tame or $\Z_n$-tame for some $n$. The meanings of $\Z$-tame and $\Z_n$-tame themselves are unchanged, and every $\Z_n$-tame complex is UQF. The enlargement has no effect on fusion theories: their definition is unchanged, and every fusion theory already has a $\Z$-tame representative, as well as a $\Z_n$-tame representative for some $n$ by Corollary~\ref{cor:tame-representatives}. In Section~\ref{sec:fh-braided} we show that expanding the class of tame fusion complexes also leaves braided fusion theories unchanged. UQF fusion complexes can be motivated and interpreted physically just as in the $\Z_n$-tame case, following the discussion of Ref.~\cite[Sec. 2]{Shirley_2026_BFC}. The key point is that the term $F_i$ can be understood as describing configurations of objects valued in the finite abelian group $\oplus_{j=1}^{r_i} \Z_{m_{i j}}$ at each site of a $d$-dimensional hypercubic lattice.

It was conjectured in \cite{Shirley_2026_BFC}
that a fusion theory encodes the universal fusion and mobility data of the excitations of a translation-invariant gapped abelian phase, for a suitable definition of the latter. In particular, elements of $Q_0$ correspond to superselection sectors of pointlike excitations above the ground state, while the higher fusion modules ($Q_i$ with $i > 0$) capture extended excitations. The fusion modules are important invariants of a fusion theory, but fusion theories also contain additional information not determined by the collection of fusion modules.

The dual of an $R$-module $M$, using rational coefficients, is denoted
\begin{equation}
M^* = \Hom_R(\overline{M}, \RQZ) .
\end{equation}
The chain complex obtained by placing $M$ in degree zero, with all other terms zero, is denoted $M[0]$, and we often identify $M$ with $M[0]$.

The rational dual of a fusion complex plays an important role in the theory of fusion complexes and BFCs, and throughout this paper.  For a chain complex $F$ of $R$-modules, its {\bf naive dual} is
\begin{equation}
 D(F)=\Hom_R(\overline F,\RQZ) .
\end{equation}
Here we identify $\RQZ$ with $\RQZ[0]$ and $\Hom_R$ denotes the Hom-complex.  
Explicitly we have $(D(F))_i=F^*_{-i}$ and
$d_i^{D(F)}=(-1)^{i-1}d^*_{1-i}$.  Upon freely identifying $R$-modules with single-term chain complexes as above, we can correspondingly identify $M^*$ with $D(M)$ for any $R$-module $M$. There is a canonical evaluation chain map $\can_F:F\to D^2(F)$, with degree-$i$ component $(-1)^i\can_{F_i}$, where $\can_{F_i}$ is the canonical evaluation map of modules $F_i \to F^{**}_i$.

The above duality is called naive because it is not derived, which means that for a general chain complex $F$, the quasi-isomorphism type of $D(F)$ is not solely determined by the quasi-isomorphism type of $F$.  We thus also introduce the {\bf derived dual}
\begin{equation}
\mathbb D(F)=\operatorname{RHom}_R(\overline F,\RQZ) ,
\end{equation}
where 
$\RHom_R$ is the derived Hom-complex.  On tame complexes, naive and derived duality agree, in the sense that $D(F) \cong \mathbb D(F)$ in $\mathrm D (R)$, as discussed in more detail below.

We choose a concrete model of the derived duality by fixing once and for all a
bounded injective resolution
\begin{equation}
 \chi:\RQZ\longrightarrow I
 \label{eq:fh-injective-model}
\end{equation}
with a compatible involution on the $K$-injective complex $I$, as constructed in
Ref.~\cite[Appendix~F]{Shirley_2026_BFC}. Then
$D_I(F) := \Hom_R(\overline F,I)$ computes $\mathbb D(F)$ for every complex
$F$ and sends quasi-isomorphisms to quasi-isomorphisms. Postcomposition with
$\chi$ gives $\chi_*:D(F)\to D_I(F)$.

For every tame complex $F$ in the sense of Definition~\ref{def:fh-tame}, the map $\chi_*:D(F)\to D_I(F)$ is a natural quasi-isomorphism, by Lemma~\ref{lem:tame-naive-derived}. Consequently, naive duality sends quasi-isomorphisms between tame complexes to quasi-isomorphisms, and the quasi-isomorphism type of a tame complex determines the quasi-isomorphism type of its naive dual.

UQF complexes have additional useful chain-level properties. For a finitely generated quasi-free module $M\cong M_0\otimes_{\Z_n}R_n$, its dual is $M^*\cong\widehat M_0\otimes_{\Z_n}R_n$, where $\widehat M_0=\operatorname{Hom}_{\Z}(M_0,\Q/\Z)$. In particular,
\begin{equation}
R_m^*=\Hom_R(\overline{R_m},\RQZ)\cong {}_m(\RQZ)\cong R_m,
\end{equation}
where ${}_m(\RQZ)$ is the submodule annihilated by $m$. Thus $D(F)$ is UQF with the same common annihilator whenever $F$ is UQF, and Pontryagin duality for finite abelian groups makes $\can_F:F\to D^2(F)$ a chain isomorphism. These properties play an important role in the CSS-realization construction of Section~\ref{subsec:realization} and the hyperbolic construction of Section~\ref{sec:fh-hyperbolic}.

For every fusion complex $F$, there is a canonical evaluation quasi-isomorphism $\can_F^I:F\to D_I^2(F)$. On the full subcategory $\mathcal F(R)\subset\mathrm D(R)$ of fusion complexes, this induces a natural isomorphism $\can:\id\xrightarrow{\sim}\mathbb D^2$. For these derived biduality statements and the underlying duality conventions, see Ref.~\cite[Appendices~B, D, E, and F]{Shirley_2026_BFC}.

\begin{defn}
\label{def:fh-proper-complete}
A fusion complex $F$, equivalently its fusion theory $[F]$, is \textbf{proper} if both $F$ and $\mathbb D(F)$
have homology concentrated in nonpositive degrees. It is \textbf{complete}
if both have homology concentrated in negative degrees.
\end{defn}

The derived dual of a proper fusion complex is again a proper
fusion complex, and similarly for complete complexes
\cite[Appendix~E]{Shirley_2026_BFC}. We will also use the fact that every
fusion theory has a $\Z_N$-tame representative for some $N$; see
Corollary~\ref{cor:tame-representatives}. A representative of
a proper or complete theory has the same property. 
\subsection{\texorpdfstring{Fusion theories of Pauli and CSS codes}{Fusion theories of Pauli and CSS codes}}
\label{subsec:pcf-direct}

Let $C=(P,\Omega, L)$ be a projective Pauli code, and write $i:L\hookrightarrow P$
for the inclusion. We denote the standard form $\Omega$ on $P$ and its associated module isomorphism by the same symbol:
\begin{equation}
 \Omega:P\xrightarrow{\cong}P^*,
 \qquad \Omega(p)(\overline q)=\Omega(q,p).
 \label{eq:pcf-omega-map}
\end{equation}
Isotropy makes the following map well defined:
\begin{equation}
 j_C:L\longrightarrow D(P/L),
 \qquad
 j_C(\ell)(\overline{p+L})=\Omega(p,\ell).
 \label{eq:pcf-isotropic-map}
\end{equation}
It is injective, because $\Omega$ is perfect on $P$.
Using the fixed resolution in Eq.~\eqref{eq:fh-injective-model}, let
$j_C^I=\chi_*j_C:L[0]\to D_I(P/L)$.

\begin{defn}
\label{def:pcf-code-cone}
The \textbf{code fusion complex} of a projective Pauli code $C$ is
\begin{equation}
 F(C)=\cone\bigl(j_C^I:L[0]\longrightarrow D_I(P/L)\bigr).
 \label{eq:pcf-code-cone}
\end{equation}
Its quasi-isomorphism class $[F(C)]$ is the \textbf{fusion theory of
the code}. Our cone convention is
$\cone(f)_k=B_k\oplus A_{k-1}$ for $f:A\to B$, with differential
$(b,a)\mapsto(d_Bb+f(a),-d_Aa)$.
In particular, $F(C)_k=\Hom_R(\overline{P/L},I_k)$ with an additional
summand $L$ in degree $1$.
\end{defn}

\begin{remark}
If $n$ annihilates $P$, then it also annihilates both 
$L$ and $D_I(P/L)$. In this case $F(C)$ is naturally a complex of $R_n$-modules, being the cone of a map of complexes of $R_n$-modules.
\end{remark}

\begin{proposition}
\label{prop:pcf-homology}
The complex $F(C)$ is a fusion complex, and its fusion theory
is independent of the chosen injective resolution. Its homology is
\begin{align}
 H_k(F(C))&=0 &&(k>0),\nonumber\\
 H_0(F(C))&\cong L^\perp/L,\label{eq:pcf-homology-zero}\\
 H_{-(r+1)}(F(C))
 &\cong\Ext_R^{r+1}(\overline{P/L},\RQZ)
 &&(r\geq0).
 \label{eq:pcf-charge-modules}
\end{align}
\end{proposition}

\begin{proof}
The degree-zero homology of $D_I(P/L)$ is $D(P/L)$. The isomorphism $\Omega:P\to P^*$ of Eq.~\eqref{eq:pcf-omega-map} restricts to an isomorphism $L^\perp\cong D(P/L)$, under which $j_C$ becomes the inclusion $L\subset L^\perp$. The long exact homology sequence
of the cone
\begin{equation}
      \begin{tikzcd}[ampersand replacement=\&, column sep=1.4em]
            \cdots \arrow[r] \& H_k(L[0]) \arrow[r,"(j_C^I)_*"] \& H_k(D_I(P/L)) \arrow[r] \& H_k(F(C)) \arrow[r] \& H_{k-1}(L[0]) \arrow[r] \& \cdots
      \end{tikzcd}
      \label{eq:pcf-cone-les}
\end{equation}
therefore gives Eqs.~\eqref{eq:pcf-homology-zero}
and~\eqref{eq:pcf-charge-modules}, and vanishing in positive degrees.
For a positive integer $n$ annihilating $P$, the finite-coefficient comparison
of Ref.~\cite[Appendix~F]{Shirley_2026_BFC} gives
\begin{equation}
 \Ext_R^k(\overline{P/L},\RQZ)
 \cong\Ext_{R_n}^k(\overline{P/L},R_n).
 \label{eq:pcf-coefficient-comparison}
\end{equation}
The right-hand side is finitely generated over $R_n$, since $P/L$ is
finitely generated and $R_n$ is Noetherian. The left-hand side vanishes
for $k>d$, since $\RQZ$ has injective dimension $d$. Also,
$L^\perp/L$ is a finitely generated subquotient of $P$ annihilated
by $n$. These are exactly the conditions of
Definition~\ref{def:fh-fusion-complex}. Finally, the map defining
the cone is the image of the fixed module map $j_C$ under the natural
ordinary-to-derived comparison $\chi_*$ induced by the resolution in
Eq.~\eqref{eq:fh-injective-model}. Changing its injective model does
not change the resulting derived cone up to isomorphism.
\end{proof}

\begin{defn}
A Pauli code $C$ is \textbf{acyclic} if its fusion theory is zero.  Equivalently, $C$ is acyclic if $H_i(F(C)) = 0$ for all $i \in \Z$.
\end{defn}

\begin{remark}
\label{rmk:pcf-lagrangian-truncation}
If $C$ is Lagrangian, then $j_C$ identifies $L$ with
$H_0(D_I(P/L))$, and the cone is the canonical truncation
\begin{equation}
 F(C)\simeq\tau_{\leq-1}\mathbb D(P/L).
 \label{eq:pcf-lagrangian-truncation}
\end{equation}
\end{remark}
Suppose now that $C$ is CSS. Write
$P=P_X\oplus P_Z$, $L=L_X\oplus L_Z$.
The Pauli form vanishes within each sector, so the map $j_C$
of Eq.~\eqref{eq:pcf-isotropic-map} has only cross-sector components.
Explicitly these are
\begin{align}
 j_X:L_X&\longrightarrow D(P_Z/L_Z),&
 j_X(x)(\overline{z+L_Z})&=\Omega(z,x),\nonumber\\
 j_Z:L_Z&\longrightarrow D(P_X/L_X),&
 j_Z(z)(\overline{x+L_X})&=\Omega(x,z).
 \label{eq:pcf-sector-maps}
\end{align}
\begin{defn}
\label{def:pcf-sector-cones}
The \textbf{X-sector} and \textbf{Z-sector fusion complexes}
of a projective CSS code are
\begin{equation}
 F_X(C)=\cone\bigl(L_Z\xrightarrow{\chi_*j_Z}D_I(P_X/L_X)\bigr),
 \qquad
 F_Z(C)=\cone\bigl(L_X\xrightarrow{\chi_*j_X}D_I(P_Z/L_Z)\bigr).
 \label{eq:pcf-sector-cones}
\end{equation}
Their fusion theories are the corresponding quasi-isomorphism classes.
\end{defn}

The sector label specifies the violated stabilizers: $F_X$ describes
excitations of $X$ stabilizers created by $Z$-type movers, while $F_Z$
describes excitations of $Z$ stabilizers created by $X$-type movers.

\begin{theorem}[CSS decomposition and sector duality]
\label{thm:pcf-css-decomposition}
The $X$- and $Z$-sector fusion complexes are fusion complexes, independent up to
quasi-isomorphism of the injective model, and satisfy
\begin{equation}
 F(C)\cong F_X(C)\oplus F_Z(C),\qquad
 F_Z(C)\simeq\mathbb D(F_X(C)).
 \label{eq:pcf-css-decomposition}
\end{equation}
Both sector fusion theories are proper. Either sector is complete
if and only if $C$ is Lagrangian.
\end{theorem}

The proof is given in Appendix~\ref{app:css-sector-duality}.

For a Lagrangian CSS code, the same truncation argument as in
Remark~\ref{rmk:pcf-lagrangian-truncation} gives
\begin{equation}
 F_X(C)\simeq\tau_{\leq-1}\mathbb D(P_X/L_X),\qquad
 F_Z(C)\simeq\tau_{\leq-1}\mathbb D(P_Z/L_Z).
\end{equation}

\begin{remark}
\label{rmk:pcf-song}
For a Lagrangian CSS code on $\Z_n$ qudits, the sector fusion
complexes recover Song's excitation superselection profiles
\cite[Definition~8]{Song_2026_Rigidity}. Writing $\mathcal E_\nu$
for his profile associated to the $\nu$-type stabilizers, we have
\begin{equation}
 F_X(C)\simeq(\mathcal E_X)_{\mathrm{hom}},\qquad
 F_Z(C)\simeq(\mathcal E_Z)_{\mathrm{hom}}.
\end{equation}
	Here $(E_{\mathrm{hom}})_k=E^{-k}$ converts cohomological
to homological grading, with no additional shift. These identifications follow from the preceding
truncation formulas and the comparison of derived dualities $\RHom_R(-,R_{\Q/\Z})$
and $\RHom_{R_n}(-,R_n)$  in Ref.~\cite[Appendix~F]{Shirley_2026_BFC}.
\end{remark}

\begin{corollary}
\label{cor:pcf-css-assignment}
There is a well-defined assignment
\begin{equation}
 C\longmapsto[F_X(C)]
 \label{eq:pcf-css-assignment}
\end{equation}
from projective CSS codes to proper fusion theories, restricting
to complete fusion theories for Lagrangian codes. The $X$-sector fusion theory determines the $Z$-sector fusion theory via the derived duality in Theorem~\ref{thm:pcf-css-decomposition}.
\end{corollary}

Using the correspondence between operator and projective CSS codes allows us to use the previous corollary to give a well-defined assignment of $X$-sector fusion theories to operator CSS codes. In the following sections we will show that such a fusion theory is in fact a complete invariant for CSS codes under an appropriate notion of equivalence of CSS codes.

\begin{remark}
\label{rmk:pcf-ruba-yang}
For a projective Pauli code and a positive integer $n$ annihilating
$P$, the charge modules of Ref.~\cite[Definition~22]{Ruba_2024} satisfy
\begin{equation}
 Q_{\mathrm{RY}}^r(C)
 =\Ext_{R_n}^{r+1}(\overline{P/L},R_n)
 \cong H_{-(r+1)}(F(C)),\qquad r\geq0.
 \label{eq:pcf-ruba-yang}
\end{equation}
This follows by combining the homology calculation in
Proposition~\ref{prop:pcf-homology} with the finite-coefficient
comparison in Eq.~\eqref{eq:pcf-coefficient-comparison}.

Ruba and Yang write $R$ for the finite-coefficient ring denoted
here by $R_n$; Eq.~\eqref{eq:pcf-coefficient-comparison} translates
their definition into ours. Thus $F(C)$ gives a natural 
refinement of their charge modules and identifies them with the homology of the fusion theory of the code. The fusion theory retains the possible extension data connecting its homologies which need not be determined by the charge modules alone.

The relationship between these charge modules and the Pauli
fusion complex is also described in Ref.~\cite[Sec.~III~B]{Shirley_2026_BFC}. Translating between these two descriptions is made precise in Appendix~\ref{appendix:css-fusion-complexes}.
\end{remark}

\subsection{Uniformly quasi-free representatives of code fusion theories}
\label{subsec:quasi-free}

We now construct \emph{UQF code fusion complexes}, representatives of code fusion theories with the same microscopic physical interpretation as the Pauli fusion complexes of Ref.~\cite[Sec.~III~B]{Shirley_2026_BFC}. Their degree-zero term is the original Pauli module $P$, so movers are Pauli operators. Positive degree terms describe stabilizer labels and their relations, while negative degrees describe the dual configurations and violations. The differential out of $P$ records commutation between movers and stabilizers arising from the standard Pauli commutator on movers. The same commutator form also determines the degree-zero braiding when the complex is equipped with the BFC structure discussed in Section~\ref{sec:fh-hyperbolic} and Appendix~\ref{appendix:css-fusion-complexes}.

The UQF representatives are also mathematically convenient. For general finite abelian $G$, the Pauli module $P$ need only be quasi-free; the resulting complexes are tame under our expanded convention in Definition~\ref{def:fh-tame}, even when they are not $\Z_n$-tame. Their naive duals model derived duality by Lemma~\ref{lem:tame-naive-derived}. The constructions of this section use free resolution tails away from degree zero; Definitions~\ref{def:pcf-onsite-complex} and \ref{def:pcf-onsite-sector-complexes} generalize further to allow quasi-free tails.

\begin{defn}
\label{def:free-resolution-fusion-complexes}
Let $C=(P,\Omega,L)$ be a projective Pauli code, let $n\geq2$ annihilate $P$, and choose a
degreewise finitely generated free resolution $A\to L[0]$ over $R_n$, concentrated in nonnegative
degrees. The \textbf{UQF code fusion complex} of $C$ of coefficient order $n$ is the
complex
\[
 F^{(n)}(C)=
 \cdots\to A_1\xrightarrow{d_1^A}A_0\xrightarrow{a}P
 \xrightarrow{-a^*\Omega}A_0^*\xrightarrow{(d_1^A)^*}A_1^*\to\cdots,
\]
with $P$ in degree zero. Here $a:A_0\to P$ is the augmentation followed by the inclusion $L\hookrightarrow P$,
and $d_{-i}=(-1)^{i+1}(d_i^A)^*$ for $i\geq1$.

If $C$ is a CSS code, choose such free resolutions $A_X\to L_X[0]$ and $A_Z\to L_Z[0]$.
For $\nu=X,Z$, let $a_\nu:A_{\nu,0}\to P_\nu$ be the augmentation followed by the inclusion $L_\nu\hookrightarrow P_\nu$.
The \textbf{UQF $X$-sector fusion complex} of $C$ of coefficient order $n$ is
\begin{equation}
 F_X^{(n)}(C)=
 \cdots\to A_{Z,1}\xrightarrow{d_1^{A_Z}}A_{Z,0}\xrightarrow{a_Z}P_Z
 \xrightarrow{-a_X^*s_Z}A_{X,0}^*\xrightarrow{(d_1^{A_X})^*}A_{X,1}^*\to\cdots,
\end{equation}
with $P_Z$ in degree zero and the same signs on the dual tail as above.
Here $s_Z:P_Z\to P_X^*$ is the restriction of $\Omega$ to $P_Z$.
The $Z$-sector complex $F_Z^{(n)}(C)$ is obtained by exchanging $X$ and $Z$.
\end{defn}

For $G=(\Z_n)^k$, Remark~\ref{rmk:pcf-resolution-comparison} identifies $F^{(n)}(C)$ with the Pauli fusion complex of Ref.~\cite[Sec.~III~B]{Shirley_2026_BFC} by a chain isomorphism that fixes $P$. This map also fixes stabilizer labels and their relations, and multiplies all negative-degree labels by $-1$. Thus the microscopic interpretation above agrees with that reference after reversing the sign convention for configurations and higher violations; the Pauli movers themselves are unchanged.

\begin{proposition}
\label{prop:pcf-onsite-cones}
The UQF code fusion complexes defined above are independent of the chosen free resolutions up to chain homotopy equivalence. The complex $F^{(n)}(C)$ is quasi-isomorphic to $F(C)$ over $R$. If $C$ is a CSS code, each sector complex $F_\nu^{(n)}(C)$ is quasi-isomorphic to $F_\nu(C)$ over $R$.
\end{proposition}

\begin{proof}
The homotopy equivalences and quasi-isomorphisms are proved in Propositions~\ref{prop:full-resolution-independence} and~\ref{prop:sector-resolution-independence}.
\end{proof}

\section[Circuit and CSS equivalence]{Circuit and CSS equivalence}
\label{sec:physical-css-equivalences}

In this section, we introduce our notion of equivalence for CSS Pauli codes, and show that the $X$-sector fusion theory is an invariant under this equivalence relation.  In Section~\ref{subsec:circuits}, we define finite-depth quantum circuits, and their translation-invariant and Clifford specializations.  Section~\ref{subsec:CSS-equivalence} presents an example of an acyclic code that is nontrivial under appropriate Clifford circuits and stacking with CSS product-state ancillas, and uses this to motivate the definition of CSS equivalence, which also includes a padding operation that is generally non-Clifford.  Finally, Proposition~\ref{prop:css-fusion-invariance} shows invariance of the $X$-sector fusion theory.

\subsection{Finite-depth quantum circuits}
\label{subsec:circuits}

\begin{defn}
A \textbf{finite-depth local unitary quantum circuit} (often referred to simply as a \textbf{circuit}) consists of finitely many layers of unitary gates, each supported on a finite set of lattice sites, with disjoint supports within each layer and a uniform bound on gate diameters. To map between two spin-lattices with single-site Hilbert spaces ${\cal H}_0$ and ${\cal H}'_0$ of equal dimension, we also choose an on-site unitary identification ${\cal H}_0\to{\cal H}'_0$. Gate conjugations, followed by this identification at every site, define a $*$-algebra isomorphism between their local operator algebras.
\end{defn}

We consider circuits with two different translation-invariance properties. The first is a condition only on the overall action of the circuit, and does not impose translation-invariance on the individual layers:

\begin{defn}
\label{def:weakly-translation-invariant-circuit}
A circuit is \textbf{weakly translation-invariant} if its induced
isomorphism $\alpha$ of local operator algebras satisfies
$\alpha\tau_t=\tau'_t\alpha$ for every $t\in\T$, where $\tau_t$ and
$\tau'_t$ are the translation actions on the source and target spin-lattices,
respectively.
\end{defn}

\begin{defn}
\label{def:translation-invariant-circuit}
A \textbf{translation-invariant layer} is constructed by choosing an
on-site unitary identification
$w:{\cal H}_0\to\bigotimes_{a=1}^r{\cal K}_a$ into finitely many tensor
factors, called \textbf{sub-sites}, and applying the same $w$ at every site.
In these coordinates, apply unitary gates $V_\gamma$ with finite, pairwise
disjoint sub-site supports and a uniform bound on their spatial diameters.
The family of sub-site supports is closed under translations, and the gates
satisfy $\tau_t(V_\gamma)=V_{t\gamma}$ for every $t\in\T$, where $t\gamma$
denotes the translated support.
Finally apply $w^{-1}$ at every site.
Thus, writing infinite products only to indicate the well-defined conjugation action on local operators, the layer has the form
\begin{equation}
 U_\ell =W^{-1}\Bigl(\prod_\gamma V_\gamma\Bigr)W,
 \qquad W=\bigotimes_{v\in\Lambda}w.
\end{equation}
A \textbf{translation-invariant circuit} is a finite composition
of such layers, followed, when comparing different spin-lattices, by the
same on-site unitary identification ${\cal H}_0\to{\cal H}'_0$ at every site.
The splitting into sub-sites may vary between layers.
\end{defn}

A stricter definition of translation-invariant circuit would require every layer to consist of gates having disjoint support on lattice sites. However, this is an unnatural restriction, because the grouping of local degrees of freedom into sites is to some extent conventional. Our definition accounts for this by requiring only that the gates of each layer have disjoint support on sub-sites, and allowing the choice of sub-sites to differ from layer to layer.

For example, consider a one-dimensional lattice with two tensor factors $A_x\otimes B_x$ at each site $x\in\mathbb Z$. Applying the same two-factor unitary gate to every pair $(B_x,A_{x+1})$ defines a translation-invariant layer: the gates have disjoint sub-site supports, although neighboring gates overlap on lattice sites. Allowing the sub-site decomposition to vary between layers also avoids privileging a single tensor-factor decomposition throughout the circuit.

Every translation-invariant circuit is weakly translation-invariant.
It is also a finite-depth local unitary circuit in the preceding sense:
gates disjoint on sub-sites may overlap on sites, but their site supports
have uniformly bounded size and overlap, so they can be scheduled into
finitely many site-disjoint layers. This scheduling need not preserve
translations and leaves the complete action unchanged.

\begin{defn}
\label{def:css-type-preserving}
Given two Pauli-lattices with local operator algebras $\Aloc,\Aloc'$
and Pauli groups $\sP,\sP'$, a complex-linear $*$-algebra isomorphism
$\alpha:\Aloc\to\Aloc'$ is \textbf{Clifford} if
$\alpha(\sP)=\sP'$. A \textbf{Clifford circuit}
is a finite-depth local circuit of Clifford gates, with a Clifford on-site
identification when comparing different Pauli-lattices
(whose on-site groups $G$ and $G'$ must be isomorphic). A Clifford
isomorphism $\alpha$, or a Clifford circuit inducing $\alpha$, is
\textbf{type-preserving} if
\begin{equation}
 \alpha(\sPX)=\sPX',\qquad \alpha(\sPZ)=\sPZ'.
\end{equation}
A \textbf{layerwise type-preserving Clifford circuit} admits a
decomposition into layers of type-preserving Clifford gates, with a
type-preserving final on-site identification.
If $C$ and $C'$ are Pauli codes on the two Pauli-lattices, a Clifford isomorphism $\alpha$ \textbf{relates} $C$ to $C'$ if it satisfies ${\mathsf S}(C') = \alpha( \mathsf{S}(C))$.

A \textbf{translation-invariant Clifford circuit} admits a decomposition
as in Definition~\ref{def:translation-invariant-circuit} in which each
sub-site carries a Pauli structure, each splitting $w$ identifies the original
on-site Pauli group with the group generated by the sub-site Pauli groups, and every gate $V_\gamma$ is Clifford for these
structures. The final on-site identification must also be Clifford.
A \textbf{layerwise type-preserving translation-invariant Clifford
circuit} admits a translation-invariant Clifford decomposition as above
in which each splitting $w$ identifies the original on-site X and Z Pauli
groups separately with the groups generated by the corresponding sub-site
Pauli groups, every gate $V_\gamma$ preserves both types, and the final
on-site identification is type-preserving.
\end{defn}

A weakly translation-invariant type-preserving Clifford isomorphism
relating CSS codes $C$ and $C'$ induces a type-preserving symplectic
isomorphism $u:P\to P'$ relating their projectivizations. Thus
$u(P_\nu)=P'_\nu$ and $u(L_\nu)=L'_\nu$ for $\nu=X,Z$.
In particular, it respects the maps defining the sector fusion complexes in
Section~\ref{subsec:pcf-direct}.

\begin{proposition}
\label{prop:css-clifford-invariance}
A weakly translation-invariant type-preserving Clifford isomorphism relating $C$ to $C'$
induces chain isomorphisms $F_X(C)\cong F_X(C')$ and
$F_Z(C)\cong F_Z(C')$, using the fixed injective model of Eq.~\eqref{eq:fh-injective-model}.
\end{proposition}
\begin{proof}
Write $\bar u_\nu:P_\nu/L_\nu\to P'_\nu/L'_\nu$ for the induced quotient
isomorphisms. Since $u$ is symplectic, $\Omega'(uz,ux)=\Omega(z,x)$ for
$z\in P_Z$ and $x\in L_X$, so the square
\begin{equation}
\begin{tikzcd}[ampersand replacement=\&, column sep=4em]
 L_X \arrow[r,"\chi_*j_X"] \arrow[d,"u_X|_{L_X}"'] \&
 D_I(P_Z/L_Z) \arrow[d,"D_I(\bar u_Z^{-1})"] \\
 L'_X \arrow[r,"\chi_*j'_X"'] \&
 D_I(P'_Z/L'_Z)
\end{tikzcd}
 \label{eq:css-clifford-square}
\end{equation}
commutes, and its vertical maps are isomorphisms. Thus we get an isomorphism of cones $F_Z(C)\cong F_Z(C')$.
Interchanging X and Z gives the analogous result for the $X$-sector.
\end{proof}

We will use controlled addition, or \textbf{SUM}, gates. For a finite abelian group $G$
and a homomorphism $h:G\to G$, define
\begin{equation}\label{eq:sum-gate}
 U_h\ket{a,b}=\ket{a,b+h(a)},\qquad a,b\in G.
\end{equation}
For $G=\Z_n$ and $h(a)=ca$ for an integer $c$, the conjugation action is
\begin{equation}
 X_1\mapsto X_1X_2^c,\quad X_2\mapsto X_2,\qquad
 Z_1\mapsto Z_1,\quad Z_2\mapsto Z_1^{-c}Z_2.
\end{equation}
Thus SUM gates preserve types. Swaps
of equal-dimensional qudits and the on-site rescalings
$|a\rangle\mapsto|ua\rangle$, $u\in\Z_n^\times$, also preserve types.
The Fourier gate instead exchanges the types. These are standard qudit
Clifford operations~\cite{Hostens_2005}; only the type-preserving ones enter
our Clifford moves.

The usual stacking operation of quantum lattice models gives a stacking operation on Pauli codes:
\begin{defn}
Let $C$ and $C'$ be Pauli codes with finite abelian groups $G$ and $G'$, respectively.  The \textbf{stack} of the two codes, denoted $C \otimes C'$, is defined on the $G \times G'$-Pauli lattice obtained by taking a tensor product of single-site Hilbert spaces and choosing the product Pauli basis $|g,g'\rangle = |g\rangle \otimes |g'\rangle$.  The stabilizer group of $C \otimes C'$ is generated by the stabilizers of $C$ tensored with the identity acting on $C'$, and vice versa.
\end{defn}

\begin{defn}
\label{def:product-ancilla}
\label{def:css-product-ancilla}
A \textbf{product-state ancilla} is a translation-invariant Lagrangian Pauli code whose stabilizer group admits a generating set consisting of operators supported on individual lattice sites. It is a \textbf{CSS product-state ancilla} if the code is CSS.
\end{defn}
An elementary argument shows that the stabilizer group of a CSS product-state ancilla admits generators each supported on a single lattice site and consisting entirely of $X$ operators or entirely of $Z$ operators, with no additional phase factors. The single-site stabilizers select a unique pure state at each site: otherwise a single-site Pauli commuting with them would violate the Lagrangian condition. Thus the unique code state is a product over lattice sites.
CSS product-state ancillas include, for example, the four-level state
$(|0\rangle+|2\rangle)/\sqrt2$, stabilized by $X^2$ and $Z^2$, as well as
$|0\rangle$ and $|+\rangle$ on arbitrary cyclic qudits.

The following definition, which does not play a role in the development of our main theorem, but which we employ in the applications of Section~\ref{sec:foliated-css}, is a reasonable description of phase equivalence within the setting of Pauli codes. It is motivated by the local-unitary perspective on gapped phases~\cite{Chen_Gu_Wen_2010}.

\begin{defn}
\label{def:stable-circuit-equivalence}
Two Pauli codes $C$ and $C'$ are \textbf{stably circuit-equivalent} if there are
product-state ancillas $A$ and $A'$ and a translation-invariant
finite-depth local unitary circuit that maps the code states of $C\otimes A$ bijectively onto those of $C'\otimes A'$.
\end{defn}
The specified translation action is held fixed in this comparison; neither coarse-graining nor lattice restructuring is an equivalence move.

\subsection[Padding and CSS equivalence]{Padding and CSS equivalence}
\label{subsec:CSS-equivalence}

Acting with type-preserving Clifford circuits and stacking CSS product-state ancillas are
natural equivalence moves on CSS codes. They are nevertheless too restrictive
for the classification by fusion theories. There are acyclic CSS codes
which are nontrivial under these moves but lie in the trivial phase, even
under circuits separately preserving the algebras of $X$-type and $Z$-type stabilizers. Such a
code has no nontrivial universal fusion or mobility data, or associated
excitation statistics.

\begin{example}
\label{ex:css-cluster-motivation}
Consider the $p=2$ case of Hao Song's prime-square CSS chain
\cite[Appendix F, Example 3]{Song_2026_Rigidity}. In our conventions, this is
the two-qudit-per-cell CSS code over $R_4=\Z_4[t^{\pm1}]$ given by
\begin{equation}
 \sigma_X=\begin{pmatrix}2&1+t\\0&2\end{pmatrix},\qquad
 \sigma_Z=\begin{pmatrix}2&0\\1+t^{-1}&2\end{pmatrix}.
\end{equation}
Its sector fusion complexes are acyclic. Song established that it admits a
translation-invariant non-Clifford disentangler but no finite-depth,
finite-range Clifford disentangler, even without translation symmetry.
In particular, there is no weakly translation-invariant Clifford
disentangler, even after adding CSS product-state ancillas. In our conventions,
Song's mod-$p$ quotient-torsion obstruction takes the following form: with
$R_2=\F_2[t^{\pm1}]$,
\begin{equation}
 \frac{P/L}{2(P/L)}\cong R_2^2\oplus\bigl(R_2/(1+t)\bigr)^2.
\end{equation}
Weakly translation-invariant Clifford isomorphisms relating the codes preserve this module, whereas on-site product systems
contribute only free $R_2$-summands. The second summand is $R_2$-torsion and is thus an obstruction
to a Clifford disentangler. 
\end{example}

This example motivates allowing some non-Clifford operations; in particular, we should allow an operation we call \textbf{qudit-dimension padding}~\cite[Sec.~II]{Gottesman_2001_Encoding}. 
In fact, Song disentangles this code
by an inverse padding step followed by two layers of SUM gates~\cite[Appendix~F,
Example~3]{Song_2026_Rigidity}. Our Lemma~\ref{lem:acyclic-extension} provides an alternative
disentangler using forward padding and layers of SUM gates.
Section~\ref{sec:criterion}
shows that these additional padding moves are enough to relate codes that are acyclic extensions of
one another, using which we obtain the main classification result.

Before giving the formal definition, we develop some intuition for the padding operation.  We begin with a $\Z_m$ Pauli code $C$ and let $n = k m$.  The Z-padding of $C$ is a $\Z_n$ Pauli code that should be thought of as ``$C$ realized on $\Z_n$ qudits.''  Denoting the Pauli operators for the padded code by $\widetilde{X}_v$ and $\widetilde{Z}_v$, the Z-padding is constructed by first choosing stabilizers $\widetilde{Z}^m_v$ for all $v \in \Lambda$.  Imposing the on-site constraint $\widetilde{Z}^m_v = 1$ produces an effective system of $\Z_m$ qudits, with $\Z_m$ Pauli operators given in the constrained subspace by $X_v = \widetilde{X}^k_v$ and $Z_v = \widetilde{Z}_v$. The additional stabilizers of the Z-padding are obtained by  simply making these replacements in the expressions for the stabilizers of the original $\Z_m$ code.

\begin{defn}
\label{def:padding}
Let $C$ be a $\Z_m$-Pauli code, and let $n = k m$ with $k > 0$.  Write each stabilizer $s \in \sS$ as
\[
s = u \Big[ \prod_{v \in \Lambda} X^{x_v}_v \Big] \Big[ \prod_{v \in \Lambda} Z^{z_v}_v \Big] ,
\]
where $u \in \mathrm U (1)$, $x_v, z_v \in \{0,\dots,m-1\}$ and only finitely many $x_v$ and $z_v$ are nonzero.  The \textbf{Z-padding} of $C$ is the $\Z_n$ Pauli code with stabilizer group 
generated by stabilizers of the form
\[
\tilde{s} = u \Big[ \prod_{v \in \Lambda} \widetilde{X}^{k x_v}_v \Big] \Big[ \prod_{v \in \Lambda} \widetilde{Z}^{z_v}_v \Big] ,
\]
each obtained from a stabilizer $s$ as written above, and where $\widetilde{X}_v$ and $\widetilde{Z}_v$ are the $\Z_n$ Pauli operators, and also generated by the stabilizers $\widetilde{Z}^m_v$ for all $v \in \Lambda$.  Similarly, the \textbf{X-padding} of $C$ is the $\Z_n$ Pauli code with stabilizer group generated by
\[
\tilde{s} = u \Big[ \prod_{v \in \Lambda} \widetilde{X}^{x_v}_v \Big] \Big[ \prod_{v \in \Lambda} \widetilde{Z}^{k z_v}_v \Big] ,
\]
and also the stabilizers $\widetilde{X}^m_v$.

For a general finite abelian group $G$, choose a decomposition into cyclic factors.  Padding replaces any chosen $\Z_m$ factor by $\Z_{km}$ in a translation-invariant fashion at every lattice site. One applies the corresponding substitutions above to this factor in every stabilizer, retaining its overall phase, and adjoining the corresponding on-site stabilizers.
\end{defn}

We show below that padding can be realized by stacking with a $\Z_k$ CSS product-state ancilla and applying a quantum circuit.  In general, the finite abelian groups $G$ of the Pauli lattices for the stacked code and the padded code are not isomorphic, except when $k$ and $m$ are relatively prime.  So the quantum circuit cannot in general be Clifford.  However it will satisfy the following weaker property:
\begin{defn}
\label{def:sector-stabilizer-algebra-preserving}
For a CSS code $C$, write $\mathcal B_\nu(C)$ for the unital $*$-algebra generated by the stabilizers $\sS_\nu$ of type $\nu$, where $\nu=X,Z$. A unitary circuit $U$ between two CSS codes $C$ and $C'$ is \textbf{sector stabilizer-algebra-preserving}, or \textbf{sector-preserving} for short, if conjugation by $U$ restricts to unital $*$-algebra isomorphisms
\[
 U\mathcal B_\nu(C)U^\dagger=\mathcal B_\nu(C'),\qquad \nu=X,Z.
\]
\end{defn}
While a stabilizer-algebra-preserving automorphism may not send stabilizers to stabilizers, it does send stabilizers to linear combinations of stabilizers. This algebraic condition alone does not ensure preservation of the code states, since it need not preserve the requirement that every stabilizer have expectation value $+1$. For padding, we prove both properties below.

Generalizing the Hadamard gate for qubits,
on a $q$-level qudit, the \textbf{Fourier gate} $F_q$ acts on the computational basis by
$F_q\ket{a}=q^{-1/2}\sum_{b=0}^{q-1} e^{2\pi i ab/q}\ket{b}$ for $a=0,\ldots,q-1$.
This is a sector-exchanging gate in the natural sense. Sector-preserving gates are closed under conjugation by sector
exchanging gates.

\begin{lemma}
\label{lem:fourier-sector-algebras}
Let $C$ be a CSS code and let $\mathcal F$ apply the qudit Fourier gate to every cyclic factor at every site.
The code $C^{\mathcal F}$ with stabilizer group $\mathcal F\sS(C)\mathcal F^\dagger$ is CSS, and
\[
\mathcal F\mathcal B_X(C)\mathcal F^\dagger=\mathcal B_Z(C^{\mathcal F}),\qquad
\mathcal F\mathcal B_Z(C)\mathcal F^\dagger=\mathcal B_X(C^{\mathcal F}).
\]
\end{lemma}

\begin{proof}
On a $q$-level qudit the Fourier gate satisfies $F_qX_qF_q^\dagger=Z_q$ and
$F_qZ_qF_q^\dagger=X_q^{-1}$. Conjugation therefore takes the $X$- and $Z$-stabilizer groups of $C$
onto the $Z$- and $X$-stabilizer groups of $C^{\mathcal F}$, respectively. Taking the unital $*$-algebras they generate gives the result.
\end{proof}

\begin{proposition}
\label{prop:padding-circuit}
Both Z-padding and X-padding in Definition~\ref{def:padding} can be implemented by stacking a CSS product-state ancilla and applying a translation-invariant depth-one circuit of on-site unitaries. More precisely, the circuit maps the code states of the stacked code bijectively onto the code states of the padded code. If the original code is CSS, the circuit is sector stabilizer-algebra-preserving.
\end{proposition}
\begin{proof}
To Z-pad a cyclic factor from dimension $m$ to dimension $n=km$, adjoin a $k$-level ancilla in the
state $|0\rangle_k$ at each site. At site $v$, define the gate $U_v$ by
\begin{equation}\label{eq:physical-padding-unitary}
 U_v:\C^m\otimes\C^k\longrightarrow\C^n,
 \qquad
 U_v\bigl(|a\rangle_m\otimes|b\rangle_k\bigr)=|ka+b\rangle_n,
 \quad 0\leq a<m,\quad 0\leq b<k.
\end{equation}
This generalizes the qubit-fusion map of Moussa~\cite[Eq.~(1)]{Moussa_2016_Fusion}, which is the case $m=k=2$ with the input factors exchanged. The map is unitary because it sends one orthonormal basis bijectively onto the other. Taking the same $U_v$ at every lattice site gives the required depth-one circuit $U$.

Let $T_v=\widetilde Z_v^m$ be the added stabilizer at site $v$.
Equation~\eqref{eq:physical-padding-unitary} gives $U_v(\id\otimes Z_k)U_v^\dagger=T_v$ and
$U_v(X_v\otimes\id)U_v^\dagger=\widetilde X_v^k$.
On $|ka+b\rangle_n$, the conjugate of $Z_v\otimes\id$ differs from $\widetilde Z_v$ by the phase
$e^{-2\pi i b/n}$, which depends only on the eigenvalue $e^{2\pi i b/k}$ of $T_v$. Thus
$U_v(Z_v\otimes\id)U_v^\dagger=\widetilde Z_v f(T_v)$ for a phase-valued function $f$ on the spectrum of $T_v$ with $f(1)=1$. That is, $f(T_v)$ is diagonal in the eigenbasis of $T_v$ and acts as the identity on the $+1$ eigenspace of $T_v$. 

The circuit $U$ maps the subspace with all ancillas in $|0\rangle_k$ onto the common $+1$ eigenspace of the $T_v$.
Since $f(1)=1$, the conjugated Pauli generators act on this subspace as $\widetilde X_v^k$ and $\widetilde Z_v$.
Thus every stabilizer, including its scalar phase, acts as its padded representative. This gives the bijection of code states.

If $C$ is CSS, the $X$ stabilizers map exactly to their padded representatives.
The image of the $Z$-stabilizer algebra contains every $T_v$ and hence the unitaries $f(T_v)$ and
their adjoints, since $T_v$ has finite spectrum. Each conjugated $Z$ stabilizer thus differs from its
padded representative by a unitary in the algebra generated by the added constraints. Together with
those constraints, either set generates the same $Z$-stabilizer algebra.

For X-padding, apply Z-padding in the Fourier basis on every cyclic factor.
Changing basis at the input and back at the output replaces each $U_v$ by the single on-site gate
$F_n^\dagger U_v(F_m\otimes F_k)$ with ancilla
$(F_k^\dagger|0\rangle_k)^{\otimes\Lambda}$.
The transforms on the remaining factors cancel, so the circuit still has one translation-invariant layer.
The constraint becomes $\widetilde X_v^m=1$, and on that subspace the encoded $X_v,Z_v$ act as
$\widetilde X_v,\widetilde Z_v^k$, respectively, giving the code-state bijection for X-padding.
For CSS codes, Lemma~\ref{lem:fourier-sector-algebras} exchanges the sectors at both ends, giving the two algebra equalities for X-padding.
\end{proof}

\begin{defn}
\label{def:physical-css-equivalence}
Two CSS codes are \textbf{CSS-equivalent} if they are related by a finite
zigzag of the following moves:
\begin{enumerate}
 \item layerwise type-preserving translation-invariant Clifford circuits relating the codes;
 \item stacking with CSS product-state ancillas;
 \item Z-padding or X-padding.
\end{enumerate}
For projective CSS codes we apply this definition to their
canonical operator CSS lifts from Section~\ref{sec:physical-css-codes}.
\end{defn}
\noindent We emphasize that we do not consider coarse-graining or lattice restructuring to be a CSS equivalence move; that is, we do not enlarge the unit cell or change the specified translation action.

\begin{proposition}
\label{prop:css-physical-implementation}
CSS-equivalent codes are stably circuit-equivalent, with CSS product-state ancillas and a sector-preserving circuit.
\end{proposition}
\begin{proof}
This is immediate from Proposition~\ref{prop:padding-circuit}.
\end{proof}

\begin{proposition}
\label{prop:uniform-qudit-dimension}
Every CSS code is CSS-equivalent to a code with $G=\Z_n^m$ for some $n\geq2$ and $m\geq 1$. Its Pauli module is free over $R_n$.
\end{proposition}
\begin{proof}
If $G$ is trivial, first stack a product-state qubit. Decompose $G$ into cyclic factors and choose
$n$ divisible by their orders. Pad each factor to dimension $n$.
\end{proof}

\begin{proposition}[Invariance of the $X$-sector fusion theory]
\label{prop:css-fusion-invariance}
If two CSS codes $C$ and $C'$ are CSS-equivalent, then
\begin{equation}
 F_X(C)\simeq F_X(C') \qquad \text{  and  } \qquad F_Z(C)\simeq F_Z(C').
\end{equation}
Thus the assignment of Corollary~\ref{cor:pcf-css-assignment} descends to CSS-equivalence classes. In
particular it assigns a complete fusion theory to every equivalence class of Lagrangian codes.
\end{proposition}
\begin{proof}
Clifford invariance is Proposition~\ref{prop:css-clifford-invariance}.
For a CSS product-state ancilla $A=(P,\Omega,L)$, the Lagrangian condition gives
$L\cong D(P/L)$ via $j_A$. Since $P/L$ is quasi-free, Lemma~\ref{lem:tame-naive-derived}
implies that $j_A^I=\chi_*j_A$ is a quasi-isomorphism. Its cone $F(A)$ and both sector
summands are therefore acyclic, so the inclusion
$F_\nu(C)\hookrightarrow F_\nu(C)\oplus F_\nu(A)=F_\nu(C\otimes A)$ is a quasi-isomorphism.
Corollary~\ref{cor:padding-sector-cones} gives the comparison for padding.
\end{proof}

To prescribe the action of a CSS equivalence on the fusion theory, we must keep track of the chosen sequence of moves. The preceding proof assigns a specific comparison map to each move. Composing these comparisons in the derived category records the action of the sequence on the sector fusion complexes.

\begin{defn}
\label{def:sector-comparison-zigzag}
Let $\mathcal E$ be a sequence of CSS-equivalence moves from $C$ to $C'$.
For $\nu=X,Z$, its \textbf{$\nu$-sector comparison zigzag} is the zigzag of
quasi-isomorphisms obtained from the comparisons for its individual moves.
A Clifford circuit gives a chain isomorphism, and adding or removing a CSS product-state ancilla gives
inclusion to or projection from the stack, respectively. Padding $B$ to $\widehat B$ gives the backward arrow
$p:F_\nu(\widehat B)\to F_\nu(B)$, so this move contributes $[p]^{-1}$ in $\mathrm D(R)$.
We denote the isomorphism represented by the zigzag by
$F_\nu(\mathcal E):F_\nu(C)\xrightarrow{\sim}F_\nu(C')$ in $\mathrm D(R)$.
\end{defn}

Concatenating move sequences composes their derived maps, and reversing a sequence inverts its map.
Our notation $F_\nu(\mathcal E)$ anticipates a functorial interpretation of the map from CSS codes
to proper fusion complexes.

For example, let a layerwise type-preserving translation-invariant Clifford circuit $U$ relate $C\otimes A$ to $C'\otimes B$, where $A,B$ are CSS product-state ancillas. The sequence that adds $A$, applies $U$, and removes $B$ induces
\[
 F_\nu(\mathcal E)=[\pi_B]\,[U_\nu]\,[\iota_A].
\]
Here $\iota_A:F_\nu(C)\to F_\nu(C\otimes A)$ is the summand inclusion, $U_\nu$ is the induced chain isomorphism, and $\pi_B:F_\nu(C'\otimes B)\to F_\nu(C')$ is the summand projection. The ancilla summands are acyclic, so the inclusion and projection are quasi-isomorphisms.

Theorem~\ref{thm:prescribed-css-isomorphisms} shows that every derived isomorphism
$F_X(C)\xrightarrow{\sim}F_X(C')$ is induced by a sequence of CSS-equivalence moves.

\section[Complete characterization of CSS codes]{Complete characterization of CSS codes}
\label{sec:criterion}

In this section we prove the main result of the paper, namely:
\begin{theorem}[$X$-sector fusion theories completely characterize CSS codes]
\label{thm:css-classification}
The assignment $C\mapsto[F_X(C)]$ induces a bijection between
CSS-equivalence classes of translation-invariant CSS codes and proper fusion theories.
This bijection restricts to one between CSS-equivalence classes of
Lagrangian CSS codes and complete fusion theories.
\end{theorem}

The proof of this theorem establishes a stronger statement: every prescribed derived isomorphism of the $X$-sector fusion complexes is induced by a sequence of CSS-equivalence moves.

\begin{theorem}[Realization of prescribed $X$-sector isomorphisms]
\label{thm:prescribed-css-isomorphisms}
Let $C,C'$ be translation-invariant CSS codes. For every isomorphism $\varphi:F_X(C)\xrightarrow{\sim}F_X(C')$ in $\mathrm D(R)$, there is a finite sequence of CSS-equivalence moves $\mathcal E:C\rightsquigarrow C'$ such that
\[
	F_X(\mathcal E)=\varphi.
\]
In particular, every derived automorphism of $F_X(C)$ is realized by a CSS self-equivalence of $C$.
\end{theorem}

\begin{remark}[Categorical formulation]
\label{rmk:css-fusion-functor}
Let $\mathcal G_{\mathrm{CSS}}$ be the groupoid whose objects are CSS codes and whose morphisms are freely generated
by the specified CSS-equivalence moves
under composition and inversion.
Let $\mathcal G_{\mathrm{fus}}$ be the groupoid of proper fusion complexes and their isomorphisms in $\mathrm D(R)$. The functor $F_X:\mathcal G_{\mathrm{CSS}}\to\mathcal G_{\mathrm{fus}}$ is essentially surjective by Theorem~\ref{thm:css-classification} and full by Theorem~\ref{thm:prescribed-css-isomorphisms}.
\end{remark}

We first show in Section~\ref{subsec:realization} that every proper fusion theory can be realized as
the $X$-sector fusion theory of some CSS code.  This establishes surjectivity of the assignment in
Theorem~\ref{thm:css-classification}, and the remaining work is to show injectivity {and that a
prescribed isomorphism can be realized}.  Section~\ref{sec:homotopy-criterion} shows that homotopy
equivalences between proper $\Z_n$-tame fusion complexes yield ancilla-stabilized Clifford circuits.  Then in
Section~\ref{subsec:acyclic-extensions}, we prove a generalization of the claim that any acyclic CSS
code is CSS-equivalent to a CSS product-state ancilla.  Namely, we show that if the fusion complex of one CSS code is a degreewise-split acyclic extension of another, then the two codes are CSS equivalent.
In both arguments we track the induced sector map, showing that it represents the given homotopy
equivalence or extension inclusion, respectively. Finally in
Section~\ref{subsec:derived-classification} we combine these ingredients to establish
Theorems~\ref{thm:css-classification} and~\ref{thm:prescribed-css-isomorphisms}. The key idea is to
use padding and a common coefficient ring to reduce a derived isomorphism to a roof of
quasi-isomorphisms between proper $\Z_N$-tame fusion complexes over a common coefficient ring $R_N$.
Each quasi-isomorphism in the roof factors through its mapping cylinder as an acyclic extension
followed by a homotopy equivalence, so each step preserves CSS equivalence and their induced maps compose to the prescribed derived isomorphism.

\subsection[Realization and reconstruction]{Realization and reconstruction}
\label{subsec:realization}

Every proper fusion theory can be realized as the $X$-sector fusion theory of a CSS code. We recall that every fusion theory has a uniformly quasi-free representative, so it is enough to construct a realization for such complexes.

\begin{defn}
\label{def:css-realization}
Let $F$ be a proper uniformly quasi-free fusion complex, with a chosen $R$-module isomorphism $\alpha:F_0\xrightarrow{\sim}\widehat G\otimes_{\Z}R$
for a finite abelian group $G$, referred to as an 
\textbf{on-site identification}. Such a choice exists by uniform quasi-freeness.
The \textbf{CSS realization} $C(F,\alpha)$ is the projective CSS code with $P = (G \oplus \widehat{G}) \otimes_{\Z} R$, with the standard symplectic form $\Omega$ on $P$, and with $L = L_X \oplus L_Z \subset P$ given by
\begin{equation}
L_X = (\alpha^*)^{-1}(\im (d_0^F)^*) , \qquad L_Z = \alpha(\im d_1^F) .
\end{equation}
Here we use the canonical identification $(\widehat G\otimes_{\Z}R)^*\cong G\otimes_{\Z}R$, so that $\alpha^*:G\otimes_{\Z}R\xrightarrow{\sim}F_0^*$.

We write $C(F)$ when the choice of $\alpha$ is understood. Using $\alpha$ and $(\alpha^*)^{-1}$, we henceforth identify $P_Z$ with $F_0$ and $P_X$ with $F_0^*$. Under these identifications, we write
\begin{equation}
L_X = \im (d^F_0)^* , \qquad L_Z = \im d^F_1 .
\end{equation}
\end{defn}

\begin{proposition}
\label{prop:css-realization} 
\begin{enumerate}
	\item[(i)] For every proper uniformly quasi-free fusion complex $F$, there is an isomorphism
	\[ \eta_F:F\xrightarrow{\sim}F_X(C(F)) \]
	in $\mathrm D(R)$, natural with respect to chain maps between such complexes.
	In particular, every proper fusion theory is the $X$-sector fusion theory of a projective CSS code.
 \item[(ii)] Conversely, let $C$ be a projective CSS code and let $n\geq2$ annihilate its Pauli module. Using the identity on-site identification
$(F_X^{(n)}(C))_0=P_Z=\widehat G\otimes_{\Z}R$, we have
\begin{equation}
C(F_X^{(n)}(C)) = C.
\end{equation}
\end{enumerate}
\end{proposition}

The proof is given after Lemma~\ref{lem:realization-tail-splice}.
Using the natural isomorphisms of~(i), we identify a morphism $\varphi:F\to G$ in $\mathrm D(R)$ between proper uniformly quasi-free fusion complexes
with the induced $X$-sector map $\eta_G\varphi\eta_F^{-1}:F_X(C(F))\to F_X(C(G))$.

CSS realizations differing only in the choice of on-site identification are related by layerwise type-preserving translation-invariant Clifford circuits, after stabilization with CSS product-state ancillas, as shown below.

\begin{lemma}
\label{lem:elementary-symplectic}
Let $G$ be a finite abelian group and let $u$ be an $R$-module automorphism of $M=G\otimes_{\Z}R$.
On two copies of the $G$-Pauli lattice, there is a layerwise type-preserving translation-invariant Clifford circuit
of SUM gates which acts by $v=\diag(u,u^{-1})$ on $P_X\oplus P_X$ and by $(v^{-1})^*$ on $P_Z\oplus P_Z$.
Each layer preserves phase-free $X$- and $Z$-operators.
\end{lemma}

\begin{proof}
For $a\in\operatorname{End}_R(M)$, consider the automorphisms of $P_X \oplus P_X$,
\begin{equation}
 U(a)=\begin{pmatrix}I&a\\0&I\end{pmatrix},\qquad
 L(a)=\begin{pmatrix}I&0\\a&I\end{pmatrix}.
\end{equation}
Since $G$ is finite, each $a$ has a finite Laurent expansion $a=\sum_{t\in\T}t a_t$ with $a_t:G\to G$ a group homomorphism.
To implement $L(t a_t)$, apply the SUM gate $U_{a_t}$
from the first copy at each site $x$ to the second copy at $t x$. For fixed $t$ these pairs are disjoint,
so the gates form a translation-invariant layer.
Composing layers implements the product
\[
	L(a) = \prod_{t \in \operatorname{supp}(a)} L(t a_t).
\]
By swapping the roles of the copies, we similarly implement $U(a)$ on $P_X \oplus P_X$ by layers of SUM-gates.
Now, direct multiplication gives
\begin{equation}
 v=U(u)L(-u^{-1})U(u)U(-I)L(I)U(-I).
\end{equation}
Composing these circuits implements $v$ on $P_X \oplus P_X$.
Since these gates preserve the Pauli commutation relations, the action on the $Z$-sector is $(v^{-1})^*$.

Each SUM gate preserves phase-free $X$- and $Z$-operators by Eq.~\eqref{eq:sum-gate}, so each layer does as well.
\end{proof}

Haah~\cite{Haah_2013}
describes how translation-invariant SUM-gate layers
implement certain elementary symplectic transformations.
He et al.~\cite[Lemma~12]{He_2026_Decoupling} use the same SUM-gate construction to implement a different stabilized map.

\begin{proposition}
\label{prop:css-realization-identifications}
		Let $F$ be a proper uniformly quasi-free fusion complex
	and let $\alpha,\beta\colon F_0\xrightarrow{\sim}\widehat G\otimes_{\Z}R$ be on-site
identifications for a finite abelian group $G$.
Let $A$ be the CSS product-state ancilla on the $G$-Pauli lattice with code state $\ket{0}^{\otimes\Lambda}$.
Then a layerwise type-preserving translation-invariant Clifford circuit carries
$C(F,\alpha)\otimes A$ to $C(F,\beta)\otimes A$.
\end{proposition}

\begin{proof}
Put $u=\beta\alpha^{-1}$ and $w=(u^{-1})^*$.
Applying Lemma~\ref{lem:elementary-symplectic} gives a circuit acting by $w\oplus w^{-1}$ on the
$X$-sector of the stacked Pauli lattices and by $u\oplus u^{-1}$ on the $Z$-sector.
On the first copy this is precisely the change of identification from $\alpha$ to $\beta$.
On the second copy the circuit permutes the phase-free $Z$-operators, which form the stabilizer group of $A$.
\end{proof}

\begin{remark}
\label{rmk:degree-zero-identifications}
When comparing CSS-equivalence classes, we write $C(F)$ for the realization with any degree-zero on-site identification.
\end{remark}

\subsection[Homotopy equivalences yield Clifford circuits]{Homotopy equivalences yield Clifford circuits}
\label{sec:homotopy-criterion}

\begin{theorem}
\label{thm:circuit-equiv}
Let $F,G$ be proper $\Z_n$-tame fusion complexes, $n\geq2$. For any choices of degree-zero bases,
$F$ and $G$ are homotopy equivalent over $R_n$ if and only if $C(F)$ and $C(G)$ are related by a
layerwise type-preserving translation-invariant Clifford circuit after
stacking CSS product-state ancillas $C(A)$ and $C(B)$, where $A,B$ are
contractible $\Z_n$-tame fusion complexes.

Given a homotopy equivalence $f:F\to G$, one can construct the ancillas and circuit so that
the $X$-sector comparison zigzag represents the map induced by $f$ in $\mathrm D(R)$.
This construction uses only the homotopy equivalence data in degrees $[-1,1]$.
\end{theorem}

He et al.~\cite[Lemmas~10--12]{He_2026_Decoupling} use a similar argument to construct their toric-code decoupling
circuit on prime-dimensional qudits. From a homotopy equivalence they obtain a stable isomorphism of check cokernels,
which they lift to invertible maps in degrees zero and one. In our proof of the forward implication,
the mapping cylinder gives a stabilized chain isomorphism directly.

\begin{lemma}
\label{lem:prime-power-projectives}
	Every finitely generated projective module over $R_{p^k}$ is free.
\end{lemma}

\begin{proof}
	By the Quillen--Suslin--Swan theorem over $R_p$, the projective module $M/pM$ is free, and
	a lifted basis induces a map $i : N \to M$ from a free module $N$, such that $M = i(N) + p M$.
	Hence $Q = M / i(N)$ satisfies $Q = p Q = p^k Q = 0$, and $i$ is surjective. By projectivity, the
	surjection splits, and its kernel satisfies $K/pK = 0$ because the reduced map is an isomorphism.
	Hence $K = p^k K = 0$.
\end{proof}

Over $R_{p^k}$, an \textbf{elementary disk} is a complex $E_i = (R_{p^{k}} \xrightarrow {1}
R_{p^{k}})$ in degrees $i, i-1$. 
Their CSS realizations are CSS product-state ancillas:
$C(E_1)$ is the $Z$-polarized paramagnet,
while $C(E_0)$ is the $X$-polarized paramagnet. These have ground states $|0\rangle_{p^{k}}^{\otimes
\Lambda}$ and $|+\rangle_{p^{k}}^{\otimes \Lambda}$, respectively. 
The disks in other degrees have no physical qudits. 
An \textbf{elementary contractible complex} is a degreewise finite direct sum
of such elementary disks.

\begin{lemma}
\label{lem:disk-decomp}
	Over $R_{p^r}$, a contractible complex of finitely generated projective modules
	is isomorphic to an elementary contractible complex. 
\end{lemma}

\begin{proof}
A contractible complex is split exact and decomposes into disks on finitely generated
projective modules~\cite{Weibel_1994,Rotman_2009}. These modules are free by
Lemma~\ref{lem:prime-power-projectives}, so each disk is a direct sum of elementary disks.
\end{proof}

\begin{lemma}[Disk stabilization]
\label{lem:disk-stabilization}
Let $n=p^k$ be a prime power, and let $f:F\to G$ be a homotopy equivalence between complexes of finitely generated
projective $R_n$-modules. There exist elementary contractible complexes $A,B$ and a chain isomorphism
$v:F\oplus A\xrightarrow{\cong}G\oplus B$.
For the inclusion $\iota:F\to F\oplus A$ and the projection $\pi:G\oplus B\to G$,
we have $\pi v\iota=f$.

The components of $v$ in any finite range $[a,b]$ can be constructed from the
homotopy equivalence data in degrees $[a-1,b+1]$.
\end{lemma}

\begin{proof}
Set $K=\cone(f)$ and $K'=\cone(\id_F)$. The mapping cylinder
	construction~\cite[\S1.5]{Weibel_1994} yields two degreewise split short exact sequences
\begin{equation}
 0\to F\xrightarrow{i_F}\cyl(f)\xrightarrow{q}K\to0,\qquad
 0\to G\xrightarrow{i_G}\cyl(f)\xrightarrow{q'}K'\to0.
\end{equation}
Ranicki~\cite[Proposition~1.1]{Ranicki_1985} provides a formula for a contracting homotopy $h$
of $K$ from the supplied homotopy equivalence data. Let $t$ be the graded section of $q$
given by inclusion of the $K$-summand. With $\partial$ the Hom-complex differential,
$s=\partial(th)$ is a chain section of $q$, since $\partial s=0$ and
$qs=\partial(qth)=\partial h=\id_K$.
The standard cylinder retraction $r:\cyl(f)\to G$ satisfies $r i_G=\id_G$ and $r i_F=f$~\cite[Exercise~1.5.4]{Weibel_1994}.
Thus $(r,q'):\cyl(f)\to G\oplus K'$ splits the second sequence.
The two splittings give the chain isomorphism
\begin{equation}
 \label{eq:stabilized-cylinder-isomorphism}
 v=\binom{r}{q'}(i_F,s):F\oplus K\xrightarrow{\cong}G\oplus K'.
\end{equation}
In particular, $\pi v\iota=r i_F=f$ as chain maps.

Since $s=t+(\partial t)h$, computing $s_i$ requires only the component $h_i$ of the contraction.
Ranicki's formula gives $h_i$ from the homotopy equivalence data in degrees $[i-1,i+1]$, so these
data determine $v_i$. Lemma~\ref{lem:disk-decomp} identifies each cone with an elementary contractible complex.
In degree $i$ its disk decomposition uses only $d_i$ and $d_{i+1}$, so the same degree bound applies.
\end{proof}

\begin{proof}[Proof of Theorem~\ref{thm:circuit-equiv}]
For the forward implication, the Chinese remainder theorem allows us to assume without loss of generality
that $n=p^k$ is a prime power. Given a homotopy equivalence $f:F\to G$,
Lemma~\ref{lem:disk-stabilization} gives $v:F\oplus K\xrightarrow{\cong}G\oplus K'$, where $K$ and $K'$ are
isomorphic to $\cone(f)$ and $\cone(\id_F)$, respectively. In the degree-zero disk bases, $C(K)$ and $C(K')$
are CSS product-state ancillas, since only disks meeting degree zero contribute physical qudits.

Together with the given bases of $F_0,G_0$, the disk bases give on-site identifications
$\alpha,\beta$ for $F\oplus K,G\oplus K'$. Since $v$ is a chain isomorphism,
$C(F\oplus K,\beta v_0)=C(G\oplus K',\beta)$. Proposition~\ref{prop:css-realization-identifications}
constructs the circuit comparing $\alpha$ and $\beta v_0$ after adjoining a common
$\ket{0}^{\otimes\Lambda}$ ancilla,
which is realized by the identity disk $D$ on $(F\oplus K)_0$ in degrees $1,0$.
Thus we take $A=K\oplus D$ and $B=K'\oplus D$.
Let $\mathcal E$ be the resulting sequence of CSS moves.
Under the natural identification of Proposition~\ref{prop:css-realization}(i),
the identity $\pi v\iota=f$ of Lemma~\ref{lem:disk-stabilization} gives $F_X(\mathcal E)=\eta_G[f]\eta_F^{-1}$.
Since the construction uses only $v_0$ in the disk bases,
Lemma~\ref{lem:disk-stabilization} shows that the homotopy equivalence data in degrees $[-1,1]$ suffice.

Conversely, use the type-preserving Clifford circuit to identify the stabilized codes and write $C$ for the common code.
By Lemma~\ref{lem:realization-tail-splice}, each of $F\oplus A$ and $G\oplus B$ is chain-isomorphic to $F_X^{(n)}(C;A_X,A_Z)$ for a choice of free resolutions $A_X$ of $L_X$ and $A_Z$ of $L_Z$.
Proposition~\ref{prop:sector-resolution-independence} then gives $F\oplus A\simeq_{\mathrm h}G\oplus B$ over $R_n$.
Since $A$ and $B$ are contractible, $F\simeq_{\mathrm h}G$.
\end{proof}

\subsection[Acyclic extensions and padding]{Acyclic extensions and padding}
\label{subsec:acyclic-extensions}

The next result treats coupled extensions by ancillas, beyond stacking with an independent
acyclic summand. We first isolate the elementary circuit move used in its proof.
For matrices over $R_n$, write $M^\dagger=\overline{M}^{\,T}$, where the bar denotes the Laurent involution.

\begin{lemma}
\label{lem:acyclic-extension}
	Suppose two projective CSS codes on $n$-level qudits have $Z$-stabilizer matrices
	\begin{equation}
		\sigma_1^Z = a, \qquad
		\sigma_2^Z = \begin{pmatrix} a & f \\ 0 & m \end{pmatrix},
	\end{equation}
	and $X$-stabilizer matrices
	\begin{equation}
		\sigma_1^X = b^\dagger, \qquad
		\sigma_2^X = \begin{pmatrix}
			b^\dagger & 0
			\\
			g^\dagger & k
		\end{pmatrix},
	\end{equation}
	where $f$ and $g$ are single columns, and $k$ and $m$ are integers such that $k m = \pm n$.
	If $k f \in \im a$, then these codes are CSS-equivalent.
\end{lemma}

\begin{proof}
	Without loss of generality, by stabilizer changes of basis, we can assume $k$ and $m$ are positive
	integers.
	Set $l = m n$. We pad the qudits of the upper block-row of the
	second code to dimension $l$ in the $X$-constraint orientation, and the qudits of the lower block row in the
	$Z$-constraint orientation. The new stabilizer matrices over $R_l$ are given by:
	\begin{equation}
		\sigma'^Z_2
		=
		\begin{pmatrix}
			m a' & m f' & 0
			\\
			0 & m & n
		\end{pmatrix},
		\qquad
		\sigma'^{X}_2
		=
		\begin{pmatrix}
			b'^\dagger & n & 0
			\\
			m g'^\dagger & 0 & n
		\end{pmatrix},
	\end{equation}
	where $a',b',f',g'$ are lifts to $R_l$.
	Acting with the SUM gate that subtracts $f'$ times the bottom row from the top row in the
	$Z$-sector, while adding $f'^\dagger$ times the top row to the bottom row in the $X$-sector,
	we transform these to
	\begin{equation}
		\sigma''^Z_2
		=
		\begin{pmatrix}
			m a' & 0 & - n f'
			\\
			0 & m & n
		\end{pmatrix},
		\qquad
		\sigma''^{X}_2
		=
		\begin{pmatrix}
			b'^\dagger & n & 0
			\\
			f'^\dagger b'^\dagger + m g'^\dagger & n f'^\dagger & n
		\end{pmatrix}.
	\end{equation}
	The hypothesis that $k f \in \im a$ lifts to the relation $n f' \in \im m a'$, so by a stabilizer
	change of basis, we may remove the $- n f'$ entry from this $Z$-stabilizer matrix.
	On the other hand, the commuting stabilizer condition implies $\sigma^{X\dagger}_2 \sigma^Z_2 =
	0$, and in particular $b f + m g = 0$ in $R_n$. Hence, the lifted expression $b' f' + m g'$ is
	divisible by $n$ in $R_l$. Therefore, further stabilizer basis changes can clear
	out the first two entries of the bottom row of this $X$-sector matrix.
	The result is equivalent to the first CSS code up to stacking CSS product-state ancillas and padding.
\end{proof}

\begin{lemma}
\label{lem:periodic-extension-inclusion}
Let $n=p^k$ with $p$ prime and $k\geq1$, and let $T$ be a shift of the periodic acyclic complex
of Appendix~\ref{appendix:acyclic-complexes}. Given a short exact sequence
$0\to F\xrightarrow{j}G\to T\to0$ of proper $\Z_n$-tame fusion complexes,
there is a CSS equivalence from $C(F)$ to $C(G)$ whose $X$-sector comparison zigzag
represents the map induced by $j$ in $\mathrm D(R)$.
\end{lemma}

\begin{proof}
	Since $T$ is degreewise free, split $G=F\oplus T$ as graded modules and write
	$d_1^G=\left(\begin{smallmatrix}a&f\\0&m\end{smallmatrix}\right)$ and
	$d_0^G=\left(\begin{smallmatrix}b&g\\0&q\end{smallmatrix}\right)$, where $mq=\pm n$.
	Since $d_2^T=q$, the relation $d_1^Gd_2^G=0$ gives $qf\in\im a$.
	Lemma~\ref{lem:acyclic-extension} now gives a CSS equivalence from $C_1=C(F)$ to $C_2=C(G)$.

	Pad $C_1$ as in the upper block of $C_2$, and denote the padded codes by $\widehat C_i$.
	We use
	a tilde to denote any lift from $R_n$ to $R_{mn}$, and a bar to denote reduction modulo $n$.
	Since $P_X/L_X$ enters the $X$-sector code fusion complex through $D_I(P_X/L_X)$,
	the maps on $P_X/L_X$ run in the opposite direction from those on $L_Z$.
	On $L_Z$ and $P_X/L_X$, respectively, stacking followed by the inverse SUM circuit induces the top arrows of the commutative squares
	\[
	\begin{tikzcd}[ampersand replacement=\&,column sep=4.8em,row sep=2.8em]
	 (L_Z)_{\widehat C_1} \ar[r,"{m\tilde z\mapsto(m\tilde z,0)}"] \ar[d,"{m\tilde z\mapsto z}"']
	   \& (L_Z)_{\widehat C_2} \ar[d,"{(m\tilde z,w)\mapsto(z,\bar w)}"] \\
	 (L_Z)_{C_1} \ar[r,"{z\mapsto(z,0)}"'] \& (L_Z)_{C_2}
	\end{tikzcd},
	\qquad
	\begin{tikzcd}[ampersand replacement=\&,column sep=4.8em,row sep=2.8em]
	 (P_X/L_X)_{\widehat C_1}
	   \& (P_X/L_X)_{\widehat C_2} \ar[l,"{[u,v]\mapsto[u]}"'] \\
	 (P_X/L_X)_{C_1} \ar[u,"{[x]\mapsto[\tilde x]}"]
	   \& (P_X/L_X)_{C_2} \ar[l,"{[x,y]\mapsto[x]}"] \ar[u,"{[x,y]\mapsto[\tilde x,m\tilde y]}"']
	\end{tikzcd},
	\]
	where the vertical arrows come from the padding reductions of Corollary~\ref{cor:padding-sector-cones}.
	The bottom arrows are induced by $j_0$ and $j_0^*$, respectively.
	Under the natural identification of Proposition~\ref{prop:css-realization}(i),
	the map represented by the $X$-sector comparison zigzag therefore corresponds to $[j]$.
\end{proof}

\begin{theorem}[{Acyclic extensions are CSS equivalences}]
\label{thm:css-acyclic-extensions}
	Suppose
\begin{equation}
 0\longrightarrow F\xrightarrow{j}E\longrightarrow A\longrightarrow0
\end{equation}
is a degreewise split exact sequence of proper $\Z_n$-tame fusion complexes, with $A$ acyclic.
There is a CSS equivalence from $C(F)$ to $C(E)$ whose
$X$-sector comparison zigzag represents the map induced by the inclusion $j$ in $\mathrm D(R)$.
\end{theorem}

\begin{proof}
The Chinese remainder decomposition takes $j$ to the direct sum of its prime-power components,
so we may assume $n=p^r$.
Proposition~\ref{prop:homotopy-acyclic} gives a homotopy equivalence $q:A'\to A$ with $A'$ obtained by finitely many sums, shifts and cones
of the periodic rank-one complex with alternating differentials $p,p^{r-1}$.

With graded splittings, write
\begin{equation}
 d_E=\begin{pmatrix}d_F&\tau\\0&d_A\end{pmatrix},\qquad
 E'=F\oplus A',\quad
 d_{E'}=\begin{pmatrix}d_F&\tau q\\0&d_{A'}\end{pmatrix}.
\end{equation}
The map $\id_F\oplus q:E'\to E$ is a homotopy equivalence since the induced map of extension
triangles is an isomorphism on the subcomplex and quotient terms in the homotopy category.
By Theorem~\ref{thm:circuit-equiv}, there is a stabilized Clifford circuit whose $X$-sector comparison zigzag represents the map induced by $\id_F\oplus q$ in $\mathrm D(R)$.

	The finite cone construction orders a basis of $A'$ so that its
differentials are upper triangular with rank-one periodic diagonal blocks.
It gives a finite filtration
\begin{equation}
 F=E^0\subset E^1\subset\cdots\subset E^s=E'
\end{equation}
whose successive quotients are shifts of those periodic acyclic complexes.
Each $E^i$ is quasi-isomorphic to $F$ and hence proper. Extend a basis of $F_0$ along the
filtration. By Lemma~\ref{lem:periodic-extension-inclusion}, the $X$-sector comparisons along
the filtration compose to the map induced by $j':F\hookrightarrow E'$. Composing with the
stabilized Clifford circuit realizes the map induced by $j$, since $(\id_F\oplus q)j'=j$
as chain maps. This completes the proof.
\end{proof}

\begin{corollary}
\label{cor:css-acyclic-triviality}
An acyclic CSS code is CSS-equivalent to a CSS product-state ancilla.
\end{corollary}

\begin{proof}
Let $C$ be an acyclic CSS code. Choose $n\geq2$ divisible by all its qudit dimensions and $Z$-pad every qudit to dimension $n$, obtaining a CSS-equivalent code $C'$. By Proposition~\ref{prop:css-realization} and Corollary~\ref{cor:padding-preserves-fusion-complex}, the complex $A=F_X^{(n)}(C')$ is proper, $\Z_n$-tame and acyclic, and $C(A)=C'$. Take $E=A$ and $F=0$ in Theorem~\ref{thm:css-acyclic-extensions}. Thus $C'$ is CSS-equivalent to $C(0)$, the empty code, which is CSS-equivalent to a CSS product-state ancilla by allowed stacking.
\end{proof}

\subsection[Derived comparison and the classification]{Derived comparison and proof of the characterization}
\label{subsec:derived-classification}

\begin{theorem}[Realization of prescribed derived isomorphisms]
\label{thm:derived-circuit-equiv}
	Let $F$ and $G$ be proper uniformly quasi-free fusion complexes over $R_n$, for some $n \geq 2$.
	Then $F\cong G$ in $\mathrm D(R)$ if and only if $C(F)$ and $C(G)$ are CSS-equivalent.
	For every isomorphism $\varphi:F\xrightarrow{\sim}G$ in $\mathrm D(R)$, there is a CSS equivalence
	from $C(F)$ to $C(G)$ whose $X$-sector comparison zigzag represents $\varphi$.
\end{theorem}

\begin{proof}[Proof of Theorem~\ref{thm:derived-circuit-equiv}]
The backwards direction follows from Proposition~\ref{prop:css-fusion-invariance}
and reconstruction for uniformly quasi-free complexes (Proposition~\ref{prop:css-realization}(i)).
For the forward direction, Proposition~\ref{prop:common-coefficient-roof} represents $\varphi$ by a roof
\[
 F\xleftarrow{\simeq}H\xrightarrow{\simeq}G
\]
over $R_N$ for some power $N=n^s$, with $H$ bounded below and degreewise finitely generated free.

Let $F'$ and $G'$ be the $\Z_N$-tame presentations obtained by $Z$-padding the endpoint codes to dimension $N$.
Corollary~\ref{cor:padding-preserves-fusion-complex} identifies $F$ with $F'$ and $G$ with $G'$ in $\mathrm D(R_N)$.
Since $H$ is $K$-projective, the two legs of the roof followed by these identifications are represented by chain maps. The resulting roof $F'\xleftarrow{\simeq}H\xrightarrow{\simeq}G'$
represents $\varphi$ under the padding identifications.

We therefore reduce to proving the theorem for a quasi-isomorphism $f:U\to V$ of proper $\Z_N$-tame fusion complexes.
Form the mapping cylinder short exact sequence
\[
 0\to U\to\cyl(f)\to\cone(f)\to0.
\]
This sequence is degreewise split and its quotient is acyclic, so Theorem~\ref{thm:css-acyclic-extensions}
provides the CSS moves relating $C(U)$ and $C(\cyl(f))$. By Theorem~\ref{thm:circuit-equiv}, a stabilized Clifford circuit realizes the standard deformation retraction of $\cyl(f)$ onto $V$.
The two $X$-sector comparisons therefore realize the map induced by $f$, since the cylinder inclusion $i$ and retraction $r$ satisfy $ri=f$.

Applying this argument to both legs of the roof gives CSS moves from $C(F')$ through $C(H)$
to $C(G')$. Composing with the endpoint padding moves gives a sequence $\mathcal E$ satisfying
$F_X(\mathcal E)=\eta_G\varphi\eta_F^{-1}$.
\end{proof}

\begin{proof}[Proof of Theorem~\ref{thm:css-classification}]
	Proposition~\ref{prop:css-fusion-invariance} gives a well-defined assignment
on CSS-equivalence classes. 
Proposition~\ref{prop:css-realization}(i) proves surjectivity.
	For injectivity, take the uniformly quasi-free $X$-sector fusion complexes $F$ and $G$ of two codes
with the same $X$-sector theory. Proposition~\ref{prop:pcf-onsite-cones} gives
$F\cong G$ in $\mathrm D(R)$, and Proposition~\ref{prop:css-realization}(ii) recovers
the codes as $C(F)$ and $C(G)$. They are CSS-equivalent by Theorem~\ref{thm:derived-circuit-equiv}.
\end{proof}

\begin{proof}[Proof of Theorem~\ref{thm:prescribed-css-isomorphisms}]
Choose $n\geq2$ annihilating both Pauli modules, and set $F=F_X^{(n)}(C)$ and $G=F_X^{(n)}(C')$. Proposition~\ref{prop:css-realization}(ii) identifies $C(F)=C$ and $C(G)=C'$, and part (i) gives derived isomorphisms $\eta_F:F\to F_X(C)$ and $\eta_G:G\to F_X(C')$. Apply Theorem~\ref{thm:derived-circuit-equiv} to $\psi=\eta_G^{-1}\varphi\eta_F$. The resulting sequence $\mathcal E$ satisfies $F_X(\mathcal E)=\eta_G\psi\eta_F^{-1}=\varphi$, as required.
\end{proof}

\begin{corollary}
\label{cor:pointlike}
	If two CSS codes have pointlike $X$-sector fusion complexes, then they are CSS-equivalent
	if and only if their $X$-sector point-excitation modules are isomorphic as $R$-modules.
\end{corollary}
\begin{proof}
	A complex with a single nonzero homology module is quasi-isomorphic to the complex consisting of
	that homology module placed in its own degree. Apply Theorem~\ref{thm:css-classification}.
\end{proof}


\section{Fully mobile CSS codes}
\label{sec:fully-mobile}

Here we study CSS codes whose $X$-sector is fully mobile, as an application of our characterization theorem. After suitable restructuring, we show such a code is CSS-equivalent to a stack of higher-form toric codes and repetition codes, with the latter being absent in the Lagrangian case.
This generalizes results of Li and Williamson \cite{Li_Williamson_2026} and He \emph{et al.} \cite{He_2026_Decoupling} to arbitrary qudit dimension.

The support of an $R$-module $M$ is the set $\Supp(M)$ of prime ideals $\mathfrak p$ for which the localization $M_{\mathfrak p}$ is nonzero.
For $M$ finitely generated, $\Supp(M)=V(\Ann_R M)$, where $V(J)$ denotes the set of primes containing the ideal $J$.
The Krull dimension of a nonzero finitely generated module is the dimension of its support, namely the largest number of strict inclusions in a chain of primes in $\Supp(M)$.

We recall the following:
\begin{theorem}[{Integral form of \cite[Proposition~36]{Ruba_2024}}]
\label{thm:mobile-module-period}
	Let $x_1,\ldots,x_d$ generate $\T\cong\Z^d$. A nonzero finitely generated $R$-module
	has Krull dimension zero if and only if it is $\Z$-torsion and is annihilated by
	$I_N=(1-x_1^N,\ldots,1-x_d^N)$ for some $N>0$.
\end{theorem}
\noindent In the physical situation that elements of such an $R$-module are excitation types, this theorem tells us that every excitation can be translated $N$ units along each coordinate direction without changing its type.  This justifies the following definition:
\begin{defn}
	A fusion theory is \textbf{fully mobile} if each of its nonzero homology modules
	has Krull dimension zero.
\end{defn}

\begin{proposition}
\label{prop:fully-mobile-splitting}
	If $F$ is a fully mobile fusion theory, then after a suitable coarse-graining, it is quasi-isomorphic to
	the direct sum of its shifted homologies,
	\[
		F \simeq \bigoplus_i H_i(F)[i],
		\qquad
		H_i(F) \cong G_i,
	\]
	where for each $i$, $G_i$ is a finite abelian group on which translation acts trivially. 
\end{proposition}

The same conclusion holds for any complex of $R$-modules with only finitely many nonzero
homology modules, each finitely generated and of Krull dimension zero.

\begin{proof}
	The claim is immediate if $F$ is acyclic. Otherwise let
	$I=\bigcap_{i:H_i(F)\ne 0}\Ann_R H_i(F)$.
	Then $V(I)$ is the finite union of the zero-dimensional supports $\Supp(H_i(F))$ for $H_i(F)\ne 0$, and hence is zero-dimensional.
	Each $H_i(F)$ belongs to $T_I(\mathcal M)$ in the notation of Appendix~\ref{appendix:derived-methods}.
	Proposition~\ref{prop:derived-equiv} therefore gives a bounded representative $G$ of $F$
	whose terms are finitely generated and supported on $V(I)$.

	Apply Theorem~\ref{thm:mobile-module-period} to each nonzero term of $G$ and
	take a common multiple $N$ of their periods. Each term is a finite abelian group
	because it is finitely generated over the finite ring $R/(n,I_N)$ for some $n>0$ annihilating that term.
	The coarse translations $\T'=\T_N$ act trivially on every term of $G$, so we may treat $G$ as a complex of abelian groups.
	Since $\Z$ has global dimension one, this complex splits as the direct sum of its
	shifted homology groups in $\mathrm D^b(\Z)$
	\cite[\href{https://stacks.math.columbia.edu/tag/0EWX}{Tag 0EWX}]{stacks-project}.
\end{proof}

\begin{defn}
	Let $G$ be a finite abelian group, viewed as an $R$-module by taking translations to act trivially. 
	Decompose $G$ into its cyclic factors $G = \oplus_{i=1}^l \Z_{n_i}$, and for each $i$ let 
	\[
		F_i = K_{R_{n_i}}(1-x_1, \dots, 1 - x_d)
	\]
	be the Koszul resolution of {$(\Z/n_i)[0]$} over $R_{n_i}$.
	Now form the direct sum 
		$F = \oplus_i F_i$.
	\begin{itemize}
		\item The \textbf{infinite-lattice $Z$-type $G$-repetition} code is $C(F)$.
			\item The \textbf{infinite-lattice $X$-type $G$-repetition} code is $C(F[-d])$.
		\item For $1 \leq i \leq d-1$, the \textbf{$(i,d-i)$ $G$-toric code} is $C(F[-i])$.
	\end{itemize}
\end{defn}

The notation for the $(i,d-i)$ toric code follows Refs.~\cite{Zhu_2022_Fractal,Li_Williamson_2026}.  The $X$-sector excitations of the $(i,d-i)$ toric code are $(i-1)$-dimensional objects.  That is, they are pointlike excitations when $i=1$, line excitations when $i=2$, and so on.

\begin{theorem}
\label{thm:fully-mobile-css}
	Let $C$ be a translation-invariant CSS code with fully mobile $X$-sector fusion theory.
	For some $N\geq1$, the restructured code $i_N^*C$ is CSS-equivalent to a finite stack of $(i, d-i)$
	toric codes and $X$- and $Z$-type repetition codes with finite abelian coefficient groups.

	{If $C$ is Lagrangian, then $i_N^*C$ is CSS-equivalent to a
	finite stack of $(i,d-i)$ toric codes.}
\end{theorem}

\begin{proof}
	Choose $N$ so that the conclusion of Proposition~\ref{prop:fully-mobile-splitting}
	holds for the $X$-sector of $i^*_N C$, and work with this restructured code throughout.
 The $X$-sector complex is then
	quasi-isomorphic to a direct sum of shifts $G[-j]$, $0\le j\le d$, of finite abelian groups
	with trivial translation action. Represent each summand by the shifted Koszul resolution
	in the preceding definition. Theorem~\ref{thm:css-classification} identifies $i_N^*C$ with the resulting stack.
	For Lagrangian $C$, completeness of the $X$-sector fusion theory excludes both
	repetition code factors.
\end{proof}

\section{Applications to planon-modular CSS codes}
\label{sec:foliated-css}

We apply our characterization theorem to questions of foliated renormalization group (RG) and foliated phase equivalence \cite{Shirley_2018} that remained open in earlier studies of CSS fracton models. Ref.~\cite{Wickenden_2025_PRB} established foliated RG decompositions at the level of excitation theories for the four-planar X-cube and four-color cube (FCC) models, but the corresponding circuit equivalences remained conditional on a physical assumption. In addition, it was shown that two different presentations of the four-planar X-cube model have the same excitation data, and a decomposition of the odd-order FCC model into four-planar X-cube models was predicted, but the corresponding circuit equivalences remained unproved. In this section we establish these circuit equivalences and find a new decomposition of the order-two FCC model. We avoid the difficulty of constructing circuits for large coarse-grained stabilizer matrices by comparing fusion modules in one CSS sector. For the pointlike sector theories considered below, Corollary~\ref{cor:pointlike} promotes the resulting module isomorphisms to CSS equivalence, and hence stable physical circuit equivalence.

We first give precise definitions of foliated RG fixed point and foliated phase equivalence within the setting of translation-invariant Pauli codes.  Then we review some key facts on the structure of planon-modular fracton orders from Ref.~\cite{Wickenden_2025_PRB}. After this setup, we present the results mentioned above. Details are given in Appendices~\ref{appendix:4xc} and~\ref{appendix:fcc-decomp}. We note that we establish the existence of quantum circuits, but do not extract their gate sequences.

\subsection[Foliated RG fixed points and phase equivalence]{Foliated RG fixed points and phase equivalence}

Entanglement renormalization of fracton stabilizer models can exhibit bifurcation, in which a coarse-grained model splits into several decoupled models~\cite{Haah_2014_Bifurcation,Dua_2020}. In foliated entanglement renormalization, decoupled two-dimensional topological layers are a resource that can be added or removed~\cite{Shirley_2018}. Here we use translation-invariant Pauli codes to specify this resource microscopically, and stable (translation-invariant) circuit equivalence as defined in Definition~\ref{def:stable-circuit-equivalence}. Write $\simeq_{\rm st}$ for that equivalence. Product-state ancillas are already included in $\simeq_{\rm st}$.

\begin{defn}
\label{def:decoupled-layer-code}
Let $\Gamma\subset\T = \Z^3$ be a primitive rank-two subgroup; equivalently, $\T/\Gamma\cong\Z$. Let $B$ be a two-dimensional translation-invariant Lagrangian Pauli code with translation group $\Gamma \cong \Z^2$. The associated \textbf{decoupled layer code} places an independent copy of $B$ on each plane indexed by a coset of $\Gamma$. Its stabilizer group is generated by the stabilizers within the individual copies, with no coupling between planes. A \textbf{layer stack} is a finite stack of such codes, with possibly different plane orientations and finite abelian groups $G$. The empty stack is allowed.
\end{defn}

Thus a layer stack consists of finitely many periodic families of layers, not finitely many isolated planes. No CSS condition is imposed on the layer resource in this definition; however, all layer stacks used in our proofs are stacks of two-dimensional toric codes, and are therefore CSS.

For the RG step, recall that $i_m^*C$ denotes restructuring by $m$ (Definition~\ref{def:lattice-restructuring}): coarse-graining to $\T_m$ followed by uniform rescaling back to the standard lattice. Each new cell contains $m^3$ original cells, and a new translation $t$ acts as the original $t^m$. The fixed-point condition below compares this code with $C$ itself, which has its original degrees of freedom and stabilizer pattern per site of the standard lattice.

\begin{defn}
\label{def:foliated-fixed-point}
A three-dimensional Pauli code $C$ is a \textbf{foliated RG fixed point} if for some integer $m>1$ and layer stack $L$ there is a stable circuit equivalence
\begin{equation} \label{eqn:foliated-RG}
 i_m^*C\simeq_{\rm st} C\otimes L.
\end{equation} 
\end{defn}

In some cases a code $C$ may not be a foliated RG fixed point, but it may become one after a preliminary restructuring. For example, there may be some $k > 1$ such that $i^*_k C$ is a foliated RG fixed point.

Ref.~\cite{Shirley_2018} also introduced the notion of foliated phase equivalence. Like any phase equivalence, this groups physical systems into equivalence classes (phases). This is conceptually distinct from the property of being a foliated RG fixed point, which is a self-similarity condition that either holds or does not hold for a particular system. Here we formulate a translation-preserving version of foliated phase equivalence within Pauli codes.

\begin{defn}
\label{def:foliated-phase}
Two three-dimensional Pauli codes $C,C'$ are in the same \textbf{foliated phase} if there are layer stacks $L,L'$ such that
\begin{equation}
 C\otimes L\simeq_{\rm st}C'\otimes L'.
\end{equation}
\end{defn}

We note that Equation~\ref{eqn:foliated-RG} implies that if $C$ is a foliated RG fixed point under restructuring by $m$, then $i_m^*C$ and $C$ are in the same foliated phase.

At the module level, a layer with in-plane ring $A=\Z[\Gamma]$ and module of pointlike excitation types $M$ has the induced module $M\otimes_A R$ for the decoupled layer code. We thus call an $R$-module a \textbf{decoupled layer module} if it is isomorphic to a module of the form $M \otimes_A R$, where $M$ is a $\Z$-torsion finitely-generated $A$-module that is either zero or zero-dimensional. The nonzero case has a finite-index subgroup of in-plane translations acting trivially, by Theorem~\ref{thm:mobile-module-period}. In particular, denoting $\Gamma=\T_a$ and defining $T_a=\Z_n[\T/\T_a]\cong\Z_n[t_a^{\pm1}]$, a stack of $a$-oriented $\Z_n$ toric-code layers has $Q^X_0 \cong Q^Z_0 \cong T_a$, so $Q_0 \cong T_a \oplus T_a$.

\subsection[Review of planon-modular fracton orders]{Review of planon-modular fracton orders}
\label{subsec:plane-charges}

We now review material from Ref.~\cite[Sec.~II]{Wickenden_2025_PRB} that will be needed below. As there, we assume no nonzero fully mobile excitation sectors; this is necessary for planon-modularity, since a fully mobile excitation has trivial braiding with every planon. Let $Q_0=H_{-1}(F(C))$ be the module of pointlike excitation types, and choose $n$ annihilating $Q_0$. A \textbf{planon} $p \in Q_0$ is a nonzero excitation sector mobile in a plane, whose full stabilizer subgroup $\T_p=\{g\in\T:gp=p\}$ has rank exactly two; its orientation is the real span of that subgroup. For each plane orientation $a$, let $Q_{0,a}$ consist of the planons of that orientation together with zero; this is a submodule $Q_{0,a} \subset Q_0$ by Ref.~\cite[Appendix~A]{Wickenden_2025_PRB}. Braiding such a planon around a point excitation gives a bilinear pairing $\langle\ ,\ \rangle_a:Q_{0,a}\times Q_0\to\Z_n$. The code is \textbf{planon-modular} if every nonzero $s\in Q_0$ has $\langle p,s\rangle_a\ne0$ for some $a$ and $p\in Q_{0,a}$.

In a planon-modular code there are finitely many planon orientations. Two point excitations have the same $a$-oriented \textbf{plane charge} if no $a$-oriented planon distinguishes them. The set of $a$-oriented plane charges forms a module $\mathcal D_a$, defined by
\begin{equation}
 K_a=\{s\in Q_0:\langle p,s\rangle_a=0\text{ for all }p\in Q_{0,a}\},
 \qquad \mathcal D_a=Q_0/K_a,\qquad \pi_a:Q_0\to\mathcal D_a,
\end{equation}
where $\pi_a$ is the quotient map.
These quotient maps assemble into a natural combined map $\pi:Q_0\to\mathcal D=\bigoplus_a\mathcal D_a$, and planon-modularity is the property that $\pi$ is injective. The \textbf{constraint module} $\mathcal C=\mathcal D/\pi(Q_0)$ is finite, and we have the short exact sequence
\begin{equation}
\label{eq:plane-charge-sequence}
0\longrightarrow Q_0\xrightarrow{\pi}\mathcal D\xrightarrow{\omega}\mathcal C\longrightarrow0.
\end{equation}
Our $Q_0$, $Q_{0,a}$, $\mathcal D_a$, and $\mathcal D$ correspond respectively to $S$, $S_a$, $Q_a$, and $Q$ in Ref.~\cite{Wickenden_2025_PRB}.
The condition $\omega(q)=0$ specifies which plane-charge configurations correspond to actual excitations.

Let $\T_a$ be the subgroup acting trivially on all of $\mathcal D_a$. It has rank two and lies in orientation $a$; it need not initially contain every lattice translation in that plane. Each $\mathcal D_a$ is a module over $T_a=\Z_n[\T/\T_a]$. After suitable preliminary uniform restructuring, one can arrange $\T/\T_a\cong\Z$ for every orientation, with these groups understood for the restructured code.

For CSS codes, the same-type braidings vanish, and the sequence of Equation~\ref{eq:plane-charge-sequence} splits into its $X$- and $Z$-sector sequences. We write $Q_0^\nu=H_{-1}(F_\nu(C))$, $\mathcal D_a^\nu=\pi_a(Q_0^\nu)$, and $\mathcal C_\nu=\operatorname{coker}(Q_0^\nu\to\bigoplus_a\mathcal D_a^\nu)$, for $\nu=X,Z$. Thus we have
\begin{equation}
0\longrightarrow Q_0^\nu\longrightarrow\bigoplus_a\mathcal D_a^\nu
\xrightarrow{\omega_\nu}\mathcal C_\nu\longrightarrow0.
\end{equation}
The sector label refers to the violated stabilizers, as throughout this paper: $X$-sector excitations are created by $Z$ movers, and conversely.

\subsection[Results on planon-modular CSS codes]{Results on planon-modular CSS codes}

In this section we establish the results for four-planar X-cube models and the FCC model summarized at the beginning of Section~\ref{sec:foliated-css}.  First we obtain some general results pertaining to general planon-modular CSS codes, on which those applications rely.

\begin{lemma}
\label{lem:pmod-css-pointlike}
A three-dimensional planon-modular Lagrangian CSS code has pointlike $X$- and $Z$-sector fusion theories.
\end{lemma}
\begin{proof}
Both sectors are complete and are derived duals of one another by Theorem~\ref{thm:pcf-css-decomposition}. Planon-modularity excludes fully mobile point sectors, which have trivial braiding with every planon. For a complete three-dimensional fusion theory, the only possible nonzero homology groups are in degrees $-1,-2$, and the degree-$-2$ homology of its dual depends only on the maximal zero-dimensional submodule of its degree-$-1$ homology~\cite[Theorem~5.6]{Shirley_2026_BFC}. That submodule consists of fully mobile point sectors and hence vanishes here. Apply this result to each CSS sector to conclude that the other has no degree-$-2$ homology.
\end{proof}

\begin{proposition}
\label{prop:sector-module-circuit}
Let $C,C'$ be CSS codes with pointlike $\nu$-sector fusion theories for the same choice $\nu=X$ or $Z$. If $Q_0^\nu(C)\cong Q_0^\nu(C')$ as $R$-modules, then $C$ and $C'$ are CSS-equivalent and thus stably circuit-equivalent.
\end{proposition}
\begin{proof}
For $\nu=X$ this is Corollary~\ref{cor:pointlike} followed by Proposition~\ref{prop:css-physical-implementation}. For $\nu=Z$, the module isomorphism identifies the pointlike $Z$-sector fusion theories; sector duality then identifies the $X$-sector theories, so Theorem~\ref{thm:css-classification} applies.
\end{proof}

The next lemma gives sufficient conditions for a fusion module to split, after suitable lattice restructuring, into a direct sum of the original module plus summands corresponding to decoupled toric code layers. Proposition~\ref{prop:sector-module-circuit} tells us that it is enough to apply this lemma either to $Q^X_0$ or $Q^Z_0$ to obtain a physical stable circuit equivalence. The next lemma is a fusion-module variant of the dilation and splitting argument in Ref.~\cite[Appendix~B, Proposition~B.2]{Wickenden_2025_PRB}; no braiding data enter its statement.

\begin{lemma}
\label{lem:free-plane-foliation}
Suppose there is an exact sequence
\begin{equation}
0\longrightarrow Q_0\longrightarrow \mathcal D\xlongrightarrow{\omega}
C\longrightarrow0,
\qquad
\mathcal D =\bigoplus_a \mathcal D_a,
\end{equation}
where $C$ is finite and, for each plane orientation $a$,
$\mathcal D_a$ is a free $T_a$-module of finite rank $r_a$, with $T_a = \Z_n[\T/\T_a] \cong
\Z_n[t_a^\pm]$.
Then, for some integer $m>1$, the map
$i_m:R\to R$, $g\mapsto g^m$, satisfies
\begin{equation}
i_m^*Q_0\cong Q_0\oplus\bigoplus_a T_a^{(m-1)r_a}.
\end{equation}
\end{lemma}

\begin{proof}
Since $C$ is finite, the translation action on $C$ has finite image.
Choose $m>1$ such that $g^{m-1}$ acts trivially on $C$ for every
$g\in\T$. Thus $i_m^*C=C$ as $R$-modules.
Choose a $T_a$-basis $q_{a,j}$ of each $\mathcal D_a$. The dilation map
\begin{equation}
D_m:\mathcal D\longrightarrow i_m^*\mathcal D,\qquad
f(t_a)q_{a,j}\longmapsto f(t_a^m)q_{a,j},
\end{equation}
is $R$-linear and injective, and $\omega D_m=\omega$.
As a module over $\Z/n[t_a^{\pm m}]$, the underlying module $\mathcal D_a$
has basis $t_a^r q_{a,j}$, $0\leq r<m$. Replace the generators with
$r>0$ by
\begin{equation}
p_{a,r,j}=t_a^r q_{a,j}-t_a^{mr}q_{a,j}.
\end{equation}
This is an invertible triangular basis change. The generators with
$r=0$ span $D_m\mathcal D_a$, while the $p_{a,r,j}$ span a free complement
$P_a\cong T_a^{(m-1)r_a}$ in the restricted module.
Moreover, $\omega(p_{a,r,j})=0$ by the choice of $m$.
Consequently
\begin{equation}
i_m^*\mathcal D=D_m\mathcal D\oplus P,\qquad P=\bigoplus_a P_a\subseteq\ker\omega,
\end{equation}
and taking kernels gives $i_m^*Q_0=D_mQ_0\oplus P\cong Q_0\oplus P$.
\end{proof}

Now we combine these results to obtain a useful criterion for a planon-modular CSS code to be a foliated RG fixed point:

\begin{theorem}
\label{thm:foliated}
Consider a planon-modular Lagrangian CSS code $C$.
Suppose, for each plane orientation $a$, that
 the $X$-sector plane-charge module is free of rank $r_a$ over $T_a\cong\Z_n[t^\pm]$.
Then, for some integer $m>1$,
\[
 i_m^*C\simeq_{\rm st}C\otimes L,
\]
where $L$ consists of $(m-1)r_a$ copies of a periodic stack of decoupled $a$-oriented $\Z_n$ toric-code layers for each $a$. In particular, $C$ is a foliated RG fixed point. The same statement holds with $Z$ in place of $X$.
\end{theorem}

\begin{proof}
Apply Lemma~\ref{lem:free-plane-foliation} to the chosen sector's exact sequence. Each summand $T_a$ in its free complement is the corresponding sector module of a periodic stack of decoupled $a$-oriented $\Z_n$ toric-code layers. Lemma~\ref{lem:pmod-css-pointlike} gives pointlike sector theories for the original code; restriction of scalars under coarse-graining is exact, and the subsequent re-identification of translations preserves this property, so the restructured code also has pointlike sector theories. The toric-code layer theories are also pointlike. Proposition~\ref{prop:sector-module-circuit} therefore identifies the restructured code with the original code stacked with these periodic stacks of decoupled layers.
\end{proof}

Now we apply these results to the four-planar X-cube model.  In fact two variants of this model have been proposed in the literature \cite{Shirley_2018,Shirley_2019,Shirley_2023}, and here we resolve a question of their equivalence raised in \cite{Wickenden_2025_PRB}.
These are both generalizations of the usual X-cube model \cite{Vijay_2016},
with qudits on edges of cellular decompositions formed by planes in four orientations.
One construction uses the pyrochlore lattice; the other shifts the $(111)$ planes
to pass through cubic lattice vertices instead of edge midpoints
\cite{Shirley_2018,Shirley_2019,Shirley_2023,Wickenden_2025_PRB}.
Both have purely $X$-type and purely $Z$-type stabilizer generators, so they are CSS codes.
We use the $\Z_n$ model of Ref.~\cite[Sec.~V~E]{Wickenden_2025_PRB} for the vertex variant. For the midpoint variant, we define its $\Z_n$ generalization by the signed matrices in Appendix~\ref{appendix:4xc}; at $n=2$ it recovers the earlier qubit construction.

\begin{proposition}
\label{prop:four-planar-circuits}
The two four-planar X-cube variants are stably circuit-equivalent.
They are foliated RG fixed points: restructuring by two splits off one periodic stack of decoupled $\Z_n$ toric-code layers in each of their four plane orientations.
\end{proposition}
\begin{proof}
Appendix~\ref{appendix:4xc} identifies both $X$-sector fusion modules with the same plane-charge kernel and proves that their sector complexes are pointlike. Proposition~\ref{prop:sector-module-circuit} gives their equivalence. In the common plane-charge short exact sequence, each oriented plane-charge module is free of rank one over $T_a$, and translations act trivially on the constraint module. Lemma~\ref{lem:free-plane-foliation} therefore applies with $m=2$ and gives the stated layer multiplicities; Proposition~\ref{prop:sector-module-circuit} promotes this splitting to a stable circuit equivalence implementing the foliated RG.
\end{proof}

Turning to the FCC model, we prove it is a foliated RG fixed point as proposed in \cite{Wickenden_2025_PRB}, and study its decomposition after restructuring. Throughout this paper, we present the model on the conventional simple-cubic lattice: each cell contains four fcc sites, with two $n$-level qudits per fcc site, giving eight qudits per site of our standard lattice~\cite[Sec.~V~F]{Wickenden_2025_PRB}. Its plane-charge ranks in either CSS sector are four in each Cartesian orientation and one in each of the four $(111)$ orientations. The $2n$th powers of elementary simple-cubic translations act trivially on the constraint module \cite{Wickenden_2025_PRB}. For the self-similar RG, we can therefore choose $m=2n+1$: each new elementary translation acts on the constraint module just as the corresponding original translation does. This is the condition used in Lemma~\ref{lem:free-plane-foliation} to split off toric-code layers while retaining a rescaled copy of the original model. Appendix~\ref{appendix:fcc-decomp} makes a separate choice, restructuring the original model by $2n$, so that all coarse translations act trivially on the constraint module. After extracting layer summands, the remaining constraint map then factors through evaluation of the coarse translations at $1$ and is represented by a finite matrix over $\Z_n$, which the appendix decomposes.

\begin{proposition}
\label{prop:fcc-4xc}
The four-color cube model in the simple-cubic presentation above is a foliated RG fixed point. Its restructuring by $2n+1$ splits off $8n$ copies of a periodic stack of decoupled $\Z_n$ toric-code layers in each Cartesian orientation and $2n$ copies in each $(111)$ orientation.
Moreover, the code $i_{2n}^*C_{\rm FCC}$ obtained by restructuring by $2n$ satisfies:
\begin{itemize}
\item At odd fusion order, it is in the same foliated phase as a stack of ten four-planar X-cube models.
\item At fusion order $n=2$, it is in the same foliated phase as two seven-planar X-cube codes defined by the constraint maps in Appendix~\ref{appendix:fcc-decomp} and two copies of a new seven-planar CSS code $\operatorname{7PT}$.
\end{itemize}
\end{proposition}
\begin{proof}
The ranks and translation action just described satisfy Theorem~\ref{thm:foliated} with $m=2n+1$, giving the fixed-point claim and its multiplicities. Propositions~\ref{prop:fcc-decomp-odd} and~\ref{prop:fcc-decomp-two} give stable circuit decompositions of $i_{2n}^*C_{\rm FCC}$. Their additional factors are toric-code layer stacks, so these decompositions imply the stated foliated phase equivalences for that restructured code.
\end{proof}

The odd-order result proves the decomposition after restructuring predicted in Ref.~\cite{Wickenden_2025_PRB}.
The ten four-planar X-cube models occur in five pairs with different sets of plane orientations.
The new seven-planar code admits a CSS code presentation with 17 qubits and
17 stabilizer generators per unit cell.
Appendix~\ref{appendix:fcc-decomp} specifies the two dual sector modules of this code and computes its weighted quotient superselection sectors. It also states the precise algebraic definition of the seven-planar X-cube factors.


\section{Braided fusion complexes and hyperbolic theories}
\label{sec:fusion-theories-hyperbolics}

In this section, we develop the connection between CSS codes and untwisted generalized gauge theories in terms of the theory of braided fusion complexes (BFCs). In Section~\ref{sec:fh-braided}, we recall the BFC definitions using the expanded class of tame complexes of Definition~\ref{def:fh-tame}, and show that this enlargement leaves braided fusion theories unchanged. We then introduce hyperbolic BFCs in Section~\ref{sec:fh-hyperbolic}. The hyperbolic construction should be thought of as gauging a symmetry: it takes as input a proper UQF fusion complex $F$ describing the charged excitations of a trivial paramagnet and produces a canonical BFC $\mathbb H(F)$ that encodes the fusion and braiding of the resulting gauge theory. The BFC $\mathbb H(F)$ is nondegenerate if and only if $F$ is complete.
Moreover, $\mathbb H (F)$ describes the fusion and braiding of any CSS code whose $X$-sector fusion theory is $[F]$. We justify this in Appendix~\ref{appendix:css-fusion-complexes} by showing that $\mathbb H (F)$ is equivalent to a uniformly quasi-free generalization of the Pauli BFC constructed directly from a Pauli code in Ref.~\cite{Shirley_2026_BFC}.

Next, in Section~\ref{sec:fh-untwisted}, we define untwisted BFCs based on the physical properties of untwisted gauge theories and show that those whose braiding is a quasi-isomorphism are equivalent to hyperbolic BFCs, with an equivalence that preserves the distinction between charge and flux excitations. Intuitively, the results of this section tell us that there are no essential distinctions among CSS codes, hyperbolic BFCs, and untwisted BFCs.

\subsection{Braided fusion complexes}
\label{sec:fh-braided}

We give the definition of tame BFC following Ref.~\cite{Shirley_2026_BFC}, with the modification that we allow the larger class of tame complexes from Definition~\ref{def:fh-tame}. We recall that in this paper a complex is tame if it is $\Z$-tame or uniformly quasi-free (UQF). Proposition~\ref{prop:fh-tame-bfc-comparison} shows that this change of representatives does not affect braided fusion theories (BFTs), which are the equivalence classes of BFCs conjectured to provide the universal fusion and statistics data of a gapped abelian phase.
\begin{defn}
\label{def:fh-bfc}
A tame \textbf{braided fusion complex} (BFC) is a tame fusion complex
$F$ with an antisymmetric chain map $\lambda:F\to D(F)$ called the \textbf{braiding}, where antisymmetry is the condition
\begin{equation}
 \lambda=-D(\lambda)\can_F.
 \label{eq:fh-antisymmetry}
\end{equation}
Its degree-zero component must also be \textbf{constant-alternating}:
the constant coefficient of $\lambda_0(x)(\overline x)$ vanishes for
every $x\in F_0$.
The BFC is \textbf{nondegenerate} if $H_0(F)=0$ and $\lambda$ is a
quasi-isomorphism. We say a BFC is $\Z$-tame, $\Z_n$-tame or UQF when its underlying fusion complex satisfies the same property.
\end{defn}

At odd fusion order, \cite{Shirley_2026_BFC} also gives a derived definition of BFC that does not require the underlying fusion complex to be tame. However, a general derived formulation of BFCs and BFC equivalence that encompasses even fusion order is not currently available; this is connected to well-known difficulties in the abstract theory of quadratic forms. In this paper, all BFCs are assumed to be tame in the expanded sense of Definition~\ref{def:fh-tame}.

\begin{defn}
\label{def:fh-bfc-equivalence}
A \textbf{quasi-isometry} from $(F,\lambda)$ to $(G,\mu)$ is a
quasi-isomorphism $f:F\to G$ with $D(f)\mu f=\lambda$.
A \textbf{homotopy quasi-isometry} instead requires this equality up
to an antisymmetric chain homotopy, with the conventions of
Ref.~\cite[Appendix~G]{Shirley_2026_BFC}.
Two BFCs are \textbf{equivalent} if they are connected by a zigzag of
homotopy quasi-isometries through tame BFCs. An equivalence class is a
\textbf{braided fusion theory} (BFT).
\end{defn}

\begin{proposition}[BFTs are independent of the convention for tame complexes]
\label{prop:fh-tame-bfc-comparison}
Every tame BFC admits a quasi-isometry from a $\Z$-tame BFC. Two BFCs whose underlying complexes are $\Z$-tame or $\Z_n$-tame are equivalent under Definition~\ref{def:fh-bfc-equivalence} if and only if they are equivalent using only the tame representatives allowed in Ref.~\cite{Shirley_2026_BFC}. There is thus a canonical bijection between the original and present sets of BFTs, and this correspondence preserves nondegeneracy.
\end{proposition}

The proof is given in Appendix~\ref{app:tame-bfc-comparison}. It replaces both objects and the arrows of an equivalence by bounded finite-free models while retaining the braidings and their antisymmetric homotopies.

\subsection{Hyperbolic BFCs}
\label{sec:fh-hyperbolic}

Here we introduce the notion of hyperbolic BFCs. The terminology comes from the
theory of bilinear forms on vector spaces
(or modules). The standard hyperbolic construction
pairs a vector space with its dual: on $V\oplus V^*$, there is a natural symmetric form
given by $b((v,\alpha),(w,\beta))=\beta(v)+\alpha(w)$.
Thus the form vanishes within either summand, while
the two summands pair through evaluation. In general, a symmetric form on a vector space $V$ is additional data; that is, vector spaces do not come along with forms defined on them. However, the above form on $V \oplus V^*$ is canonical; the only data needed to specify it is that of $V$.  There is
an analogous antisymmetric construction, with a minus
sign between the two terms. The hyperbolic BFC defined
below applies this same idea to a fusion complex and
its dual.

\begin{defn}
\label{def:fh-hyperbolic}
For a proper UQF fusion complex $A$, its
\textbf{hyperbolic BFC} is
\begin{equation}
 \mathbb H(A)=\left(A\oplus D(A),\lambda_{\mathbb H(A)}\right),
 \qquad
 \lambda_{\mathbb H(A)}=
 \begin{pmatrix}0&\id_{D(A)}\\-\can_A&0\end{pmatrix}.
 \label{eq:fh-hyperbolic}
\end{equation}
We refer to the summands $A$ and $D(A)$ as the distinguished \textbf{charge sector} and \textbf{flux sector} of $\mathbb H(A)$, respectively. The \textbf{hyperbolic functor}, on the groupoid of
chain isomorphisms of such complexes, sends
$f:A\xrightarrow{\cong}A'$ to the isometry
$f\oplus D(f^{-1}):\mathbb H(A)\to\mathbb H(A')$.
\end{defn}
As discussed above, we interpret the hyperbolic construction physically as gauging a symmetry. The input fusion complex $A$ describes the excitations carrying symmetry charge in a trivial paramagnet, while $\mathbb H (A)$ describes fusion and statistics in the corresponding gauged theory. Upon gauging, symmetry charges become gauge charges, with their fusion and mobility still described by $A$, while $D(A)$ encodes the fusion and mobility of gauge fluxes. The vanishing diagonal blocks of $\lambda_{\mathbb H (A)}$ reflect trivial charge-charge and flux-flux braiding, while the off-diagonal blocks express the canonical mutual statistics between charges and fluxes. In particular, the fusion complex $A$ alone determines the BFC $\mathbb H (A)$. This matches the physical expectation that gauging a trivial paramagnet requires only specifying the symmetry to be gauged.

In Definition~\ref{def:fh-hyperbolic}, $D(A)$ is also UQF, so $\mathbb H(A)$ is UQF, and $\can_A$ is a chain
isomorphism. These properties are the reason we require $A$ to be UQF in the definition.
The braiding in Eq.~\eqref{eq:fh-hyperbolic} is antisymmetric
and constant-alternating: on a degree-zero element $(x,z)$ the
braiding is $z(\overline x)-\overline{z(\overline x)}$, which has vanishing
constant coefficient. Thus $\mathbb{H}(A)$ is indeed a BFC; its braiding is a chain isomorphism and it is
nondegenerate exactly when $A$ is complete.  Corollary~\ref{cor:fh-hyperbolic-theory} shows that $\mathbb H(A)$, or more precisely its sector-equivalence class as defined below, only depends on the input fusion theory $[A]$.

The Pauli BFC $(F^{(n)}(C),\lambda)$ of Definition~\ref{def:pauli-resolution-bfc} extends the microscopic construction of Ref.~\cite{Shirley_2026_BFC} (Remark~\ref{rmk:pcf-resolution-comparison}). Its degree-zero braiding $\lambda_0=-\Omega$ records the commutators of Pauli movers. For a CSS code, the splitting $F^{(n)}(C)=F_X^{(n)}(C)\oplus F_Z^{(n)}(C)$ of Eq.~\eqref{eq:pcf-onsite-sector-splitting} exhibits two sectors on which $\lambda$ vanishes separately. The pairing between them identifies the $Z$-sector with the dual of the $X$-sector.
With the microscopic interpretation and sign convention explained in Remark~\ref{rmk:pcf-resolution-comparison}, the following isometry therefore identifies the hyperbolic BFC with the physical fusion and braiding of the CSS code, preserving its distinguished excitation sectors.

\begin{proposition}
\label{prop:fh-css-hyperbolic}
Let $C=(P,\Omega,L_X\oplus L_Z)$ be a CSS code, and let $n\geq2$ annihilate $P$. The Pauli BFC $(F^{(n)}(C),\lambda)$ is isometric to $\mathbb H(F_X^{(n)}(C))$, with the $X$- and $Z$-excitation sectors mapped to the charge and flux sectors, respectively.
\end{proposition}

Appendix~\ref{appendix:css-fusion-complexes} gives the isometry explicitly. By Corollary~\ref{cor:fh-hyperbolic-theory}, the Pauli BFC of $C$ is therefore sector-equivalent to $\mathbb H(A)$ for any UQF representative $A$ of its $X$-sector fusion theory.

\subsection{Untwisted BFCs}
\label{sec:fh-untwisted}

While we argued the hyperbolic construction corresponds to gauging a symmetry, it is rather formal in nature. To aid our understanding, here we define untwisted BFCs based on our physical expectations for untwisted gauge theories. Namely, we assume that the fusion theory decomposes into charges and fluxes, with charge-charge and flux-flux braiding both trivial. We then show that untwisted BFCs whose braiding is a quasi-isomorphism are equivalent to hyperbolic BFCs, under a notion of sector-preserving equivalence that distinguishes the charge and flux sectors.

\begin{defn}
\label{def:fh-untwisted}
An \textbf{untwisted BFC with distinguished sectors} is a tame BFC $(F,\lambda)$ with an ordered direct-sum decomposition $F=F_Q\oplus F_\Phi$ into tame fusion complexes such that the two diagonal blocks of $\lambda$ vanish. We call the summands the \textbf{charge sector} and \textbf{flux sector}, respectively. A \textbf{sector equivalence} is a zigzag of sector-preserving homotopy quasi-isometries through such untwisted BFCs with distinguished sectors. Each map preserves the charge and flux labels; it induces a quasi-isomorphism on each sector.
\end{defn}

Appendix~\ref{app:tame-bfc-comparison} proves the following corollary of Proposition~\ref{prop:fh-tame-bfc-comparison} by performing its replacement and comparison constructions separately in each sector. The point of this result is to establish that expanding the class of tame complexes does not affect the notion of sector equivalence.

\begin{corollary}
\label{cor:fh-tame-sector-comparison}
Every untwisted BFC with distinguished sectors admits a strict sector-preserving quasi-isometry from an untwisted BFC whose two sectors are $\Z$-tame. Two untwisted BFCs with distinguished sectors whose underlying complexes and sectors are $\Z$-tame or $\Z_n$-tame are sector-equivalent under Definition~\ref{def:fh-untwisted} if and only if they are sector-equivalent using only zigzags through BFCs whose underlying complexes and sectors belong to the original tame class of Ref.~\cite{Shirley_2026_BFC}.
\end{corollary}

\begin{remark}
\label{rem:fh-untwisted-braiding}
    Let $(F_Q\oplus F_\Phi,\lambda)$ be an untwisted BFC with distinguished sectors with braiding
    \begin{equation}
        \lambda=
        \begin{pmatrix}0&\eta\\\mu&0\end{pmatrix},
        \qquad \eta:F_\Phi\longrightarrow D(F_Q).
    \end{equation}
    Antisymmetry requires $\mu=-D(\eta)\can_{F_Q}$, so the braiding is determined entirely by the off-diagonal map $\eta$. If $\lambda$ is a quasi-isomorphism, then so is $\eta$. Since $F_Q$ is tame, Lemma~\ref{lem:tame-naive-derived} gives $F_\Phi\simeq D(F_Q)\simeq\mathbb D(F_Q)$, and hence $F_Q$ is proper. Under this same quasi-isomorphism hypothesis on $\lambda$, the BFC is nondegenerate if and only if $F_Q$ is complete.
\end{remark}

\begin{theorem}[Untwisted--hyperbolic correspondence]
\label{thm:fh-untwisted-hyperbolic}
The assignment $(F_Q\oplus F_\Phi,\lambda)\mapsto[F_Q]$ to the charge-sector fusion theory gives a bijection between sector-equivalence classes of tame untwisted BFCs with distinguished sectors whose braiding is a quasi-isomorphism, and proper fusion theories. Every such untwisted BFC is sector-equivalent to a hyperbolic BFC $\mathbb H (A)$, where $A$ is a UQF representative of $[F_Q]$. Restricting to nondegenerate BFCs gives a bijection with complete fusion theories.

\end{theorem}

The distinguished sectors are essential for this result. Forgetting their labels
forgets which sector supplied the input fusion theory for $\mathbb H (A)$.
The proof is given in Appendix~\ref{app:untwisted-hyperbolic-proof}.

\begin{example}[X-cube and Z-cube]
\label{ex:fh-xcube-zcube}
Let $C$ be the qubit X-cube code and let $C'$ be the Z-cube code obtained by exchanging its $X$- and $Z$-type stabilizers. Applying a Hadamard gate to every qubit gives a translation-invariant depth-one Clifford circuit from $C$ to $C'$. This circuit exchanges their excitation sectors, so $[F_X(C')]=[F_Z(C)]$ and $[F_Z(C')]=[F_X(C)]$. The fracton and lineon fusion modules are not isomorphic: their quotient superselection sector groups (obtained by quotienting out planons) \cite{Shirley_2019} are $\Z_2$ and $\Z_2^2$, respectively, as shown in the proof of Ref.~\cite[Proposition~7.25]{Shirley_2026_BFC}. Thus $C$ and $C'$ are not CSS-equivalent by Theorem~\ref{thm:css-classification}, even though they lie in the same gapped phase.

The sector exchange preserves the total fusion theory, and the on-site Clifford circuit preserves the Pauli commutator pairing, identifying the associated BFCs with their sectors exchanged. Hence the BFCs are equivalent after forgetting the distinguished sectors, but are not sector-equivalent.
\end{example}

\begin{corollary}
\label{cor:fh-hyperbolic-theory}
For a proper UQF fusion complex $A$, the sector-equivalence class of $\mathbb H(A)$ depends only on the proper fusion theory $[A]$.
\end{corollary}

\section{Discussion}
\label{sec:discussion}

Our characterization assigns to each translation-invariant CSS code its
$X$-sector fusion theory and gives a bijection between CSS-equivalence classes
and proper fusion theories. Lagrangian CSS codes correspond precisely to complete
fusion theories. More strongly, every prescribed derived isomorphism of the $X$-sector fusion complexes is induced by a sequence of CSS-equivalence moves (Theorem~\ref{thm:prescribed-css-isomorphisms}); in particular, every derived automorphism lifts to a CSS self-equivalence. This characterization applies in arbitrary spatial dimension and on arbitrary qudits. Viewed as untwisted generalized gauge theories, CSS codes are thus determined by the fusion and mobility of their gauge charges, including extended charges such as loops and membranes. The fusion theory retains both the action of translations and extension data relating charges of different dimensions. Classifying these algebraic objects remains a substantial problem, but the characterization provides a way to approach it independently of a particular microscopic realization.

One motivation for this work is to clarify the physical meaning of quasi-isomorphism of fusion complexes and equivalence of braided fusion complexes. Conjecture~1.1 of Ref.~\cite{Shirley_2026_BFC} proposes that nondegenerate BFTs are physically realizable and that the BFT describing a phase is a phase invariant. Our results establish realizability for every nondegenerate untwisted BFT: Theorem~\ref{thm:fh-untwisted-hyperbolic} identifies it with a hyperbolic BFC built from a complete fusion theory, which Theorem~\ref{thm:css-classification} realizes by a Lagrangian CSS code. They also establish a physical sufficiency result with distinguished sectors retained. Equivalent $X$-sector fusion theories, or equivalently sector-equivalent untwisted BFCs associated to the codes, yield CSS equivalence and hence stable physical circuit equivalence. For Lagrangian codes, the two models therefore lie in the same gapped phase.

Retaining the sectors is essential to this characterization. The qubit X-cube model and the ``Z-cube'' model obtained by exchanging its $X$ and $Z$ stabilizers are related by a translation-invariant depth-one circuit of on-site Hadamard gates. Nevertheless, their $X$-sector fusion theories differ, since this operation exchanges the nonisomorphic fracton and lineon sectors. Their total fusion theories and BFTs remain equivalent, as explained in Example~\ref{ex:fh-xcube-zcube}. Thus CSS equivalence distinguishes codes within a single physical phase. Our results do not establish invariance of the BFT under arbitrary phase equivalences, nor do they settle whether BFC equivalence without distinguished sectors suffices for phase equivalence between CSS codes. More generally, Ref.~\cite{Shirley_2026_BFC} explicitly allows distinct phases to share a BFT, since excitation data need not detect all invertible-phase information.

Our applications illustrate how this characterization translates algebraic structure into physical conclusions. For fully mobile Lagrangian CSS codes, the extension data trivializes after suitable coarse-graining, yielding a decomposition into stacks of higher-form toric codes even at composite qudit dimension. For a pointlike $X$-sector, the fusion theory is determined by its module of point-excitation types, so module isomorphisms suffice to establish CSS equivalence. We use this simplification to prove circuit equivalence between two realizations of the four-planar X-cube model, establish foliated RG results, and obtain fusion-order-dependent decompositions of the FCC model after the stated lattice restructuring. These examples show how excitation data can reveal physical equivalences that are difficult to find directly from stabilizer Hamiltonians.

Given a homotopy equivalence of proper $\Z_n$-tame fusion complexes, Theorem~\ref{thm:circuit-equiv} constructs a finite-depth Clifford circuit after product-state stabilization. Song's $\Z_4$ cluster chain (Example~\ref{ex:css-cluster-motivation}) shows that realizing a prescribed derived isomorphism by CSS moves requires qudit-dimension padding in general.
We do not provide a general algorithm for finding the CSS-equivalence moves realizing a given derived isomorphism. The subtle step in extracting a circuit from the general proof is to make explicit the homotopy equivalence that Buchweitz's theorem gives between the acyclic quotient and its iterated cone model (Proposition~\ref{prop:homotopy-acyclic}). The remaining lifts and homotopies require only solving systems of linear equations over the relevant Laurent rings. In a related setting, Li and Song~\cite{Li_Song_2026} explicitly construct constant-depth circuits implementing anyon permutations in untwisted quantum doubles of finite groups, including nonabelian groups. Finding explicit gate sequences for the examples studied here, and determining how to control their depth and ancillary resources, are natural next steps.

Beyond CSS codes, a natural next setting is twisted generalized gauge theories, described algebraically by metabolic BFCs. Concrete Pauli realizations of twisted higher-form gauge theories include the $(4+1)$-dimensional twisted two-form gauge theories constructed by Feng \emph{et al.}~\cite{Feng_2026_TQFT}. An extension beyond CSS codes must distinguish circuit equivalence from equivalence under quantum cellular automata (QCAs). Already in three dimensions, the three-fermion Walker--Wang Pauli code has trivial bulk braided fusion theory but a nontrivial obstruction to stable Clifford-circuit trivialization~\cite{Sun_2026_CliffordQCA}. Its stabilizers can instead be trivialized by a Clifford QCA~\cite{Haah_2022}. Can a comparison of fusion theories, supplemented by the appropriate twisting and braiding data, be lifted to a stable QCA equivalence? What additional data or conditions permit such an equivalence to be implemented by a finite-depth circuit? Geiko and Shuklin classify invertible stabilizer codes with local operator alphabets more general than Pauli operators, modulo condensation and stabilization with simple codes~\cite{Geiko_Shuklin_2026}. Their equivalence relation differs from the circuit equivalence considered here.

Finally, the gauge-theory perspective brings us back to the question raised in the introduction: what is the underlying generalized symmetry whose charges are described by a fusion theory? For an ordinary finite abelian group $G$, the representation theory $\operatorname{Rep}(G)$ describes its charges. Our characterization supplies an analogue of this charge theory for CSS codes, while leaving open what should take the place of $G$ itself. A description of this symmetry and its gauging would give a more direct physical interpretation of the fusion theory, including the relations between charges of different dimensions.

\emph{AI disclosure:} 
The authors worked extensively with AI agents, including ChatGPT, Claude and Gemini, throughout this project. The agents helped write and revise the manuscript and supplied some key mathematical ideas (see below). The authors made editorial decisions at every level, from the organization of the paper to the wording of individual propositions. All portions of the text have at a minimum been verified, edited and understood by the human authors, who take responsibility for the content of the paper. Disentangling the contributions of human authors and AI agents can be challenging for work done in this manner, just as it can be challenging to distinguish the contributions of different human authors. Nonetheless, we briefly discuss the relative contributions of human authors and AI agents for a few key ideas and results. The authors conceived the idea that CSS codes should be described entirely by their fusion theories, the proof that homotopy equivalence can be realized by a quantum circuit in Theorem~\ref{thm:circuit-equiv}, and the proof that elementary acyclic extensions can be realized by padding in Lemma~\ref{lem:acyclic-extension}. The definition of CSS equivalence was a human-AI collaboration.
 AI agents formulated the intrinsic cone construction of the code fusion complex in Definition~\ref{def:pcf-code-cone} from a resolution-splicing construction proposed by the authors. They also recognized the important role of acyclic extensions in CSS equivalence and developed the reduction of general acyclic complexes to finite iterated cones of periodic complexes.
Combining this reduction with the authors' elementary padding construction yielded the general acyclic-extension theorem (Theorem~\ref{thm:css-acyclic-extensions}) through human-AI collaboration. The authors conceived the fully mobile decomposition in Theorem~\ref{thm:fully-mobile-css} and developed most of its proof, including the extension of the Artin--Rees derived-category argument to arbitrary ideals. AI agents had supplied the original argument for $n$-power-torsion modules and identified the standard splitting result for bounded complexes of finitely generated abelian groups. The authors also identified the foliated renormalization-group consequences in Theorem~\ref{thm:foliated}, while AI agents helped find the FCC decompositions.

 \acknowledgments{We are grateful to Arpit Dua and Bowen Yang for collaborations on related work.
 Work of EW, NW and MH is supported by the UQM Simons Collaboration (Simons Foundation grant no. 651440).  The work of WS is supported by U.S. Department of Energy Grant 5-29073, and the Simons Collaboration on Ultra-Quantum Matter (UQM) (Simons Foundation grant no. 651444).    Work of AB is supported by a Travel Support for Mathematicians grant from Simons Foundation International (SFI). This work benefited from meetings of the UQM Simons Collaboration (Simons Foundation grant no. 618615).}

\bibliographystyle{unsrt}
\bibliography{css-code-classification-v3}

\appendix


\section {Derived methods}
\label{appendix:derived-methods}

We first justify the naive-to-derived duality comparison for the enlarged class of tame complexes used in this paper and use it to prove CSS sector duality (Theorem~\ref{thm:pcf-css-decomposition}). We then compare the concrete code fusion complexes with their intrinsic derived constructions and show that every morphism of fusion complexes in $\mathrm D(R)$ admits a roof over a common coefficient ring $R_N$. Next we show that padding induces $R_N$-linear quasi-isomorphisms on code fusion complexes and their CSS sectors. Finally, we give normal forms up to homotopy for acyclic complexes of finitely generated projectives over $R_{p^k}$.

\subsection{Duality for tame complexes}
\label{app:tame-duality}

\begin{lemma}
\label{lem:tame-naive-derived}
Let $F$ be a tame complex in the sense of Definition~\ref{def:fh-tame}, without any additional homology or boundedness hypothesis. The natural map $\chi_*:D(F)\to D_I(F)$ induced by Eq.~\eqref{eq:fh-injective-model} is a quasi-isomorphism. Consequently, if $f:F\to G$ is a quasi-isomorphism between tame complexes, then $D(f):D(G)\to D(F)$ is a quasi-isomorphism.
\end{lemma}

\begin{proof}
Put $T=\RQZ$ and fix $j>0$. If $F$ is $\Z$-tame, then $\Ext_R^j(\overline{F_i},T)=0$ for every $i$ since its terms are free. If $F$ is UQF over $R_n$, the finite-coefficient comparison~\cite[Lemma~F.6(c)]{Shirley_2026_BFC} identifies this group with $\Ext_{R_n}^j(\overline{F_i},R_n)$, which vanishes by Ref.~\cite[Lemma~20]{Ruba_2024} since $\overline{F_i}$ is quasi-free and $R_n$ is free over $\Z_n$. Since $T$ has finite injective dimension, Ref.~\cite[Theorem~B.25]{Shirley_2026_BFC} now gives the quasi-isomorphism $\chi_*:D(F)\to D_I(F)$ in both cases.

Naturality of postcomposition with $\chi$ gives $\chi_{*F}D(f)=D_I(f)\chi_{*G}$. The two comparison maps and $D_I(f)$ are quasi-isomorphisms, so $D(f)$ is one as well.
\end{proof}

\begin{remark}
\label{rem:tame-duality-coefficients}
If $n$ annihilates $F$ and $G$ degreewise, it also annihilates the terms of their duals, so the quasi-isomorphisms of Lemma~\ref{lem:tame-naive-derived} are $R_n$-linear.
\end{remark}

\subsection{CSS sector duality}
\label{app:css-sector-duality}

\begin{proof}[Proof of Theorem~\ref{thm:pcf-css-decomposition}]
Regrouping the terms of the cone of $j_C^I$ gives the direct sum in Eq.~\eqref{eq:pcf-css-decomposition} as an actual chain isomorphism. Each summand therefore has
finitely generated torsion homology in degrees $[-d,0]$.
Independence of the injective model follows as in
Proposition~\ref{prop:pcf-homology}.

We prove duality directly from the defining maps. Write
$q_Z:P_Z\to P_Z/L_Z$ for the quotient and $i_X:L_X\to P_X$ for the
inclusion. In the derived category put
\begin{equation}
 b=\mathbb D(j_X^I)\can_{P_Z/L_Z}^I:
 P_Z/L_Z\longrightarrow\mathbb D(L_X).
 \label{eq:pcf-sector-fiber-map}
\end{equation}
The map $b$ is represented by the module pairing
$\beta:P_Z/L_Z\to D(L_X)$ followed by $\chi_*$, where
\begin{equation}
 \beta(z+L_Z)(\overline x)=\overline{\Omega(z,x)}=-\Omega(x,z).
\end{equation}
Here antisymmetry of $\Omega$ gives the second expression. Isotropy of $L$ makes the expression independent of the representative $z$. Moreover,
\begin{equation}
      \beta = D(j_X)\can_{P_Z/L_Z}.
\end{equation}
$P_Z$ is naturally identified with $D(P_X)$ via the map
$h(z)(\overline x)=-\Omega(x,z)$.
Since $P_X$ is quasi-free, Lemma~\ref{lem:tame-naive-derived} applied to $P_X[0]$ gives a quasi-isomorphism $\chi_*:D(P_X)\to D_I(P_X)$.
Since each term of $I$ is injective, applying $D_I$ to
$0\to L_X\to P_X\to P_X/L_X\to0$ gives the bottom row of the
following morphism of short exact sequences of complexes:
\begin{equation}
\begin{tikzcd}[ampersand replacement=\&]
 0 \arrow[r] \& L_Z \arrow[r,"i_Z"] \arrow[d,"-j_Z^I"'] \&
 P_Z \arrow[r,"q_Z"] \arrow[d,"\chi_*h","\simeq"'] \&
 P_Z/L_Z \arrow[r] \arrow[d,"b"] \& 0 \\
 0 \arrow[r] \& D_I(P_X/L_X) \arrow[r,"D_I(q_X)"'] \&
 D_I(P_X) \arrow[r,"D_I(i_X)"'] \&
 D_I(L_X) \arrow[r] \& 0.
\end{tikzcd}
 \label{eq:pcf-sector-triangles}
\end{equation}
Indeed, the first square is the identity
$D(q_X)(-j_Z)=h i_Z$, and the second is
$\beta q_Z=D(i_X)h$ before passage to derived duality.
Taking mapping cones of the vertical maps
gives the exact triangle
\begin{equation}
 \cone(-j_Z^I)\longrightarrow\cone(\chi_*h)
 \longrightarrow\cone(b) \longrightarrow  \cone(-j_Z^I)[1].
 \label{eq:pcf-sector-cone-ses}
\end{equation}
The middle term is acyclic, since $h$ is an isomorphism and
$\chi_*:D(P_X)\to D_I(P_X)$ is a quasi-isomorphism; thus $\cone(-j_Z^I)\simeq\cone(b)[-1]$. The
left-hand side is isomorphic to $F_X(C)$ up to a minus sign. For the right-hand side we have
\begin{equation}
      \cone(b)[-1]=\cone(\mathbb D(j_X^I)\can_{P_Z/L_Z}^I)[-1]\simeq \cone(\mathbb D(j_X^I))[-1]\simeq \mathbb{D}(\cone(j_X^I)),
\end{equation}
where the first quasi-isomorphism comes from the fact that $\can$ is a quasi-isomorphism.
For the last isomorphism, dualizing the cone triangle of $j_X^I$ and rotating it identifies
$\mathbb D(\cone(j_X^I))[1]$ as a cone of $\mathbb D(j_X^I)$.
Thus $F_X(C)\simeq\mathbb D(F_Z(C))$; applying derived duality and biduality gives $F_Z(C)\simeq\mathbb D(F_X(C))$.

Both sectors have nonpositive homology, so sector duality
and biduality imply that both are proper. Moreover,
\begin{equation}
 H_0(F_X)\oplus H_0(F_Z)=H_0(F(C))=L^\perp/L.
\end{equation}
Completeness of either sector is the vanishing of both summands,
which is exactly the Lagrangian condition.
\end{proof}

\subsection{Comparison of fusion complexes}
\label{app:pcf-onsite-cones}

We extend Definition~\ref{def:free-resolution-fusion-complexes} to allow quasi-free tails and record the chosen tails in the notation.

\begin{defn}
\label{def:pcf-onsite-complex}
Let $C=(P,\Omega,L)$ be a projective Pauli code, let $n\geq2$ annihilate $P$, and choose a
degreewise finitely generated {quasi-free} resolution $\epsilon:A\to L[0]$ over $R_n$, for example a
free resolution, concentrated in nonnegative degrees. Write $i:L\hookrightarrow P$ for the inclusion, put $a=i\epsilon_0$.
The \textbf{UQF code fusion complex} of $C$ of coefficient order $n$ with tail $A$ is
\begin{equation}
 F^{(n)}(C;A)=
 \cdots\to A_1\to A_0\xrightarrow{a}P
 \xrightarrow{-a^*\Omega}A_0^*
 \xrightarrow{(d_1^A)^*}A_1^*\to\cdots,
\end{equation}
where $d_{-i}=(-1)^{i+1}(d_i^A)^*$ for $i\geq1$. Its degree-zero term is $P$, and its other terms are finitely generated quasi-free $R_n$-modules. 
\end{defn}
\begin{remark}
\label{rmk:pcf-onsite-cone}
Note that $ F^{(n)}(C;A)$ is a chain complex since $L\subset L^\perp$. A different construction of  $ F^{(n)}(C;A)$ can be obtained as follows.
Form the complex
\begin{equation}
 B=\cdots\to A_2\to A_1\to A_0\xrightarrow{a}P\to0,
\end{equation}
with $P$ in degree zero. The quotient map gives a uniformly quasi-free resolution
$\pi:B\to(P/L)[0]$. Define $r:B\to D(A)$ by letting its only possibly nonzero component be given by $r_0=a^*\Omega$.
Isotropy of $L$ and the identity $\epsilon_0 d_1^A=0$ make $r$ a chain map. Then
\begin{equation}
 {F^{(n)}(C;A)}=\cone(B\xrightarrow{r}D(A))[-1].
 \label{eq:pcf-onsite-complex}
\end{equation}
\end{remark}

\begin{proposition}
\label{prop:full-resolution-independence}
	Let $C=(P,\Omega,L)$ be a projective Pauli code, and let $n\geq2$ annihilate $P$.
	\begin{enumerate}
		\item[(a)] If $A$ and $A'$ are free resolutions of $L$ over $R_n$, then $F^{(n)}(C;A)$ and $F^{(n)}(C;A')$ are chain homotopy equivalent over $R_n$.
		\item[(b)] If $A\to L[0]$ is a uniformly quasi-free resolution over $R_n$, then $F^{(n)}(C;A)\cong F(C)$ in $\mathrm D(R_n)$, where $F(C)$ is the code fusion complex of Definition~\ref{def:pcf-code-cone}. In particular, the isomorphism class of $F^{(n)}(C;A)$ in $\mathrm D(R_n)$ does not depend on $A$.
	\end{enumerate}
\end{proposition}

\begin{proof}
	We use the description $F^{(n)}(C;A)=\cone(r_A)[-1]$ of Remark~\ref{rmk:pcf-onsite-cone}, writing $B(A)$ and $r_A:B(A)\to D(A)$ for the complex and chain map constructed there.
	For two free resolutions $\epsilon:A\to L[0]$ and $\epsilon':A'\to L[0]$, put $a'=i\epsilon'_0$ and choose comparison maps $f:A\to A'$ and $g:A'\to A$ lifting $\id_L$. They are mutually inverse homotopy equivalences.
	Extend $f$ by $\id_P$ to $\widetilde f:B(A)\to B(A')$, and $g$ by $\id_P$ to $\widetilde g:B(A')\to B(A)$. These are chain maps because $a'f_0=i\epsilon'_0f_0=i\epsilon_0=a$ and, in the same way, $ag_0=a'$. A homotopy between $gf$ and $\id_A$ extends by zero on $P$ to a homotopy between $\widetilde g\widetilde f$ and $\id_{B(A)}$, and similarly for $\widetilde f\widetilde g$, so $\widetilde f$ is a homotopy equivalence.
	Since $\widetilde f_0=\id_P$, in degree zero we have
	\[
		(D(g)r_A)_0=g_0^*a^*\Omega=(a g_0)^*\Omega=(a')^*\Omega=(r_{A'}\widetilde f)_0.
	\]
	Both composites vanish in every other degree, so $D(g)r_A=r_{A'}\widetilde f$ as chain maps.
	The homotopy equivalences $\widetilde f$ and $D(g)$ thus induce a homotopy equivalence of the shifted cones.

Now let $A$ be any uniformly quasi-free resolution of $L$ over $R_n$. Use the notation of Definition~\ref{def:pcf-onsite-complex} and Remark~\ref{rmk:pcf-onsite-cone}, and put $Q=P/L$ and $u=D(\pi)j_C\epsilon:A\to D(B)$. Its only possibly nonzero component is $u_0=\Omega a$. Comparing the differentials of Definition~\ref{def:pcf-onsite-complex} with those of $\cone(u)$, the map
\begin{equation}
 \Psi:F^{(n)}(C;A)\longrightarrow\cone(u),\qquad
 \Psi_i=
 \begin{cases}
  (-1)^{i-1}\id,&i>0,\\
  \Omega,&i=0,\\
  \id,&i<0
 \end{cases}
\end{equation}
is a chain isomorphism. Since $B$ is UQF, $\chi_*$ is a quasi-isomorphism by Lemma~\ref{lem:tame-naive-derived}, and $D_I(\pi)$ is one by $K$-injectivity of $I$. By Remark~\ref{rem:tame-duality-coefficients} both maps are $R_n$-linear, giving the zigzag
\begin{equation}
 D(B)\xrightarrow{\chi_*}D_I(B)
 \xleftarrow{D_I(\pi)}D_I(Q).
\end{equation}
Naturality gives $\chi_*u=D_I(\pi)j_C^I\epsilon$, so the left square below commutes and extends to a map of distinguished triangles in $\mathrm D(R_n)$:
\begin{equation}
\begin{tikzcd}[ampersand replacement=\&,column sep=2.7em,row sep=2.6em]
 A \ar[r,"u"] \ar[d,"\epsilon"'] \& D(B) \ar[r] \ar[d,"{D_I(\pi)^{-1}\chi_*}"']
 \& \cone(u) \ar[r] \ar[d,"\cong"] \& {A[1]} \ar[d,"{\epsilon[1]}"] \\
 {L[0]} \ar[r,"j_C^I"'] \& D_I(Q) \ar[r] \& F(C) \ar[r] \& {L[1].}
\end{tikzcd}
\end{equation}
The first two vertical maps are isomorphisms, so the induced map on cones is an isomorphism. Composing with $\Psi$ gives $F^{(n)}(C;A)\cong F(C)$ in $\mathrm D(R_n)$.
\end{proof}

For a CSS code, choose the resolution of $L=L_X\oplus L_Z$ as a direct sum of resolutions of its stabilizer sectors. The preceding construction then splits into the following two sector complexes.

\begin{defn}
\label{def:pcf-onsite-sector-complexes}
	Given a CSS code $C$, let $n\geq2$ annihilate its Pauli module.
	For $\nu = X, Z$, choose a degreewise finitely generated quasi-free resolution
	$\epsilon_\nu : A_\nu \to L_\nu[0]$ over $R_n$, concentrated in nonnegative degrees.
	Write $a_\nu:A_{\nu,0}\to P_\nu$ for the augmentation followed by the inclusion.
	Write $s_X:P_X\to P_Z^*$ and $s_Z:P_Z\to P_X^*$ for the restrictions of
	$\Omega$ in Eq.~\eqref{eq:pcf-omega-map}.
	Apply Definition~\ref{def:pcf-onsite-complex} with $A=A_X\oplus A_Z$.
	Since $\Omega$ pairs opposite sectors, regrouping the terms gives a chain isomorphism
	\begin{equation}
		F^{(n)}(C;A_X\oplus A_Z)\mathrel{\xrightarrow{\;\rho\;}} F_X^{(n)}(C;A_X,A_Z)\oplus F_Z^{(n)}(C;A_X,A_Z).
		\label{eq:pcf-onsite-sector-splitting}
	\end{equation}
	The map $\rho$ exchanges the summands in nonnegative degrees and is the identity in negative degrees, where we use the canonical identification $(A_{X,j}\oplus A_{Z,j})^*=A_{X,j}^*\oplus A_{Z,j}^*$. Its middle components are
	\[
	\begin{tikzcd}[ampersand replacement=\&, column sep=0.85em, row sep=2.4em]
	 \cdots \ar[r] \& A_{X,1}\oplus A_{Z,1} \ar[r] \ar[d,"\mathrm{swap}"']
	 \& A_{X,0}\oplus A_{Z,0} \ar[r] \ar[d,"\mathrm{swap}"']
	 \& P_X\oplus P_Z \ar[r] \ar[d,"\mathrm{swap}"']
	 \& A_{X,0}^*\oplus A_{Z,0}^* \ar[r] \ar[d,"\id"']
	 \& A_{X,1}^*\oplus A_{Z,1}^* \ar[r] \ar[d,"\id"'] \& \cdots \\
	 \cdots \ar[r] \& A_{Z,1}\oplus A_{X,1} \ar[r]
	 \& A_{Z,0}\oplus A_{X,0} \ar[r] \& P_Z\oplus P_X \ar[r]
	 \& A_{X,0}^*\oplus A_{Z,0}^* \ar[r]
	 \& A_{X,1}^*\oplus A_{Z,1}^* \ar[r] \& \cdots .
	\end{tikzcd}
	\]
	We call these summands the \textbf{uniformly quasi-free $X$-sector}
	and \textbf{$Z$-sector fusion complexes} of coefficient order $n$ with tails $A_X$ and $A_Z$. Explicitly,
	\begin{equation}
		F_X^{(n)}(C;A_X,A_Z)=
		\cdots\to A_{Z,1}\to A_{Z,0}
		\xrightarrow{a_Z}P_Z
		\xrightarrow{-a_X^*s_Z}A_{X,0}^*
		\xrightarrow{(d_1^{A_X})^*}A_{X,1}^*\to\cdots,
	\end{equation}
	with $P_Z$ in degree zero and dual-tail signs as in
	Definition~\ref{def:pcf-onsite-complex}. The complex $F_Z^{(n)}(C;A_X,A_Z)$
	is obtained by exchanging $X$ and $Z$.
\end{defn}

\begin{proposition}
\label{prop:sector-resolution-independence}
	Let $C$ be a projective CSS code, and let $n\geq2$ annihilate $P$.
	\begin{enumerate}
		\item[(a)] If $A_\nu$ and $A'_\nu$ are free resolutions of $L_\nu$ over $R_n$ for $\nu=X,Z$, then $F_\nu^{(n)}(C;A_X,A_Z)$ and $F_\nu^{(n)}(C;A'_X,A'_Z)$ are chain homotopy equivalent over $R_n$.
		\item[(b)] If $A_\nu\to L_\nu[0]$ is a uniformly quasi-free resolution over $R_n$ for $\nu=X,Z$, then
		\[
			F_\nu^{(n)}(C;A_X,A_Z)\cong F_\nu(C) \quad\text{in }\mathrm D(R_n),
		\]
		where $F_\nu(C)$ is the sector fusion complex of Definition~\ref{def:pcf-sector-cones}. In particular, the isomorphism class of $F_\nu^{(n)}(C;A_X,A_Z)$ in $\mathrm D(R_n)$ does not depend on $A_X$ and $A_Z$.
	\end{enumerate}
\end{proposition}

\begin{proof}
	For free resolutions, the homotopy equivalences in the proof of Proposition~\ref{prop:full-resolution-independence} preserve the sector summands when the comparison maps are chosen separately on $A_X$ and $A_Z$.

Take $A=A_X\oplus A_Z$ in the proof of Proposition~\ref{prop:full-resolution-independence}. Then $B=B_X\oplus B_Z$, with $(B_\nu)_0=P_\nu$. Since $\Omega$ pairs opposite sectors, the $X$-sector component of $u$ is $A_Z\to D(B_X)$. The restriction of $\Psi$ to the $X$-sector splice acts by $s_Z:P_Z\to P_X^*$ in degree zero and by signed identities elsewhere, identifying the splice with the cone of that component. The maps $\epsilon$, $\chi_*$ and $D_I(\pi)$ preserve the summands, so both triangles split as direct sums of their $X$- and $Z$-sector triangles. Applying the $R_n$-linear comparison to the $X$-sector triangles gives an isomorphism $F_X^{(n)}(C;A_X,A_Z)\cong F_X(C)$ in $\mathrm D(R_n)$. Exchanging $X$ and $Z$ gives the $Z$-sector comparison.
\end{proof}

For a complex $F$, write $F_{\geq i}$ for its stupid truncation in degrees $\geq i$, obtained by setting all terms below degree $i$ to zero. We augment $F_{\geq1}[-1]$ by $d_1^F:F_1\twoheadrightarrow\im d_1^F$.

\begin{lemma}
\label{lem:realization-tail-splice}
Let $F$ be a proper uniformly quasi-free fusion complex over $R_n$, with $n\geq2$, and let $C(F)$ be its CSS realization, as in Definition~\ref{def:css-realization}. There is a chain isomorphism over $R_n$, natural with respect to chain maps between such complexes,
\begin{equation}
 F\cong F_X^{(n)}\!\left(C(F);\,D(F)_{\geq1}[-1],\,F_{\geq1}[-1]\right).
\end{equation}
\end{lemma}

\begin{proof}
By properness and Lemma~\ref{lem:tame-naive-derived}, both $F$ and $D(F)$ have vanishing positive homology. Since $D(F)$ is also UQF over $R_n$, the shifted positive tails of $F$ and $D(F)$ give quasi-free resolutions of $L_Z=\im d_1^F$ and $L_X=\im\bigl((d_0^F)^*\bigr)$, respectively.

With $d_i=d_i^F$, the chain map from $F$ to the splice is
\[
\begin{tikzcd}[ampersand replacement=\&,column sep=3.8em,row sep=2.8em]
 \cdots \ar[r] \& F_2 \ar[r,"d_2"] \ar[d,"-\id"'] \& F_1 \ar[r,"d_1"] \ar[d,"\id"']
 \& F_0 \ar[r,"d_0"] \ar[d,"\id"'] \& F_{-1} \ar[r,"d_{-1}"] \ar[d,"\can_{F_{-1}}"']
 \& F_{-2} \ar[r] \ar[d,"\can_{F_{-2}}"'] \& \cdots \\
 \cdots \ar[r] \& F_2 \ar[r,"-d_2"'] \& F_1 \ar[r,"d_1"'] \& F_0 \ar[r,"-a_X^*s_Z"']
 \& F_{-1}^{**} \ar[r,"(d_{-1})^{**}"'] \& F_{-2}^{**} \ar[r] \& \cdots .
\end{tikzcd}
\]
For $C(F)$ we have $a_X=d_0^*$ and $s_Z=-\can_{F_0}$. Thus $-a_X^*s_Z=d_0^{**}\can_{F_0}=\can_{F_{-1}}d_0$ by naturality of evaluation, so the square at $d_0$ commutes. The shift on the positive tail gives the vertical maps $(-1)^{i-1}\id$ for $i>0$. For every $i<0$, the vertical map is the module evaluation $\can_{F_i}:F_i\to F_i^{**}$. The splice differential in these degrees is $(d_i)^{**}$, so the squares commute by naturality of evaluation. These evaluation maps are isomorphisms because each $F_i$ is finitely generated and quasi-free.

A chain map $u:F\to G$ induces $u_i$ on the splice in degrees $i\geq0$ and $u_i^{**}$ in degrees $i<0$, where the tail of $D(u)$ is dualized.
In nonnegative degrees the vertical maps are signed identities, and in negative degrees naturality follows from $\can_{G_i}u_i=u_i^{**}\can_{F_i}$.
\end{proof}

\begin{proof}[Proof of Proposition~\ref{prop:css-realization}]
(i) The identity $d_0^Fd_1^F=0$ gives isotropy of $L$.
By Lemma~\ref{lem:realization-tail-splice}, $F$ is naturally chain isomorphic to the UQF $X$-sector code fusion complex of $C(F)$ with tails taken from $D(F)$ and $F$.
Composing with the comparison zigzag of Proposition~\ref{prop:sector-resolution-independence}(b) gives $\eta_F$ in $\mathrm D(R)$.

For a chain map $u:F\to G$, the identities
\[
 u_0d_1^F=d_1^Gu_1,\qquad u_0^*(d_0^G)^*=(d_0^F)^*u_{-1}^*
\]
show that $u_0$ restricts to a map $(L_Z)_{C(F)}\to(L_Z)_{C(G)}$ and $u_0^*$ descends to a map
$(P_X/L_X)_{C(G)}\to(P_X/L_X)_{C(F)}$. By definition of $u_0^*$, these maps respect the pairing $j_Z$
in Eq.~\eqref{eq:pcf-sector-maps}. Thus the restriction of $u_0$ and the $D_I$-dual of the induced quotient map give a chain map
$u_X:F_X(C(F))\to F_X(C(G))$ between the $X$-sector code fusion complexes.

For $H=F,G$, let $A_H=H_{\geq1}[-1]$ and let $B_H$ be the dual tail extended by $H_0^*$ in degree zero.
Their augmentations are $\epsilon_H:A_H\to L_H$, where $L_H=(L_Z)_{C(H)}$, and $\pi_H:B_H\to(P_X/L_X)_{C(H)}$.
Write $u:A_F\to A_G$ and $D(u):B_G\to B_F$ for the induced maps.
The rows represent $\eta_F$ and $\eta_G$, with each cone map labeled by its maps on source and target.
{\small
\[
\begin{tikzcd}[ampersand replacement=\&,column sep=3.8em,row sep=3.6em]
 F \ar[r,"\cong"] \ar[d,"u"']
 \& \cone\bigl(A_F\to D(B_F)\bigr)
    \ar[r,"{(\epsilon_F,\chi_*)}"] \ar[d,"{(u,D^2(u))}"']
 \& \cone\bigl(L_F\to D_I(B_F)\bigr)
    \ar[d,"{(u_0|_{L_Z},D_I(D(u)))}"]
 \& F_X(C(F)) \ar[l,"{(\id,D_I(\pi_F))}"'] \ar[d,"u_X"] \\
 G \ar[r,"\cong"']
 \& \cone\bigl(A_G\to D(B_G)\bigr)
    \ar[r,"{(\epsilon_G,\chi_*)}"']
 \& \cone\bigl(L_G\to D_I(B_G)\bigr)
 \& F_X(C(G)) \ar[l,"{(\id,D_I(\pi_G))}"] .
\end{tikzcd}
\]
}
The left square commutes by Lemma~\ref{lem:realization-tail-splice} and naturality of the degree-zero identification $s_Z=-\can$.
Naturality of the augmentation gives $\epsilon_G u=(u_0|_{L_Z})\epsilon_F$, which together with naturality of $\chi_*$ gives the middle square.
For the right square, apply $D_I$ to the naturality identity $\pi_F D(u)=u_0^*\pi_G$ for the augmentation of the dual tail.
Inverting the backward quasi-isomorphisms gives $[u_X]\eta_F=\eta_G[u]$ in $\mathrm D(R)$.
Every proper fusion theory has a $\Z_n$-tame representative for some $n\geq2$ by
Corollary~\ref{cor:tame-representatives}, which establishes the realization claim.

(ii) Set $F=F_X^{(n)}(C)$, which is proper by Theorem~\ref{thm:pcf-css-decomposition} and Proposition~\ref{prop:pcf-onsite-cones}.
The splice in Definition~\ref{def:pcf-onsite-sector-complexes} has $F_0=P_Z$, $d_1^F=a_Z$, and $d_0^F=-a_X^*s_Z$.
Since $a_Z$ is the augmentation onto $L_Z$ followed by its inclusion in $P_Z$, we have $\im d_1^F=L_Z$.
Dualizing $d_0^F$ gives $(d_0^F)^*=-s_Z^*a_X^{**}$. Biduality identifies $a_X^{**}$ with $a_X$,
so the character pairing $P_Z^*\cong P_X$ identifies $\im(d_0^F)^*$ with $\im a_X=L_X$.
Hence $C(F)=C$ by Definition~\ref{def:css-realization}.
\end{proof}

\subsection{Derived categories of torsion modules}

A Serre subcategory $\mathcal
B$ of an
abelian category $\mathcal A$ is a nonempty full subcategory such that given an exact sequence $A \to B \to C$ in $\mathcal
A$, if $A$ and $C$ belong to $\mathcal B$, then so does $B$.

Fix $R = \Z[\T]$, the
integral group ring of the translation group, as usual.  
Let $\mathcal M$ be the category of finitely generated $R$-modules.
For an ideal $I\subseteq R$, let $T_I(\mathcal M)$ be the full subcategory of modules
annihilated by a power of $I$. For a principal ideal $I=(n)$, write $T_n(\mathcal M)=T_{(n)}(\mathcal M)$.
A finitely generated $R$-module $M$ lies in $T_I(\mathcal M)$ if and only if
$\Supp(M)\subseteq V(I)$. If $A\to B\to C$ is exact at $B$, then localizing at each prime gives
$\Supp(B)\subseteq\Supp(A)\cup\Supp(C)$. Thus $T_I(\mathcal M)$ is a Serre subcategory of $\mathcal M$.

For a subcategory $\mathcal B\subseteq\mathcal A$, write
$\mathrm D_{\mathcal B}(\mathcal A)$ for the full subcategory of $\mathrm D(\mathcal A)$
consisting of complexes with homology in $\mathcal B$.
In our homological grading, $\mathrm D^+(\mathcal A)$ consists of complexes whose homology vanishes in all sufficiently large degrees.

\begin{lemma}
\label{lem:serre-derived-equiv}
Let $\mathcal A$ be an abelian category. Let $\mathcal B\subset\mathcal A$ be a Serre subcategory.
Assume that for every injection $Y\to X$ with $X\in\operatorname{Ob}(\mathcal A)$ and
$Y\in\operatorname{Ob}(\mathcal B)$ there exists a quotient $X\twoheadrightarrow X'$,
$X'\in\operatorname{Ob}(\mathcal B)$, such that the composition $Y\to X\to X'$ is injective.
Then the functor $\mathrm D^+(\mathcal B)\to\mathrm D^+_{\mathcal B}(\mathcal A)$
is an equivalence.
\end{lemma}

\begin{proof}
Apply \cite[\href{https://stacks.math.columbia.edu/tag/0FCL}{Tag 0FCL}]{stacks-project}
to $\mathcal B^{\mathrm{op}}\subset\mathcal A^{\mathrm{op}}$ and take opposites.
\end{proof}

\begin{proposition}
	\label{prop:derived-equiv}
	The inclusion of bounded derived categories $\mathrm D^b(T_I (\mathcal M)) \to \mathrm D_{T_I (\mathcal M)}^b(\mathcal M)$ is an
	equivalence. 
\end{proposition}

\begin{proof}
	Let $A\subseteq B$ with $A\in T_I(\mathcal M)$ and $B\in\mathcal M$, and choose $b$ with $I^b A=0$.
	By the Artin--Rees lemma~\cite[Lemma 5.1]{Eisenbud_1995}, there is an $a\geq 0$ such that
	$A\cap I^{a+b}B=I^b(A\cap I^aB)=0$. Thus $A\to B/I^{a+b}B$ is injective and its target belongs to $T_I(\mathcal M)$.
	Restricting the equivalence of Lemma~\ref{lem:serre-derived-equiv} to objects with bounded homology gives the result.
\end{proof}

\begin{corollary}
	\label{cor:tame-representatives}
	Every fusion theory has a $\Z_N$-tame representative for some $N$. 
\end{corollary}

\begin{proof}
	Take a fusion theory and an integer $n$ annihilating all of its homologies. By
	Proposition~\ref{prop:derived-equiv} with $I = (n)$, this has a representative $F$ comprised of finitely
	generated $n$-power torsion $R$-modules. Since it also has bounded homology, there is a range $J$
	such that it is quasi-isomorphic to its canonical truncation
		$F \simeq \tau_J F$.
	Now, its canonical truncation is strictly bounded and degreewise $n$-power torsion, so there is some
	power $N = n^l$ that annihilates the entire complex, and $\tau_J  F$ is a complex over $R_{N}$.
	Since $R_N$ is Noetherian, $\tau_J F$ admits a degreewise finitely generated free resolution over
	$R_N$, yielding the desired tame representative. 

\end{proof}

The same argument gives a common coefficient ring for a derived morphism.

\begin{proposition}
\label{prop:common-coefficient-roof}
Fix $n>0$. Let $F,G$ be complexes of finitely generated $R_n$-modules with bounded homology.
Every morphism $f:F\to G$ in $\mathrm D(R)$ can be represented by a roof
\begin{equation}
 F\xleftarrow{\simeq}H\rightarrow G
\end{equation}
over $R_N$, for some $N=n^r$, where $H$ is bounded below, degreewise finitely
generated free and $K$-projective over $R_N$. The right leg is a quasi-isomorphism
if and only if $f$ is an isomorphism.
\end{proposition}

\begin{proof}
Smart-truncate $F$ and $G$ to a common homology interval $[a,b]$, obtaining $U$ and $V$.
A bounded-below resolution of $U$ by finitely generated free $R$-modules represents $f$ by a roof over $R$.
Truncating this roof to $[a,b]$ gives a morphism in $\mathrm D^b(\mathcal M)$. By full faithfulness in Proposition~\ref{prop:derived-equiv} with $I=(n)$, it is represented by a roof $U\xleftarrow{\simeq}Q\to V$ of bounded complexes in $T_n(\mathcal M)$. Some power $N=n^r$ annihilates every term of $Q$, so this roof is defined over $R_N$.

Choose a bounded-below resolution $H\to Q$ by finitely generated free $R_N$-modules~\cite[Lemmas~\href{https://stacks.math.columbia.edu/tag/066E}{15.66.17(2)}
and~\href{https://stacks.math.columbia.edu/tag/064U}{15.66.5}]{stacks-project}.
The complex $H$ is $K$-projective~\cite[Example~3.2(a)]{Spaltenstein_1988},
so the composites
\[
	H \xrightarrow {\simeq} Q \xrightarrow{\simeq} U \xleftarrow{\simeq} \tau_{\geq a} F
	\xrightarrow{\simeq}
	F,
	\qquad
	H \xrightarrow {\simeq} Q \to V \xleftarrow{\simeq} \tau_{\geq a} G \xrightarrow{\simeq} G
\]
are represented by chain maps $H \xrightarrow{\simeq} F$ and $H \to G$. By naturality of truncation, the resulting roof represents $f$.
\end{proof}

\subsection[Padding]{Padding}

The circuit-equivalence argument in Section~\ref{sec:criterion} requires the
physical padding operation to be modeled over a common finite coefficient ring.

\begin{lemma}
\label{lem:padding-code-cone}
Let $C'$ be obtained from a projective Pauli code $C$ by Z-padding a cyclic factor to dimension $n$ as in Definition~\ref{def:padding}.
For any $N>0$ annihilating both Pauli modules, there is a natural quasi-isomorphism $F(C')\to F(C)$ over $R_N$.
\end{lemma}
\begin{proof}
Write $n=km$, where $m$ is the original dimension of the padded factor. Let $K$ be the submodule generated by the single-site stabilizer $Z_n^m$.
On the padded factor, $X_n^aZ_n^b$ commutes with $Z_n^m$ exactly when $k\mid a$, and quotienting by
$K$ reduces $b$ modulo $m$.
Thus $K^\perp/K\cong P$, and the pairing induced by $\Omega'$ agrees with $\Omega$.
Under this identification, reduction takes $L'$ onto $L$ and yields the exact sequence
\begin{equation}
 0\to K\to L'\to L\to0.
\end{equation}
Since $L'\subseteq K^\perp$, the projection $P'/L'\to P'/K^\perp$ has kernel
$K^\perp/L'\cong P/L$, which is to say there is a second exact sequence
\begin{equation}
 0\to P/L\to P'/L'\to P'/K^\perp\to0.
\end{equation}
Applying $D$ and $D_I$ to the second exact sequence gives the middle and bottom rows,
respectively, of the following diagram of complexes over $R_N$.
\begin{equation}
\begin{tikzcd}[ampersand replacement=\&,column sep=2.2em,row sep=3em]
 0\ar[r]\&K\ar[r]\ar[d,"j_K"']\&L'\ar[r]\ar[d,"j_{C'}"]
 \&L\ar[r]\ar[d,"j_C"]\&0\\
 0\ar[r]\&D(P'/K^\perp)\ar[r]\ar[d,"\chi_*"']\&D(P'/L')\ar[r]\ar[d,"\chi_*"]
 \&D(P/L)\ar[r]\ar[d,"\chi_*"]\&0\\
 0\ar[r]\&D_I(P'/K^\perp)\ar[r]\&D_I(P'/L')\ar[r]\&D_I(P/L)\ar[r]\&0.
\end{tikzcd}
\end{equation}

The upper-left square commutes because pairing with $K$ factors through $P'/K^\perp$.
The upper-right square commutes because $\Omega'$ induces $\Omega$ on $K^\perp/K\cong P$.
The bottom squares commute by naturality of $\chi_*$. 
Since the top and bottom rows are exact, taking cones of the vertical composites gives a short exact sequence
\begin{equation}
	0 \to \cone(\chi_*j_K)\to \cone(\chi_*j_{C'}) \to \cone(\chi_*j_C) \to 0.
\end{equation}
	Since $K^\perp/K\cong P$ is quasi-free, its $R_N$-torsion submodule
	$K^{\perp\perp}/K$ vanishes~\cite[Proposition~15(1)]{Ruba_2024}.
	Thus $K = K^{\perp\perp}$ and $j_K$ is an isomorphism. 
Since $P'/K^\perp\cong R_k$ is quasi-free, $\chi_*:D(P'/K^\perp)\to D_I(P'/K^\perp)$ is a quasi-isomorphism. Hence $\cone(\chi_*j_K)$ is acyclic.
Consequently $\cone(\chi_*j_{C'}) \to \cone(\chi_*j_C)$ is a quasi-isomorphism. 
\end{proof}

\begin{corollary}
\label{cor:padding-sector-cones}
For a CSS code, the preceding comparison restricts to sector quasi-isomorphisms over $R_N$
\begin{equation}
 F_X(C')\longrightarrow F_X(C),\qquad
 F_Z(C')\longrightarrow F_Z(C).
\end{equation}
The analogous assertion holds for X-padding.
\end{corollary}
\begin{proof}
Since the quotient $L'\twoheadrightarrow L$ and the inclusion $P/L\hookrightarrow P'/L'$ preserve sectors, the quasi-isomorphism of Lemma~\ref{lem:padding-code-cone} is the direct sum of the two sector maps. Hence each is a quasi-isomorphism. Exchanging $X$ and $Z$ gives the result for X-padding.
\end{proof}

\begin{corollary}
\label{cor:padding-preserves-fusion-complex}
Fix $n\geq 2$. Let $F$ be a proper uniformly quasi-free fusion complex over $R_n$.
Let $C'$ be obtained from $C=C(F)$ by $Z$-padding every qudit to dimension $n$.
Then $F_X^{(n)}(C')$ is a proper $\Z_n$-tame fusion complex isomorphic to $F$ in
$\mathrm D(R_n)$.
\end{corollary}
\begin{proof}
Lemma~\ref{lem:realization-tail-splice} and Proposition~\ref{prop:sector-resolution-independence}(b) give the outer isomorphisms in
\[
 F \cong F_X(C) \xleftarrow{\simeq} F_X(C') \cong F_X^{(n)}(C') \qquad \text{in }\mathrm D(R_n).
\]
The middle arrow is the composite of the padding comparisons of Corollary~\ref{cor:padding-sector-cones}. Thus $F_X^{(n)}(C')$ is proper. Its padded degree-zero term and both tails are free over $R_n$, so it is $\Z_n$-tame.
\end{proof}


\subsection{Acyclic complexes}
\label{appendix:acyclic-complexes}

{This subsection supplies the algebraic input to
Theorem~\ref{thm:css-acyclic-extensions}. 
This is what permits a finite upper-triangular filtration in the circuit
argument. The translation ring is unchanged throughout.}

\newcommand{\cR}{\mathcal R}

Here we show that acyclic complexes of finitely generated projectives over $R_{p^k}$
are generated, up to homotopy, by a single periodic complex, where $p$ is prime and $k\geq1$.
The key result is Buchweitz's theorem~\cite[Chapter~4]{Buchweitz_2021}, which states that the homotopy category of acyclic
complexes of finitely generated projectives over a commutative Noetherian Gorenstein ring $\mathcal R$
of finite Krull dimension,
$K_\textrm{ac}(\operatorname{Proj}(\mathcal R))$,
is
triangulated-equivalent to the \textit{singularity category} over $\mathcal R$, which is the
Verdier-quotient 
\begin{equation}
	\mathrm D_\textrm{sg}(\mathcal R) = \mathrm D^b_f(\mathcal R) / \mathrm D^p(\mathcal R).
\end{equation}
Here $\operatorname{Proj}(\mathcal R)$ denotes the category of finitely generated
projective $\mathcal R$-modules.

\begin{theorem}[Buchweitz]
\label{thm:buchweitz-equivalence}
	Let $\cR$ be a commutative Noetherian Gorenstein ring of finite Krull dimension.
	The functor $F \mapsto \coker d_0$ induces a triangulated equivalence
	\begin{equation}
		K_\textup{ac}(\operatorname{Proj}(\cR)) \simeq D_\textup{sg}(\cR).
	\end{equation}
\end{theorem}

\begin{lemma}
\label{lem:singularity-category-generation}
	Over $R_{p^k}$, the singularity category is generated by finite direct sums, shifts and cones of
	a single object, namely $R_p = R_{p^k}/(p)$.
\end{lemma}

\begin{proof}
	A complex in the bounded derived category, via the Whitehead tower, is assembled from the cones of
	maps between its shifted homology modules. Therefore it suffices to show that for any
	finitely generated $R_{p^k}$-module $M$, its image $M[0] \in D_\textup{sg}(R_{p^k})$ is generated
	by finite sums, shifts and cones of $R_p$.
	To see this, we note that the $p$-power filtration on any such $M$,
	\begin{equation}
		M \supseteq p M \supseteq \dots \supseteq p^{k} M = 0
	\end{equation}
	expresses the module as an iterated extension of finitely generated $R_p$-modules. In particular,
	for $k\geq2$, the exact sequence
	\begin{equation}
		0 \to p^{k-1} M \to p^{k-2} M \to p^{k-2} M / p^{k-1} M \to 0
	\end{equation}
	leads to a distinguished triangle
	\begin{equation}
		p^{k-1} M [0] \to p^{k-2} M [0] \to (p^{k-2} M / p^{k-1} M)[0] \to p^{k-1} M[1],
	\end{equation}
	which, after a rotation, identifies
	\begin{equation}
		p^{k-2} M[0] \simeq \cone( (p^{k-2} M / p^{k-1} M)[-1] \to p^{k-1} M[0]).
	\end{equation}
	So it suffices to show the claim for any finitely generated $R_p$-module.
	The ring $R_p$ is Noetherian of finite global dimension, so any such module $N$ admits a finite
	resolution by finitely generated projectives. These are free by the Quillen--Suslin--Swan
	theorem for the Laurent polynomial ring $R_p=\mathbb F_p[\Lambda]$. Thus we have a finite free resolution,
	\begin{equation}
		0 \to F_l \to \dots \to F_0 \to N \to 0.
	\end{equation}
	We may take $l\geq1$ by adjoining a zero term if necessary.
	Now the exact sequence
	\begin{equation}
		0 \to F_l \to F_{l-1} \to \coker d_l \to 0
	\end{equation}
	identifies
	\begin{equation}
		\coker d_l[0] \simeq \cone(F_l[0] \to F_{l-1}[0]).
	\end{equation}
	Continuing inductively, $\coker d_i[0]$ is given by iterated cones of maps between free $R_p$-modules
	for each $i$. In particular, this is true for $\coker d_1 \cong N$. This completes the proof. 
\end{proof}

An inverse image of $R_p$ under the triangulated equivalence
\begin{equation}
	K_\textup{ac}(\operatorname{Proj}(R_{p^k})) \to D_{\textup{sg}}(R_{p^k})
\end{equation}
is the periodic acyclic complex
\begin{equation}
	T = \dots \to R_{p^k} \xrightarrow{p^{k-1}} R_{p^k} \xrightarrow{p} R_{p^k}  \xrightarrow{p^{k-1}}
	R_{p^k} \xrightarrow{p} R_{p^k} \to \dots,
\end{equation}
where the degree-zero differential is $d_0 = p$, so $\coker d_0\cong R_p$.
As such, we have the following:

\begin{proposition}
	\label{prop:homotopy-acyclic}
	Every acyclic complex of finitely generated projectives over $R_{p^k}$ is homotopy equivalent to a complex obtained by
	a finite sequence of finite direct sums, shifts and cones of the complex $T$.
\end{proposition}

\begin{proof}
Let $A$ be such an acyclic complex, and set $M=\coker d_0^A$. The $p$-power filtration of $M$ and the free resolutions of its successive quotients in
Lemma~\ref{lem:singularity-category-generation} give an iterated cone $E$ of shifts of finite sums of $R_p$, together with
an isomorphism $M[0]\cong E$ in the singularity category.
A quasi-inverse to the triangulated equivalence of Theorem~\ref{thm:buchweitz-equivalence} takes $M[0]$ to $A$ and $R_p$ to $T$, so the corresponding iterated cone of shifts of finite sums of $T$ is homotopy equivalent to $A$.
\end{proof}

\section[Four-planar X-cube equivalence and FCC decompositions]{Four-planar X-cube equivalence and FCC decompositions}
\label{appendix:four-planar-fcc}

This appendix supplies the algebraic comparisons used in Section~\ref{sec:foliated-css}: the common fusion module of the two four-planar X-cubes and the FCC decompositions.

The accompanying Python and Macaulay2 computation suite is available in
Ref.~\cite{CSS_classification_code}. Its \path{run_all.sh} runs the checks supplied in that version;
the \path{README.md} lists dependencies and expected outputs. Script
filenames below refer to the suite's \path{scripts/} directory; reusable
routines are in \path{lib/}.

\subsection{Comparison of four-planar X-cubes}
\label{appendix:4xc}

Both variants have $X$-type stabilizers on cells and $Z$-type stabilizers at vertices. We compare their $X$-sector fusion complexes. Variant~(i) has six qudits per unit cell and Variant~(ii) has twelve. Variant~(i) is the $\Z_n$ model of Ref.~\cite[Sec.~V~E, Fig.~9]{Wickenden_2025_PRB}, based on Ref.~\cite[Appendix~A]{Shirley_2023}. For Variant~(ii), the matrices below specify the $\Z_n$ generalization of the midpoint qubit model of Ref.~\cite[Sec.~5.4]{Shirley_2019}. We first use the integral Laurent ring $R=\Z[x^{\pm1},y^{\pm1},z^{\pm1}]$; reduction modulo $n$ gives the physical sector complexes over $R_n$. Their derived duals give the $Z$-sector fusion theories.
	Let 
	$a_\mu=\nu+\rho$, $b_\mu=\nu\rho$, $c_\mu=1+\mu$, $d_\mu=1-\mu$, $f_\mu=\nu-\rho$,
	$\bar\mu=\mu^{-1}$ for  $(\mu,\nu,\rho)\in\{(x,y,z),(y,z,x),(z,x,y)\}$.
Then we have
\begin{align*}
F_{X,\mathrm{4XC}}^{(\mathrm{i})}
&=0\to R^3\xrightarrow{d_1^{(\mathrm{i})}}R^6
\xrightarrow{d_0^{(\mathrm{i})}}R^3\to0,
\\
F_{X,\mathrm{4XC}}^{(\mathrm{ii})}
&=0\to R^8\xrightarrow{d_1^{(\mathrm{ii})}}R^{12}
\xrightarrow{d_0^{(\mathrm{ii})}}R^4\to0.
\end{align*}
The three nonzero terms are in degrees $1,0,-1$, respectively.
Here
\begin{equation}
d_1^{(\mathrm{i})}=
\begin{pmatrix}
0&\bar d_x&-\bar d_x\\
-\bar f_x&0&0\\
-\bar d_y&0&\bar d_y\\
0&-\bar f_y&0\\
\bar d_z&-\bar d_z&0\\
0&0&-\bar f_z
\end{pmatrix},
\end{equation}
\begin{equation}
d_0^{(\mathrm{i})}=
\begin{pmatrix}
1&1&1&1&1&1\\
-\bar a_x&-\bar c_x&-\bar a_y&-\bar c_y&-\bar a_z&-\bar c_z\\
\bar b_x&\bar x&\bar b_y&\bar y&\bar b_z&\bar z
\end{pmatrix},
\end{equation}
\begin{equation}
d_1^{(\mathrm{ii})}=
\begin{pmatrix}
-1&-1&0&0&0&0&1&0\\
0&0&0&1&0&1&0&0\\
-1&-1&0&0&0&0&\bar x&0\\
0&0&0&\bar z&0&\bar y&0&0\\
0&0&-1&-1&0&0&0&1\\
0&1&0&0&1&0&0&0\\
0&0&-1&-1&0&0&0&\bar y\\
0&\bar z&0&0&\bar x&0&0&0\\
0&0&0&0&-1&-1&-1&-1\\
1&0&1&0&0&0&0&0\\
0&0&0&0&-1&-1&-\bar z&-\bar z\\
\bar y&0&\bar x&0&0&0&0&0
\end{pmatrix},
\end{equation}
\setcounter{MaxMatrixCols}{12}
\begin{equation}
d_0^{(\mathrm{ii})}=
\begin{pmatrix}
1&1&0&0&1&1&0&0&1&1&0&0\\
\bar a_x&\bar c_x&1&1&
\bar a_y&\bar c_y&1&1&
\bar a_z&\bar c_z&1&1\\
\bar b_x&\bar x&\bar a_x&\bar c_x&
\bar b_y&\bar y&\bar a_y&\bar c_y&
\bar b_z&\bar z&\bar a_z&\bar c_z\\
0&0&\bar b_x&\bar x&
0&0&\bar b_y&\bar y&
0&0&\bar b_z&\bar z
\end{pmatrix}.
\end{equation}
The common plane-charge description makes the comparison transparent. Set
\begin{equation}
\mathcal D_X=\frac R{\mathfrak p_x}\oplus\frac R{\mathfrak p_y}\oplus\frac R{\mathfrak p_z}\oplus\frac R{\mathfrak p_3},
\qquad \mathcal C_X=\left(\frac R{\mathfrak q}\right)^3,
\end{equation}
where
\begin{equation}
\begin{aligned}
\mathfrak p_{\mu}&=(1-\nu,1-\rho),\\
\mathfrak p_3&=(x-z,y-z),\\
\mathfrak q&=(1-x,1-y,1-z).
\end{aligned}
\end{equation}
Let $\varepsilon_a:R/\mathfrak p_a\to R/\mathfrak q=\Z$ be augmentation. Define $\omega_{\mathrm{4XC}}:\mathcal D_X\to\mathcal C_X$ by
\begin{equation}
\omega_{\mathrm{4XC}}=
\begin{pmatrix}
-1 & 1 & 0 & 0
\\
-1 & 0 & 1 & 0
\\
-1 & 0 & 0 & 1
\end{pmatrix},
\end{equation}
where the matrix acts after augmenting each of the four coordinates.
This is the integral version of the $X$-sector constraint map of the four-planar X-cube.
Write $Q_0:=\ker\omega_{\mathrm{4XC}}$ for its kernel.
We show that both lattice models realize $Q_0\otimes_{\Z}\Z_n$ as their $X$-sector module of point superselection sectors.

\begin{proposition}
\label{prop:four-planar-common-kernel}
The integral cokernels of $d_0^{(\mathrm i)}$ and $d_0^{(\mathrm{ii})}$ are both isomorphic to $Q_0$. After reduction modulo any $n\geq2$, both displayed complexes are pointlike and have fusion module $Q_0\otimes_\Z\Z_n$.
\end{proposition}

\begin{proof}
Write $E_X$ for the module of $X$-type cell excitations and $\mathcal D_X$ for the total $X$-sector plane charge module.
In the displayed order of summands, the maps $E_X\to \mathcal D_X$ are
\begin{equation}
\pi_{\mathrm i}=
\begin{pmatrix}
1&1&1\\
1&1&1\\
1&1&1\\
\bar z^2&\bar z&1
\end{pmatrix},
\qquad
\pi_{\mathrm{ii}}=
\begin{pmatrix}
1&-1&1&-1\\
1&-1&1&-1\\
1&-1&1&-1\\
\bar z^3&-\bar z^2&\bar z&-1
\end{pmatrix},
\label{eq:four-planar-charge-maps}
\end{equation}
with each row taken modulo its plane ideal. The Macaulay2~\cite{M2} script
\path{four_planar_resolutions.m2} in Ref.~\cite{CSS_classification_code}
verifies exactness of the sequence
\begin{equation}
0\longrightarrow G_Z\xrightarrow{d_1}P_Z\xrightarrow{d_0}E_X\xrightarrow{\pi}\mathcal D_X
\xrightarrow{\omega_{\mathrm{4XC}}}\mathcal C_X\longrightarrow0
\label{eq:four-planar-charge-exactness}
\end{equation}
for both variants. Here $G_Z$ labels the $Z$-type vertex stabilizer generators and $P_Z$ is the module of $Z$-type Pauli operators.
Thus $\pi$ identifies $\operatorname{coker}d_0$ with $Q_0$.

This exact sequence consists of free $\Z$-modules.
By the universal coefficient theorem~\cite[Theorem~3A.3]{Hatcher_2000},
the sequence remains exact after tensoring with $\Z_n$.
Thus both $X$-sector complexes over $R_n$ are pointlike with common fusion module
$H_{-1}\cong Q_0\otimes_{\Z}\Z_n$.
\end{proof}

\subsection{FCC decompositions}
\label{appendix:fcc-decomp}

We derive the reduced constraint map from the FCC plane-charge data of
Ref.~\cite[Sec.~V~F]{Wickenden_2025_PRB}, then decompose it at odd fusion order and at order two.
All calculations concern the $Z$ sector, whose excitations are violations of $Z$-type stabilizers. We denote fusion
order by $n$. The model is originally given on a face-centered-cubic lattice, whose
translational symmetry group we write as $\langle xy,yz,zx\rangle$.
As in Section~\ref{sec:foliated-css}, we present $C_{\rm FCC}$ on the conventional
simple-cubic lattice, taking $x^2,y^2,z^2$ as its unit translations. Each cell contains four
face-centered-cubic sites, represented by $1,xy,yz,zx$, with two $n$-level qudits per site and eight per cell.

\subsubsection[Restructuring and extraction of layers]{Restructuring and extraction of layers}

We restrict the source's plane-charge data to this simple-cubic subgroup.
Here, the model has planons in three Cartesian $\{100\}$ orientations $\mu\in\{x,y,z\}$, each with four plane-charge generators $q_{\mu0},\ldots,q_{\mu3}$, and in four diagonal $\{111\}$ orientations $\alpha\in\{0,1,2,3\}$, each with one generator $s_\alpha$.

In each orientation, we use multiplication by $t$ to denote
translating a plane charge to the next parallel plane in the direction specified by Eq.~(73) of
Ref.~\cite{Wickenden_2025_PRB}.
With this convention, the plane charge generators in each orientation form a basis for the plane-charge module over $\Z_n[t^{\pm1}]$.

The constraint module $\mathcal C$ is free over $\Z_n$ on twenty generators $\mathfrak q_{\mu\alpha},\mathfrak d_\alpha,\mathfrak s_\alpha$. Set $\mathfrak q_\alpha=\sum_\mu\mathfrak q_{\mu\alpha}$, $\mathfrak q=\sum_\alpha\mathfrak q_\alpha$, $\mathfrak d=\sum_\alpha\mathfrak d_\alpha$, and $\mathfrak s=\sum_\alpha\mathfrak s_\alpha$. Equations~(75)--(76) of that reference give
\begin{align}
\omega(t^kq_{\mu\alpha})&=\mathfrak q_{\mu\alpha}-k\varepsilon_{\mu\alpha}\mathfrak d_{\alpha^\mu},\label{eq:fcc-source-q}\\
\omega(t^{2r}s_\alpha)&=\mathfrak s_\alpha-2r\mathfrak s-r(\mathfrak q+\mathfrak d-\mathfrak d_\alpha),\nonumber\\
\omega(t^{2r+1}s_\alpha)&=-\mathfrak s_\alpha+(2r+1)\mathfrak s+\mathfrak q_\alpha+r(\mathfrak q+\mathfrak d_\alpha),\label{eq:fcc-source-s}
\end{align}
where $k,r\in\Z$. We use the source's diagonal labels $(0,1,2,3)=(z^+,x^+,y^+,3)$. The permutations
$\alpha\mapsto\alpha^x,\alpha^y,\alpha^z$ are $(02)(13),(01)(23),(03)(12)$, respectively. For each
Cartesian orientation $\mu$, we set
$\varepsilon_{\mu\alpha}=-1$ if
$\alpha \in \{\mu^+, 3\}$
and $\varepsilon_{\mu\alpha}=+1$ otherwise.

Set $L = 2n$. Noting that the above formulas are $L$-periodic,
	we coarse-grain by a further factor of $L$ in each direction to trivialize the action of
	translations on $\mathcal C$.
	Over the coarse translation ring $\Z_n[t^{\pm L}]$, the plane-charge modules have rank $4L=8n$ in each Cartesian orientation and $L=2n$ in each diagonal orientation, with respective bases $t^i q_{\mu\alpha}$ and $t^i s_\alpha$ for $0\leq i<L$.

Retain the first two translates of each Cartesian generator and the first four of each diagonal generator. Replace the remaining translates by physical planons as in Ref.~\cite[Sec.~V~F]{Wickenden_2025_PRB},
\begin{align}
 t^kq_{\mu\alpha}&\longmapsto t^{k-2}(1-t)^2q_{\mu\alpha}, &&2\leq k<L,\nonumber\\
 t^ks_\alpha&\longmapsto t^{k-4}(1-t^2)^2s_\alpha, &&4\leq k<L.
\end{align}
By the obvious recursion, this is indeed a basis change. Let $\mathcal D'$ be the span of the retained plane
charges and $P$ the span of the planons. Then
\begin{equation}
\mathcal D=P\oplus \mathcal D',\qquad \omega(P)=0,\qquad
P_\mu\cong T_\mu^{8n-8},\quad P_\alpha\cong T_\alpha^{2n-4},\qquad
Q_0^Z=P\oplus\ker(\omega|_{\mathcal D'}).
\end{equation}
Here and below $T_a$ denotes the coarse transverse ring in orientation $a$.

From now on uniformly rescale the coarse lattice and rename the final coarse generators as $x,y,z$ and put $R=\Z[x^{\pm1},y^{\pm1},z^{\pm1}]$. Together with the restriction by $L=2n$, this is restructuring by $2n$ of $C_{\rm FCC}$, represented by $i_{2n}^*$. Then $T_a=R/(n,\mathfrak p_a)$, where
\begin{align*}
\mathfrak p_\mu&=(1-\nu,1-\rho),\qquad
\mathfrak p_{\pm\pm'}=(1-zx^{\pm1},1-zy^{\pm'1}).
\end{align*}
Here we identify $(++,+-,-+,--)=(0,1,2,3)$.
Each $T_a$ is the one-sector module of a periodic stack of decoupled $\Z_n$ toric-code layers in the specified orientation.

For the retained Cartesian plane charge generators change basis to
	$q_{\mu\alpha},r_{\mu\alpha}$, where
	$r_{\mu\alpha}=\varepsilon_{\mu\alpha}(1-t)q_{\mu,\alpha^\mu}$. Their constraint images are
	$\mathfrak q_{\mu\alpha},\mathfrak d_\alpha$. For each diagonal orientation change basis to
\begin{equation}
 s_\alpha,\quad ts_\alpha,\quad(1+t)^2s_\alpha,\quad(t-1)(1+t)^2s_\alpha.
\end{equation}
Their images in the constraint module are, respectively,
\begin{equation}
\mathfrak s_\alpha,\quad
\mathfrak q_\alpha+\mathfrak s-\mathfrak s_\alpha,\quad
2\mathfrak q_\alpha-\mathfrak q+\mathfrak d_\alpha-\mathfrak d,\quad
2\mathfrak d_\alpha-\mathfrak d.
\end{equation}
Order the constraint basis by the five families $\mathfrak q_{x\alpha},\mathfrak q_{y\alpha},\mathfrak q_{z\alpha},\mathfrak d_\alpha,\mathfrak s_\alpha$, with $\alpha$ increasing within each family.
Since coarse translations act trivially on $\mathcal C$, the restricted constraint map $\omega'=\omega|_{\mathcal D'}$ factors through the augmentation $t^L\mapsto 1$ in each $T_a$ coordinate. In these bases, the induced $\Z_n$-linear map has the following block matrix
	\begin{equation}
\omega'=
\left(
\begin{array}{cc|cc|cc|c|c|c|c}
I&0&0&0&0&0&M_0&M_1&M_2&M_3\\
0&0&I&0&0&0&M_0&M_1&M_2&M_3\\
0&0&0&0&I&0&M_0&M_1&M_2&M_3\\
0&I&0&I&0&I&D_0&D_1&D_2&D_3\\
0&0&0&0&0&0&H_0&H_1&H_2&H_3
\end{array}
\right).
\end{equation}
Here the vertical bars separate the differently oriented plane charge summands of the domain,
ordered as $\mathcal D'_x,\mathcal D'_y,\mathcal D'_z,\mathcal D'_0,\mathcal D'_1,\mathcal D'_2,\mathcal D'_3$.
The matrix has size $20\times40$, with five block rows of height
four and orientation-block widths $(8,8,8,4,4,4,4)$. Every displayed block is
$4\times4$.
To specify the blocks, write
\begin{align*}
F=
\begin{pmatrix}
 1&-1&-1&-1\\
-1& 1&-1&-1\\
-1&-1& 1&-1\\
-1&-1&-1& 1
\end{pmatrix},
\end{align*}
and $I = I_4$, $E = F - I$.
Then, letting $e_i$ denote the standard basis column of $\Z_n^4$,
\begin{align*}
M_i=\begin{pmatrix}0&e_i&Fe_i&0\end{pmatrix},
\\
D_i=\begin{pmatrix}0&0&Ee_i&Fe_i\end{pmatrix},
\\
H_i=\begin{pmatrix}e_i&-Ee_i&0&0\end{pmatrix},
\end{align*}
for $i=0,1,2,3$.

The Python scripts in the accompanying suite~\cite{CSS_classification_code}
use exact arithmetic and require only the standard library. Running \path{fcc_decompositions.py} verifies the
basis changes below; its \texttt{--json} option exports the full matrix,
orientation labels, and change-of-basis certificates. The identities and the
inverses of the odd-order basis changes are checked over $\Z[1/2]$,
so they specialize to every odd $n$, including composite orders.
The order-two identities are checked over $\F_2$.

The row operations below change the basis of $\mathcal C$. We change column basis only within a single plane orientation $a$, so each change lifts to a $T_a$-linear automorphism of $\mathcal D'_a$. Thus $\ker\omega'$ splits over $R$ according to the blocks below.

\subsubsection{Odd fusion order}

The exact-arithmetic script \path{fcc_decompositions.py} constructs
invertible row and orientation-preserving column changes over $\Z[1/2]$,
followed by row and column permutations, that give
\begin{equation}
\omega'\sim A^{\oplus 5}\oplus B^{\oplus 5},
\end{equation}
where
\begin{equation}
	A = \begin{pmatrix} 1 & 1 & 1 & 1 \end{pmatrix},
	\quad
	B = \begin{pmatrix} 1 & 0 & 0 & 1 \\ 0 & 1 & 0 & 1 \\ 0 & 0 & 1 & 1 \end{pmatrix}.
\end{equation}
We recognize $A$ as the lineon-sector of the four-planar X-cube constraint map, and $B$ as the
fracton-sector.

There is one $A$ block and one $B$ block for each of the five orientation quadruples
$(x,y,z,0)$, $(x,y,z,1)$, $(x,y,z,2)$, $(x,y,z,3)$, and $(0,1,2,3)$.
The four columns of each block come from the plane-charge modules in the listed order.

The four quadruples containing $x,y,z$ are obtained from the standard four-planar X-cube by axis reflections.
For $\operatorname{4Xc}_{0123}$, take the $\{111\}$ planes through sites of the restructured lattice.
The planes of orientations $0,1,2$ form a grid of parallelepipeds. Those of orientation $3$ cut each parallelepiped into two tetrahedra and an octahedron, as in the standard four-planar X-cube.
A unit translation along $z$ takes each plane to an adjacent parallel plane, so the four plane-charge modules are $T_0,T_1,T_2,T_3$.
The lineon and fracton constraint maps augment each of these four summands and then act by $A$ and $B$, respectively.

Apply Proposition~\ref{prop:sector-module-circuit} to the intermediate stack with one Fourier-conjugated four-planar model in each pair, so that its $Z$ sector contains one $A$ kernel and one $B$ kernel. Undoing these on-site conjugations gives the following stable physical circuit equivalence.
\begin{proposition}
	\label{prop:fcc-decomp-odd}
	There is a stable circuit equivalence
	\begin{equation}
		\begin{aligned}
		i_{2n}^* \operatorname{FCC}_{xyz0123}
		\simeq_{\rm st}
		&\operatorname{4Xc}_{xyz0,xyz1,xyz2,xyz3,0123}^{\otimes 2}
		\\
		& \otimes \operatorname{TCL}_{x,y,z}^{\otimes 8n-8}
		\otimes \operatorname{TCL}_{0,1,2,3}^{\otimes 2n - 4}.
		\end{aligned}
	\end{equation}
\end{proposition}

Here $i_{2n}^*$ is the restructuring described above,
$\operatorname{TCL}$ refers to toric code layers, and the subscripts
describe the orientations of planes participating in the sub-theories. Each comma-separated entry in
a subscript labels a factor in the stack. This proves the odd-order assertion of Proposition~\ref{prop:fcc-4xc}: the restructured FCC code is in the same translation-preserving foliated phase as the ten four-planar factors.

\subsubsection{Fusion order two}

At fusion order two, the script \path{fcc_decompositions.py} in Ref.~\cite{CSS_classification_code} verifies the decomposition
\begin{equation}
\omega'
\sim A_7\oplus B_7\oplus C_5\oplus C_8,
\end{equation}
where
\begin{equation}
A_7=\begin{pmatrix}1&1&1&1&1&1&1\end{pmatrix},
\qquad
B_7=\left(\,I_6\;\middle|\;\mathbf 1_6\,\right).
\end{equation}
Here $\mathbf 1_6$ denotes the column of six ones. The remaining two blocks are
\begin{equation}
C_5=
\left(
\begin{array}{ccc|ccc|ccc|c|c|c|c}
1&0&0&1&0&0&1&0&0&0&1&0&1\\
0&1&0&0&1&0&0&1&0&0&0&1&1\\
0&0&1&0&0&0&0&0&0&1&1&1&1\\
0&0&0&0&0&1&0&0&0&1&1&1&1\\
0&0&0&0&0&0&0&0&1&1&1&1&1
\end{array}
\right),
\end{equation}
\begin{equation}
C_8=
\left(
\begin{array}{ccc|ccc|ccc|c|c|c|c}
1&0&0&1&0&0&1&0&0&0&0&0&1\\
0&1&0&0&0&0&0&0&0&0&1&0&1\\
0&0&1&0&0&0&0&0&0&0&0&1&1\\
0&0&0&0&1&0&0&0&0&0&1&0&1\\
0&0&0&0&0&1&0&0&0&0&0&1&1\\
0&0&0&0&0&0&0&1&0&0&1&0&1\\
0&0&0&0&0&0&0&0&1&0&0&1&1\\
0&0&0&0&0&0&0&0&0&1&1&1&1
\end{array}
\right).
\end{equation}
In all four blocks, the columns come from the plane-charge modules in the order
\begin{equation}
\mathcal D'_x,\ \mathcal D'_y,\ \mathcal D'_z,\ \mathcal D'_0,\ \mathcal D'_1,\ \mathcal D'_2,\ \mathcal D'_3.
\end{equation}
Each plane-charge module contributes one column to $A_7$ and one to $B_7$.
In $C_5$ and $C_8$, the vertical bars separate the columns by module.

Write $Q_0(A)=\ker A_7$, $Q_0(B)=\ker B_7$, and $Q_0(i)=\ker C_i$ for $i=5,8$,
where each matrix acts on the corresponding plane-charge modules after coordinatewise augmentation.
	The pair $A_7,B_7$ gives the proposed seven-planar
	X-cube sector data of Ref.~\cite{Wickenden_2025_PRB}. We use these data to define the algebraic
	seven-planar X-cube code below.

\begin{lemma}
\label{lem:seven-planar-duality}
Let $F_A$ and $F(5)$ be bounded free resolutions over $R_2$ of $Q_0(A)$ and $Q_0(5)$, respectively, shifted so that their homology lies in degree $-1$. Their duals have homology only in degree $-1$, with
\begin{equation}
 H_{-1}(D(F_A))\cong Q_0(B),\qquad
 H_{-1}(D(F(5)))\cong Q_0(8).
\end{equation}
In particular, all four modules, placed in degree $-1$, define complete pointlike fusion theories.
\end{lemma}
\begin{proof}
The script \path{fcc_duality.m2} in Ref.~\cite{CSS_classification_code} constructs $F_A$ and $F(5)$. It computes their dual homology over $R_2$, verifies that it vanishes outside degree $-1$, and gives explicit isomorphisms with $Q_0(B)$ and $Q_0(8)$ in degree $-1$.
\end{proof}

\begin{defn}
\label{def:seven-planar-codes}
With $F_A$ and $F(5)$ as in Lemma~\ref{lem:seven-planar-duality}, chosen with finitely generated free terms, define the \textbf{seven-planar X-cube code} and the new seven-planar code by
\begin{equation}
 \operatorname{7Xc}=C(F_A),\qquad
 \operatorname{7PT}=C(F(5)).
\end{equation}
Their $X$-sector modules are $Q_0(A)$ and $Q_0(5)$, respectively, and their $Z$-sector modules are $Q_0(B)$ and $Q_0(8)$. Both codes are Lagrangian. Different choices of bounded finite-rank free resolutions give homotopy-equivalent complexes, hence codes related by type-preserving translation-invariant Clifford circuits after product-state stabilization.
\end{defn}

The script \path{fcc_C5_resolution.m2} gives the resolution $R_2^8\xrightarrow{b}R_2^{17}\xrightarrow{a}R_2^9$ of $Q_0(5)$.
The resulting presentation of $\operatorname{7PT}$ has stabilizer matrices $\sigma_X=a^\dagger$ and $\sigma_Z=b$, with 17 qubits, nine $X$ generators, and eight $Z$ generators per unit cell.

\begin{proposition}
\label{prop:fcc-decomp-two}
At fusion order $n=2$, there is a stable circuit equivalence
\begin{equation}
i_4^*\operatorname{FCC}_{xyz0123}\simeq_{\rm st}{} \operatorname{7Xc}_{xyz0123}^{\otimes2} \otimes\operatorname{7PT}_{xyz0123}^{\otimes2}
\otimes\operatorname{TCL}_{x,y,z}^{\otimes8}.
\end{equation}
Here $i_4^*$ is restructuring by $2n=4$ of the same simple-cubic FCC presentation.
\end{proposition}
\begin{proof}
Applying a transversal Hadamard to one copy of each seven-planar code in the stated stack exchanges its $X$ and $Z$ sectors, so the four copies realize $Q_0(A),Q_0(B),Q_0(5),Q_0(8)$ as their $Z$ sectors.
At $n=2$, the layer summand $P$ contributes eight copies of a periodic stack of decoupled $\Z_2$ toric-code layers in each Cartesian orientation and none in the diagonal orientations.
The conjugated stack therefore has the same $Z$-sector module as the restructured FCC model, so Proposition~\ref{prop:sector-module-circuit} gives the claimed stable circuit equivalence.
\end{proof}

\subsubsection{Weighted quotient superselection sectors}
\label{appendix:weighted-qss}

The weighted quotient superselection sectors (QSS) give further invariants
of these theories \cite{Wickenden_2025_PRB}. For $Q_0=\ker\omega\subseteq
\mathcal D=\bigoplus_a \mathcal D_a$, the weight of an excitation is the number of plane
orientations in which its plane charge is nonzero.
Writing $\mathcal D_A=\bigoplus_{a\in A}\mathcal D_a$, define
\begin{equation}
Q_0^{(w)}=\sum_{|A|\leq w}\ker(\omega|_{\mathcal D_A}),
\qquad
\mathcal W_w(Q_0)=Q_0/Q_0^{(w)},
\end{equation}
where the restricted kernels are embedded in $\mathcal D$. There are seven
orientations here, so $\mathcal W_7=0$.

At fusion order two, the dimensions over $\F_2$ are
\begin{equation}
\label{eq:seven-planar-weighted-qss}
\begin{array}{c|rrrrrrr}
 & w=1&2&3&4&5&6&7\\\hline
Q_0(5)&8&4&1&0&0&0&0\\
Q_0(8)&5&3&3&3&0&0&0\\
\operatorname{7PT}&13&7&4&3&0&0&0\\\hline
Q_0(A)&6&0&0&0&0&0&0\\
Q_0(B)&1&1&1&1&1&1&0\\
\operatorname{7Xc}&7&1&1&1&1&1&0\\\hline
\operatorname{FCC}\text{-}X&20&8&5&4&1&1&0\\
\operatorname{FCC}\text{-}Z&20&8&5&4&1&1&0\\
\operatorname{FCC}&40&16&10&8&2&2&0
\end{array}.
\end{equation}
The weighted QSS of each code are the direct sums of those of its $X$ and $Z$ sectors, since the plane-charge modules split by sector in each orientation.
The full FCC row is taken from Table~II of Ref.~\cite{Wickenden_2025_PRB}, and its two
sector rows agree by self-duality.
As predicted by Proposition~\ref{prop:fcc-decomp-two}, the FCC-$X$ row is the termwise sum of the
$Q_0(5)$, $Q_0(8)$, $Q_0(A)$, and $Q_0(B)$ rows.
The Macaulay2~\cite{M2} scripts \path{weighted_qss_C5_C8.m2} and \path{weighted_qss_A7_B7.m2} compute these four
sector rows.

For the seven-planar X-cube, the kernel of the binary matrix $A_7$ is the six-dimensional even-parity subspace, generated by vectors of weight two.
The kernel of $B_7$ is spanned by the all-ones vector of weight seven.
The intrinsic weights above one are $\{2,3,4\}$ for $Q_0(5)$, $\{2,5\}$ for $Q_0(8)$, $\{2,3,4,5\}$ for $\operatorname{7PT}$, and $\{2,7\}$ for $\operatorname{7Xc}$.

\section[The Pauli braiding]{The Pauli braiding}
\label{appendix:css-fusion-complexes}

\begin{defn}
\label{def:pauli-resolution-bfc}
With $C=(P,\Omega,L)$ and $A$ as in Definition~\ref{def:pcf-onsite-complex}, put $F=F^{(n)}(C;A)$. The \textbf{Pauli braiding} on $F$ is the chain isomorphism $\lambda:F\to D(F)$ given by
\begin{equation}
 \lambda_i=
 \begin{cases}
  (-1)^i\can_{F_i},&i>0,\\
  -\Omega,&i=0,\\
  -\id_{F_i},&i<0.
 \end{cases}
 \label{eq:pcf-splice-braiding}
\end{equation}
We call $(F,\lambda)$ the \textbf{uniformly quasi-free Pauli BFC} of $C$ with tail $A$, or simply the \textbf{Pauli BFC}.
\end{defn}

The signs in Definition~\ref{def:pcf-onsite-complex} make $\lambda$ a chain map, and the signed bidual map gives $\lambda=-D(\lambda)\can_F$. Its components are isomorphisms because $\Omega$ is perfect and the canonical evaluation map $M\to M^{**}$ is an isomorphism for every finitely generated quasi-free module $M$ (Section~\ref{sec:fh-fusion-duality}). The degree-zero component $-\Omega$ is constant-alternating because the Pauli commutator is alternating.

\begin{remark}
\label{rmk:pcf-resolution-comparison}
For $G=(\Z_n)^k$ and the same free resolution $A$ over $R_n$, the map that is the identity in nonnegative degrees and $-\id$ in negative degrees is an isometry from $(F,\lambda)$ to the Pauli BFC of Ref.~\cite[Sec.~III~B]{Shirley_2026_BFC}.
Writing this map as $s$ and the reference's braiding as $\lambda'$, the braiding defined here is exactly its pullback, $\lambda=D(s)\lambda's$. In particular, $s_0=\id_P$ and $\lambda_0=-\Omega$, so the physical Pauli movers and their commutators are preserved. The sign change in negative degrees only changes the labels used for configurations and higher violations.

For general finite abelian $G$, the same microscopic construction uses the Pauli module $P$ with its perfect commutator pairing and character duals of the stabilizer labels and their relations. These duals describe configurations and violations just as in the standard $\Z_n$ case. In the reference's sign convention the differential out of $P$ is $a^*\Omega$; changing all negative-degree labels by $-1$ gives the differential $-a^*\Omega$ and the braiding displayed here. Thus the UQF construction retains this microscopic interpretation for general $G$ as well.
\end{remark}

\begin{proof}[Proof of Proposition~\ref{prop:fh-css-hyperbolic}]
Write $F=F^{(n)}(C)$ and $F_\nu=F_\nu^{(n)}(C)$, and identify $P_Z$ with $P_X^*$. The Pauli braiding $\lambda:F\to D(F)$ is
\begin{equation}
\begin{tikzcd}[ampersand replacement=\&, column sep=3.2em, row sep=3.3em]
 \cdots \ar[r] \& A_{X,0}\oplus A_{Z,0} \ar[r] \ar[d,"{-\can}"']
 \& P_X\oplus P_Z \ar[r] \ar[d,"{\left(\begin{smallmatrix}0&\id\\-\can&0\end{smallmatrix}\right)}"']
 \& A_{X,0}^*\oplus A_{Z,0}^* \ar[r] \ar[d,"{-\id}"'] \& \cdots \\
 \cdots \ar[r] \& A_{X,0}^{**}\oplus A_{Z,0}^{**} \ar[r]
 \& P_X^*\oplus P_Z^* \ar[r]
 \& A_{X,0}^*\oplus A_{Z,0}^* \ar[r] \& \cdots
\end{tikzcd}
\label{eq:pauli-braiding-physical-order}
\end{equation}
The splitting $\rho$ of Eq.~\eqref{eq:pcf-onsite-sector-splitting} carries $\lambda$ to $D(\rho^{-1})\lambda\rho^{-1}$, whose components in sector order are
\begin{equation}
\begin{tikzcd}[ampersand replacement=\&, column sep=3.2em, row sep=3.3em]
 \cdots \ar[r] \& A_{Z,0}\oplus A_{X,0} \ar[r] \ar[d,"{\left(\begin{smallmatrix}0&-\can\\-\can&0\end{smallmatrix}\right)}"']
 \& P_Z\oplus P_X \ar[r] \ar[d,"{\left(\begin{smallmatrix}0&-\can\\\id&0\end{smallmatrix}\right)}"']
 \& A_{X,0}^*\oplus A_{Z,0}^* \ar[r] \ar[d,"{\left(\begin{smallmatrix}0&-\id\\-\id&0\end{smallmatrix}\right)}"'] \& \cdots \\
 \cdots \ar[r] \& A_{X,0}^{**}\oplus A_{Z,0}^{**} \ar[r]
 \& P_Z^*\oplus P_X^* \ar[r]
 \& A_{Z,0}^*\oplus A_{X,0}^* \ar[r] \& \cdots
\end{tikzcd}
\label{eq:pauli-braiding-sector-order}
\end{equation}
Each tail pairs with its dual in the opposite sector, so the diagonal blocks vanish in the remaining degrees as well.

The complex $F_X$ is proper by Proposition~\ref{prop:pcf-onsite-cones} and Theorem~\ref{thm:pcf-css-decomposition}. In the same degrees, the hyperbolic braiding on $\mathbb H(F_X^{(n)}(C))$ from Definition~\ref{def:fh-hyperbolic} is
\begin{equation}
\begin{tikzcd}[ampersand replacement=\&, column sep=3.2em, row sep=3.3em]
 \cdots \ar[r] \& A_{Z,0}\oplus A_{X,0}^{**} \ar[r] \ar[d,"{\left(\begin{smallmatrix}0&\id\\\can&0\end{smallmatrix}\right)}"']
 \& P_Z\oplus P_Z^* \ar[r] \ar[d,"{\left(\begin{smallmatrix}0&\id\\-\can&0\end{smallmatrix}\right)}"']
 \& A_{X,0}^*\oplus A_{Z,0}^* \ar[r] \ar[d,"{\left(\begin{smallmatrix}0&\id\\\can&0\end{smallmatrix}\right)}"'] \& \cdots \\
 \cdots \ar[r] \& A_{X,0}^{**}\oplus A_{Z,0}^{**} \ar[r]
 \& P_Z^*\oplus P_Z^{**} \ar[r]
 \& A_{Z,0}^*\oplus A_{X,0}^{***} \ar[r] \& \cdots
\end{tikzcd}
\label{eq:pauli-hyperbolic-braiding}
\end{equation}
Let $\eta:F_Z\to D(F_X)$ be the upper-right block of the Pauli braiding in Eq.~\eqref{eq:pauli-braiding-sector-order}, with components $\eta_i=(-1)^i\can_{A_{X,i-1}}$, $\eta_0=-\can_{P_X}$, and $\eta_{-i}=-\id$ for $i>0$. Since $\lambda$ is a chain isomorphism, so is $\eta$, and antisymmetry gives the lower-left block as $-D(\eta)\can_{F_X}$. Comparing with Eq.~\eqref{eq:pauli-hyperbolic-braiding}, we obtain the desired sector-preserving isometry $\Phi=\id_{F_X}\oplus\eta$.
\end{proof}


\section[Comparison of tame BFC representatives]{Comparison of tame BFC representatives}
\label{app:tame-bfc-comparison}

We prove that the expanded tame convention of Definition~\ref{def:fh-tame} leaves BFTs and
sector-equivalence classes unchanged. Throughout this appendix, the \emph{original class} means the
$\Z$-tame and $\Z_n$-tame BFCs considered in Ref.~\cite{Shirley_2026_BFC}. All replacements and intermediate comparison objects constructed below are $\Z$-tame.

\begin{proof}[Proof of Proposition~\ref{prop:fh-tame-bfc-comparison}]
Given a tame BFC $(F,\lambda)$, choose a $\Z$-tame representative $P$ of $F$ as in Section~\ref{sec:fh-fusion-duality}. Since $P$ is $K$-projective, we can represent the derived isomorphism by a quasi-isomorphism $p:P\to F$. Braidings and antisymmetric homotopies pull back along chain maps~\cite[Appendix~G]{Shirley_2026_BFC}, so equipping $P$ with $\lambda_P=D(p)\lambda p$ gives the strict quasi-isometry
\begin{equation}
p:(P,\lambda_P)\longrightarrow(F,\lambda).
\label{eq:bfc-bounded-free-replacement}
\end{equation}
Thus every BFT in the enlarged convention has a representative in the original class. It remains to show that the enlargement introduces no new equivalences between original representatives.

Consider a homotopy quasi-isometry $f:(F,\lambda)\to(G,\mu)$, and choose $\Z$-tame representatives $P,Q$ with quasi-isomorphisms $p:P\to F$ and $q:Q\to G$ and pullback braidings $\lambda_P$ and $\mu_Q$. By $K$-projectivity of $P$, there is a quasi-isomorphism $g:P\to Q$ and a degree-one map $h:P\to G$ such that
\begin{equation}
fp-qg=\partial h,
\label{eq:bfc-comparison-homotopy}
\end{equation}
with $\partial$ the Hom-complex differential. 
We use the same cone construction as in the proof of Lemma~G.14 of Ref.~\cite{Shirley_2026_BFC}. Set $C=\cone(\id_P)$. With respect to the graded splitting $C=P\oplus P[1]$, define
\begin{equation}
\ell=(\partial h,h):C\longrightarrow G.
\end{equation}
This is a chain map because, by the definition of the cone differential,
\[
	\partial(\partial h,h)=(\partial^2 h,\partial h-\partial h)= 0. 
\]
Let $i : P \to C$ be the inclusion into the first graded summand of $C$, which is also a chain
map. 
Let $j:Q\to Q\oplus C$ be the inclusion, and define
\[
u=\binom{g}{i}:P\longrightarrow Q\oplus C,\qquad r=(q,\ell):Q\oplus C\longrightarrow G.
\]
Then both squares commute exactly:
\begin{equation}
\begin{tikzcd}[ampersand replacement=\&]
P \arrow[r,"u"] \arrow[d,"p"'] \& Q\oplus C \arrow[d,"r"] \& Q \arrow[l,"j"'] \arrow[d,"q"] \\
F \arrow[r,"f"'] \& G \& G \arrow[l,"\id_G"]
\end{tikzcd}
\label{eq:bfc-comparison-cone-maps}
\end{equation}
Since $C$ is contractible, $u$, $r$, and $j$ are quasi-isomorphisms.

Equip $Q\oplus C$ with the pullback braiding $\tau=D(r)\mu r$. The map $j$ is a strict
quasi-isometry since $Q$ also has the pullback braiding. If $k$ is the antisymmetric homotopy witnessing $D(f)\mu f\simeq\lambda$, then $D(p)kp$ is an antisymmetric homotopy witnessing $D(u)\tau u\simeq\lambda_P$, since $ru=fp$. Thus we have a zigzag
\begin{equation}
(P,\lambda_P)\xrightarrow{\ u\ }(Q\oplus C,\tau)
\xleftarrow{\ j\ }(Q,\mu_Q)
\label{eq:bfc-original-comparison-zigzag}
\end{equation}
entirely through $\Z$-tame BFCs. Given a zigzag whose endpoints belong to the original class, choose one replacement at each vertex and apply this construction to each arrow. Adjoining the maps of Eq.~\eqref{eq:bfc-bounded-free-replacement} at the two ends gives a zigzag in the original class between the same endpoints, proving injectivity.

By Lemma~\ref{lem:tame-naive-derived}, $D(f)$ is also a quasi-isomorphism, so nondegeneracy is invariant along the zigzag.
\end{proof}

\begin{proof}[Proof of Corollary~\ref{cor:fh-tame-sector-comparison}]
Choose the $\Z$-tame replacements and carry out the cone construction of Proposition~\ref{prop:fh-tame-bfc-comparison} separately in the charge and flux sectors. The replacement map in Eq.~\eqref{eq:bfc-bounded-free-replacement} and the zigzag in Eq.~\eqref{eq:bfc-original-comparison-zigzag} then preserve the sectors, and the pullback braidings have zero diagonal blocks.
\end{proof}

\subsection{Untwisted--hyperbolic correspondence}
\label{app:untwisted-hyperbolic-proof}

\begin{lemma}
\label{lem:untwisted-hyperbolic-representative}
Let $(F_Q\oplus F_\Phi,\lambda)$ be an untwisted BFC with distinguished sectors whose braiding is a quasi-isomorphism. For every UQF representative $C$ of $[F_Q]$, this BFC is sector-equivalent to $\mathbb H(C)$.
\end{lemma}

\begin{proof}
By Corollary~\ref{cor:fh-tame-sector-comparison} we may assume that $F_Q$ and $F_\Phi$ are $\Z$-tame. The upper-right block $\eta:F_\Phi\to D(F_Q)$ of $\lambda$ is a quasi-isomorphism by Remark~\ref{rem:fh-untwisted-braiding}. Since $F_Q$ is $K$-projective, choose a quasi-isomorphism $c:F_Q\to C$ representing the charge-sector isomorphism. Then $D(c):D(C)\to D(F_Q)$ is a quasi-isomorphism by Lemma~\ref{lem:tame-naive-derived}. Since $F_\Phi$ is $K$-projective, there is a lift $f$ making the following triangle commute up to homotopy:
\[
\begin{tikzcd}[ampersand replacement=\&,column sep=4em,row sep=2.5em]
F_\Phi \arrow[r,dashed,"f"] \arrow[dr,"\eta"',"\simeq_h"{pos=.54,xshift=.6ex,yshift=.4ex}]
  \& D(C) \arrow[d,"D(c)"] \\
  \& D(F_Q)
\end{tikzcd},
\qquad \partial h=D(c)f-\eta.
\]
In particular, $f$ is a quasi-isomorphism.

Put $v=c\oplus f:F_Q\oplus F_\Phi\to C\oplus D(C)$. The upper-right block of $D(v)\lambda_{\mathbb H(C)}v-\lambda$ is $\partial h$. Since graded transposition commutes with $\partial$~\cite[Appendices~B and G]{Shirley_2026_BFC}, we obtain
\[
\partial\begin{pmatrix}0&h\\-h^t&0\end{pmatrix}
=D(v)\lambda_{\mathbb H(C)}v-\lambda.
\]
Thus $v$ is a sector-preserving homotopy quasi-isometry to $\mathbb H(C)$.
\end{proof}

\begin{proof}[Proof of Theorem~\ref{thm:fh-untwisted-hyperbolic}]
Sector equivalence preserves the charge-sector fusion theory. For each proper fusion theory, choose a UQF representative $C$ by Corollary~\ref{cor:tame-representatives}. The hyperbolic BFC $\mathbb H(C)$ has charge sector $C$ and its braiding is a chain isomorphism. This realization is unique up to sector equivalence by Lemma~\ref{lem:untwisted-hyperbolic-representative}. By Remark~\ref{rem:fh-untwisted-braiding}, $[F_Q]$ is proper and is complete exactly when the BFC is nondegenerate.
\end{proof}

\end{document}